\pdftrailerid{}          
\documentclass[twocolumn, twocolappendix]{aastex701}

\usepackage[utf8]{inputenc}
\usepackage[T1]{fontenc}

\usepackage{newtxtext}
\usepackage[scaled=0.98, zerostyle=c]{newtxtt}  
\usepackage{newtxmath}

\usepackage{graphicx}	
\usepackage{amsmath, mathtools}	
\usepackage[dvipsnames]{xcolor}
\usepackage{xspace}
\usepackage{booktabs}
\usepackage{subcaption}  
\usepackage{enumitem}
\usepackage{makecell}

\usepackage[bottom, hang, flushmargin]{footmisc}

\usepackage{refcount}
\newtoks\savedpdfpageattr
\AtBeginDocument{%
  \global\savedpdfpageattr=\expandafter{\the\pdfpageattr}%
}
\newcommand{\rotatefloatpage}[1]{%
  \expandafter\gdef
    \csname viewerlandscape@page@\getpagerefnumber{#1}\endcsname{}%
}
\newcommand{\rotatedpagelabel}[1]{%
  \label{#1}%
  \rotatefloatpage{#1}%
}
\AddToHook{shipout/before}{%
  \ifcsname viewerlandscape@page@\thepage\endcsname
    \global\pdfpageattr\expandafter{%
      \the\savedpdfpageattr /Rotate 90%
    }%
  \else
    \global\pdfpageattr\expandafter{%
      \the\savedpdfpageattr
    }%
  \fi
}

\usepackage{etoolbox}

\newdimen\deluxetableshift
\makeatletter

\patchcmd{\zdeluxetable}
  {\noindent\hbox to\hsize{\hss\copy3\hss}}
  {\noindent\hbox to\hsize{%
     \kern\deluxetableshift
     \hss\copy3\hss
     \kern-\deluxetableshift}}
  {\typeout{Successfully patched deluxetable body positioning.}}
  {\PackageWarning{CC50}{Could not patch deluxetable body positioning}}

\patchcmd{\enddeluxetable}
  {\hbox to\hsize{\hss\copy4\hss}}
  {\hbox to\hsize{%
     \kern\deluxetableshift
     \hss\copy4\hss
     \kern-\deluxetableshift}}
  {\typeout{Successfully patched deluxetable notes positioning.}}
  {\PackageWarning{CC50}{Could not patch deluxetable notes positioning}}

\patchcmd{\enddeluxetable}
  {\else\centering\unvbox\aassplitbox}
  {\else\vskip\movetabledown\centering\unvbox\aassplitbox}
  {\typeout{Successfully patched movetabledown for deluxetable.}}
  {\PackageWarning{CC50}{Could not patch movetabledown for deluxetable}}

\makeatother

\newlength{\savedfootins}  

\usepackage{hyperref}
\hypersetup{
  bookmarksnumbered,  
  pdftitle={GWS-CC50: A High-Redshift Giant Spiral \& Broad-Line AGN},
  pdfauthor={I. Cheng et al.},
  pdfcreator={},
  pdfproducer={},
  pdfdisplaydoctitle=true,
}

\graphicspath{{./img/}}

\shorttitle{GWS-CC50:~A High-Redshift Giant Spiral \& Broad-Line AGN}
\shortauthors{I.~Cheng et al.}

\definecolor{darkcyan}{HTML}{008b8b}
\definecolor{coral}{HTML}{ff7f50}
\definecolor{indianred}{HTML}{cd5c5c}
\definecolor{firebrick}{HTML}{b22222}
\definecolor{mediumpurple}{HTML}{9370db}
\definecolor{darkslateblue}{HTML}{483d8b}
\definecolor{tomato}{HTML}{ff6347}
\definecolor{dimgrey}{HTML}{696969}
\definecolor{silver}{HTML}{c0c0c0}
\definecolor{C2}{HTML}{029e73}
\definecolor{cornflowerblue}{HTML}{6495ed}

\newcommand*{\errs}[2]{\ensuremath{\text{\raisebox{0.5ex}{\tiny$^{+#1}_{-#2}$}}}}%
\let\fdgold\fdg
\renewcommand*{\fdg}{\ensuremath{\hspace{0.25pt}\fdgold\hspace{-0.5pt}}}
\newcommand*{\px}{\ensuremath{\,\text{px}}\xspace}  
\newcommand*{\asec}{\ensuremath{''}\xspace}  
\renewcommand*{\arcsec}{\ensuremath{\,\text{arcsec}}\xspace}  
\renewcommand*{\farcs}{\ensuremath{\overset{''}{\smash[t]{.}}}}  
\newcommand*{\degree}{\ensuremath{^\circ}\xspace}  
\newcommand*{\magg}{\ensuremath{\,\text{mag}}\xspace}  
\newcommand*{\h}{\ensuremath{\,h}\xspace}  
\let\AAold\AA
\renewcommand*{\AA}{\ensuremath{\,\text{\AAold}}\xspace}  
\newcommand*{\um}{\ensuremath{\,\upmu\text{m}}\xspace}  
\newcommand*{\cm}{\ensuremath{\,\text{cm}}\xspace}  
\newcommand*{\m}{\ensuremath{\,\text{m}}\xspace}  
\newcommand*{\km}{\ensuremath{\,\text{km}}\xspace}  
\newcommand*{\s}{\ensuremath{\,\text{s}}\xspace}  
\newcommand*{\ks}{\ensuremath{\,\text{ks}}\xspace}  
\newcommand*{\hr}{\ensuremath{\,\text{hr}}\xspace}  
\newcommand*{\dex}{\ensuremath{\,\text{dex}}\xspace}  
\newcommand*{\eV}{\ensuremath{\,\text{eV}}\xspace}  
\newcommand*{\keV}{\ensuremath{\,\text{keV}}\xspace}  
\newcommand*{\erg}{\ensuremath{\,\text{erg}}\xspace}  
\newcommand*{\kms}{\ensuremath{\km\s^{-1}}\xspace}  
\newcommand*{\yr}{\ensuremath{\,\text{yr}}\xspace}  
\newcommand*{\Myr}{\ensuremath{\,\text{Myr}}\xspace}  
\newcommand*{\Gyr}{\ensuremath{\,\text{Gyr}}\xspace}  
\newcommand*{\pc}{\ensuremath{\,\text{pc}}\xspace}  
\newcommand*{\kpc}{\ensuremath{\,\text{kpc}}\xspace}  
\newcommand*{\pMpc}{\ensuremath{\,\text{pMpc}}\xspace}  
\newcommand*{\K}{\ensuremath{\,\text{K}}\xspace}  
\newcommand*{\z}{\ensuremath{z}\xspace}  
\newcommand*{\Mbh}[1][]{\ensuremath{M_{\text{BH}#1}}\xspace}  
\newcommand*{\Msun}{\ensuremath{\,\mathrm{M}_\odot}\xspace}  
\newcommand*{\Zsun}{\ensuremath{\,\mathrm{Z}_\odot}\xspace}  
\newcommand*{\Lya}{\ensuremath{{\text{Ly}\alpha}}\xspace}  
\newcommand*{\Hi}{\ensuremath{\text{H\,\textsc{i}}}\xspace}  
\newcommand*{\Hii}{\ensuremath{\text{H\,\textsc{ii}}}\xspace}  
\newcommand*{\Nv}{\ensuremath{\text{N}\,\textsc{v}}\xspace}  
\newcommand*{\Civ}{\ensuremath{\text{C}\,\textsc{iv}}\xspace}  
\newcommand*{\Ha}{\ensuremath{\text{H}\alpha}\xspace}  
\newcommand*{\Hb}{\ensuremath{\text{H}\beta}\xspace}  
\newcommand*{\Mgii}{\ensuremath{\text{Mg}\,\textsc{ii}}\xspace}  
\newcommand*{\Nii}{\ensuremath{[\text{N\,\textsc{ii}}]}\xspace}  
\newcommand*{\Sii}{\ensuremath{[\text{S\,\textsc{ii}}]}\xspace}  
\newcommand*{\SiIIp}{\ensuremath{\text{Si\,\textsc{ii}}}\xspace}  
\newcommand*{\Ciip}{\ensuremath{\text{C\,\textsc{ii}}}\xspace}  
\newcommand*{\Oip}{\ensuremath{\text{O\,\textsc{i}}}\xspace}  
\newcommand*{\Oi}{\ensuremath{[\text{O\,\textsc{i}}]}\xspace}  
\newcommand*{\Oii}{\ensuremath{[\text{O\,\textsc{ii}}]}\xspace}  
\newcommand*{\Oiii}{\ensuremath{[\text{O\,\textsc{iii}}]}\xspace}  
\newcommand*{\Heii}{\ensuremath{\text{He\,\textsc{ii}}}\xspace}  
\newcommand*{\Nev}{\ensuremath{[\text{Ne\,\textsc{v}}]}\xspace}  
\newcommand*{\Fevii}{\ensuremath{[\text{Fe\,\textsc{vii}}]}\xspace}  
\newcommand*{\Fevi}{\ensuremath{[\text{Fe\,\textsc{vi}}]}\xspace}  
\newcommand*{\sn}{\ensuremath{S/N}\xspace}  
\newcommand*{\ppxf}{\ensuremath{\text{\texttt{pPXF}}}\xspace}  
\newcommand*{\sersic}{\ensuremath{\text{S\'ersic}}\xspace}  
\newcommand*{\vcirc}{\ensuremath{V_\text{circ}}\xspace}  
\newcommand*{\vlos}{\ensuremath{V_{\text{LOS}}}\xspace}  
\newcommand*{\Zneb}{\ensuremath{Z_\text{neb}}\xspace}  
\renewcommand*{\ne}{\ensuremath{n_\text{e}}\xspace}  
\newcommand*{\Te}{\ensuremath{T_\text{e}}\xspace}  
\newcommand*{\reff}{\ensuremath{r_\text{eff}}\xspace}  
\newcommand*{\Mdyn}{\ensuremath{M_{\text{dyn}}}\xspace}  
\newcommand*{\OH}{\ensuremath{[\text{O}/\text{H}]}\xspace}  

\begin{document}

\title{The Grand-Design Barred-Spiral Galaxy GWS-CC50 Hosting a Broad-Line AGN at
\boldmath{$z=2.9088$}:\ Implications for Giant Spiral Formation at Cosmic
Noon\footnote{\parbox[t]{\dimexpr(\textwidth-\columnsep)/2\relax}{Based in part on data
obtained at the W.~M.~Keck Observatory, which is operated as a scientific partnership
among the California Institute of Technology, the University of California, and NASA, and
was made possible by the generous financial support of the W.~M.~Keck Foundation.}}}

\author[orcid=0000-0002-8618-7990]{Isaac Cheng}
\affiliation{Cahill Center for Astronomy and Astrophysics, California Institute of
Technology, MC 249-17, Pasadena, CA 91125, USA}
\email[show]{\href{mailto:icheng@astro.caltech.edu}{icheng@astro.caltech.edu}}
\correspondingauthor{Isaac Cheng}

\author[orcid=0000-0002-4834-7260]{Charles C.~Steidel}
\affiliation{Cahill Center for Astronomy and Astrophysics, California Institute of
Technology, MC 249-17, Pasadena, CA 91125, USA}
\email{}

\author[0000-0002-5770-2666]{Yuanze Ding}
\affiliation{Cahill Center for Astronomy and Astrophysics, California Institute of
Technology, MC 249-17, Pasadena, CA 91125, USA}
\email{}

\author[0000-0001-8442-1846]{Rui Marques-Chaves}
\affiliation{Geneva Observatory, Department of Astronomy, University of Geneva, Chemin
Pegasi 51, CH-1290 Versoix, Switzerland}
\email{}

\author[0000-0002-1945-2299]{Zhuyun Zhuang}
\affiliation{Cahill Center for Astronomy and Astrophysics, California Institute of
Technology, MC 249-17, Pasadena, CA 91125, USA}
\affiliation{Center for Interdisciplinary Exploration and Research in Astrophysics
(CIERA), Northwestern University, 1800 Sherman Avenue, Evanston, IL, 60201, USA}
\email{}

\author[0000-0001-7144-7182]{Daniel Schaerer}
\affiliation{Geneva Observatory, Department of Astronomy, University of Geneva, Chemin
Pegasi 51, CH-1290 Versoix, Switzerland}
\affiliation{CNRS, IRAP, 14 Avenue E.\ Belin, 31400 Toulouse, France}
\email{}

\author[0000-0001-9687-4973]{Naveen A.~Reddy}
\affiliation{Department of Physics and Astronomy, University of California, Riverside, 900
University Avenue, Riverside, CA 92521, USA}
\email{}


\begin{abstract}

We present a detailed multi-wavelength analysis of GWS-CC50, a massive star-forming galaxy
at $z=2.9088$ with remarkably well-developed grand-design barred-spiral structure.
\textit{JWST}/NIRCam imaging reveals a nearly face-on disk extending to $R_\text{disk}
\sim 10\kpc$, and nebular kinematics from \textit{JWST}/NIRSpec show ordered rotation with
$\vcirc\sim340\kms$ and $\vcirc/\sigma\sim7$. CC50 has a stellar mass of $M_\star \sim
10^{11}\Msun$ with relatively high stellar and nebular metallicities ($Z_\star \approx
0.8\Zsun$, $\OH_\text{neb}\approx-0.16$). It also hosts a broad-line active galactic
nucleus (AGN) with $\Mbh \sim 10^{8.8}\Msun$. The rest-frame optical spectrum contains
several rarely observed high-ionization coronal lines such as \Fevii, and shows evidence
for a spatially stratified AGN narrow-line region with outflows. Keck/KCWI observations
further suggest that CC50's circumgalactic medium is photoionized by its central AGN,
resulting in minimal \Lya scattering. CC50 also appears to be undergoing a minor merger
with a nearby companion (projected separation $\approx\,$1\asec) that may host its own
AGN. By comparing CC50 with the few other giant spirals known at high redshift, we argue
that the locally overdense environments common to these galaxies facilitated their rapid
mass assembly, while interactions with companions present in nearly all such systems
helped form and maintain their spiral structure. CC50's exceptional size, morphology, and
maturity relative to observations and simulations at $z\sim3$ challenge conventional
models of early galaxy formation and provide a critical test of how massive disks and
well-ordered spiral structure emerge in the high-redshift Universe.

\end{abstract}



\section{Introduction}\label{sec:intro}

A central question in galaxy formation is how baryons acquire and retain sufficient
angular momentum to form extended, rotationally-supported disks amid the rapid and often
chaotic growth of galaxies in the early Universe. This question is particularly relevant
at $z\sim2\text{--}3$ (``cosmic noon'') when star formation and black hole accretion
activity were at their peaks \citep{Madau2014}. Although galactic disks exist at these
redshifts \citep[e.g.,][]{Genzel2008, ForsterSchreiber2009, Tacchella2015, Kartaltepe2023,
Kuhn2024}, their general properties differ significantly from $z=0$ disks.

Compared to their present-day counterparts, high-redshift disks typically have higher
velocity dispersions and lower degrees of rotational support \citep[i.e., lower
$V/\sigma$;][]{Genzel2008, ForsterSchreiber2009, Wisnioski2015, Wisnioski2019}, often
exhibit prominent star-forming clumps and irregular morphologies
\citep{ElmegreenElmegreen2005, Tacchella2015, Guo2015}, and are more compact at fixed
stellar mass \citep{vanDerWel2014, Ward2024}. Stellar bars are likewise much less
frequently observed at high redshift, with observed bar fractions declining from
$\sim$60\% of disk galaxies in the local Universe to $\lesssim$10\% at $z\sim2\text{--}3$
\citep{Eskridge2000, Menendez-Delmestre2007, LeConte2026}.

It is therefore noteworthy that \textit{JWST} has recently uncovered a small population of
giant spiral galaxies at $z\sim3$ (\citealp{Wu2023, Umehata2025, Wang2025};
\citealp{Y_Cheng2026} and \citealp{Ivanov2026}). These systems feature extended stellar
disks with half-light radii $\reff\gtrsim5\kpc$, coherent spiral structure, and in at
least one case, a prominent stellar bar. The existence of such giant spirals poses a
challenge for models of early galaxy formation, which must explain how they acquired and
retained sufficient angular momentum to build massive, extended disks, as well as how the
disks subsequently developed well-defined spiral and bar structure so early in cosmic
history. Recent theoretical work has explored several possibilities, including gas
accretion from a circumgalactic medium (CGM) whose angular momentum is aligned with that
of the disk \citep{Jiang2025}, and sustained condensation from a hot CGM, potentially
aided by galactic fountains \citep{Rizzo2026}.

Characterizing the CGM of these high-redshift giant spirals therefore provides important
additional insight into their formation and evolution. For instance, the CGM may retain
signatures of feedback from stars or active galactic nuclei (AGN), which can regulate the
supply of gas to the disk and influence its evolution. The CGM may also reveal
environmental effects on the galaxy, as accreting material, satellites, and other external
influences that affect the disk often interact with the CGM as well. Because dynamical
times in the CGM are long compared to those in the galactic disk, the CGM may preserve the
cumulative imprint of the processes that have shaped the galaxy.

In this paper, we present a detailed multi-wavelength analysis of GWS-CC50, a grand-design
spiral galaxy at $z=2.9088$ residing in an overdense region of the cosmic web and hosting
an unobscured broad-line AGN with several rarely observed high-ionization (coronal)
emission lines. This work provides one of the most comprehensive characterizations of a
high-redshift giant spiral to date. We combine rest-frame optical morphology, spatially
resolved kinematics, photometric SED fitting, spectral fitting of the stellar continuum
and nebular, coronal, and broad emission lines, nebular metallicity diagnostics, black
hole mass estimates, and ionized outflow tracers to characterize CC50's structure,
dynamics, stellar content, AGN, feedback, and environment.

This paper is organized as follows. Section \ref{sec:protocluster} reviews the information
known about CC50 prior to this paper and discusses its large-scale environment. We analyse
the spectral energy distribution in Section \ref{sec:sed} and its morphology in Section
\ref{sec:morph_ana}. We use \textit{JWST}/NIRSpec data to infer physical properties of the
galaxy in Section \ref{sec:physical_conditions}, including its stellar properties (Section
\ref{sec:nuc_stellar_props}), dust extinction (Section \ref{sec:neb_kinematics}), nebular
properties (Section \ref{sec:neb_props}), and black hole mass (Section \ref{sec:bh_mass}).
Section \ref{sec:kinematic_ana} presents a kinematic analysis of the galaxy. Section
\ref{sec:cgm} covers CC50's circumgalactic environment, and Section \ref{sec:companion}
discusses CC50's companion in detail. We compare CC50 with other known high-redshift giant
spirals in Section \ref{sec:compare_giant_spirals}, and we propose a common formation
scenario that accounts for all of CC50's known properties in Section
\ref{sec:formation_pathway}. Section~\ref{sec:summary} summarizes the main results.

Throughout this paper, we use a flat $\Lambda$CDM cosmology with $h=0.7$,
$\Omega_{\text{m,0}}=0.3$, and $\Omega_\Lambda=0.7$. At $z=2.9088$, the angular scale is
$7.773\kpc\arcsec^{-1}$ and the age of the Universe is $2.19\Gyr$.

\section{Historical Context \& CC50's Large-Scale Environment}\label{sec:protocluster}

\begin{figure}[b]
  \centering
  \includegraphics[width=\columnwidth]{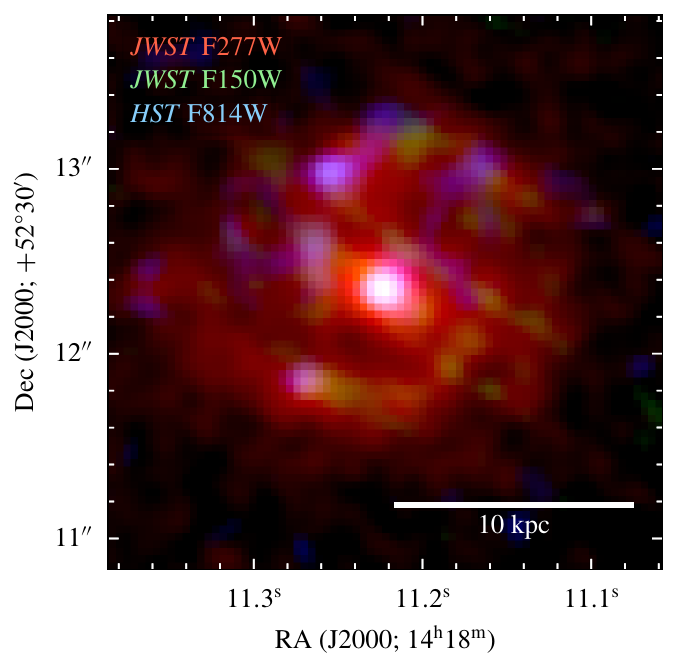}
  \caption{A three-colour composite of CC50. Red:\ F277W, green:\ F150W, blue:\ F814W. The
  F277W and F150W imaging was obtained with \textit{JWST}/NIRCam in 2023 as part of a
  Cycle 1 \textit{JWST} program (GO-1869; PI:\ D.~Schaerer), discussed further in Section
  \ref{sec:nircam}. The archival F814W imaging was taken with \textit{HST}/WFPC2 in 1994
  (see also Table~\ref{tab:photometry}).}
  \label{fig:cc50_rgb}
\end{figure}

\begin{figure}[htb]
  \centering
  \includegraphics[width=\columnwidth]{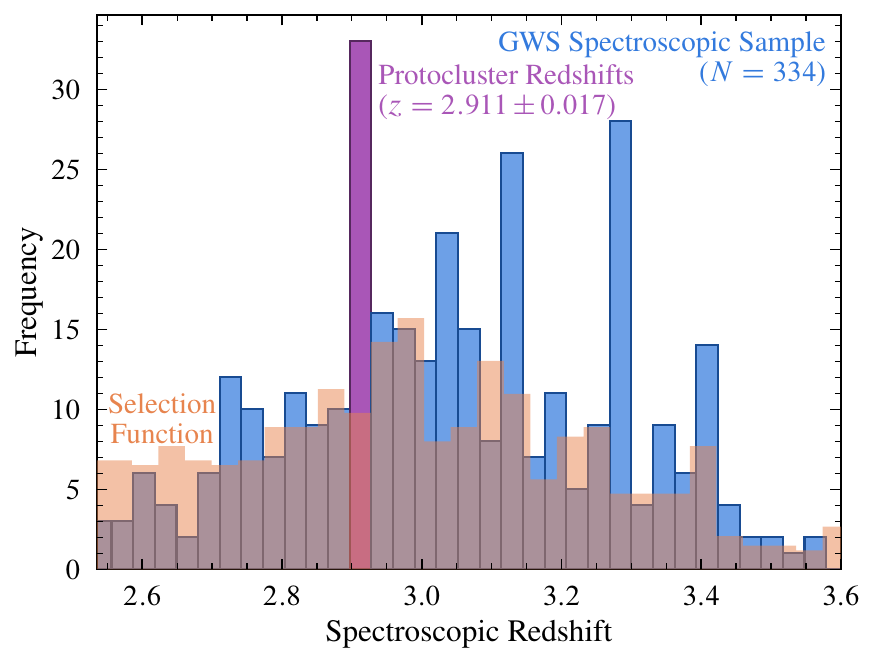}
  \caption{Spectroscopic redshift distribution of $z\sim3$ Lyman-break galaxies
  \citep[according to the criteria of][]{Steidel2003} in the GWS survey region. The
  highlighted bin contains 33 sources at $z=2.911\pm0.017$ (i.e., $\Delta v \approx \pm
  1300\kms$), corresponding to an overdensity of $\delta\coloneq\delta
  n_\text{spec}/\bar{n}_\text{spec} = 2.4\pm0.6$ over a $15\arcmin\times15\arcmin$
  ($7.0\times7.0\pMpc$) field of view. The selection function for galaxies subject to the
  same UV colour selection criteria averaged over all survey fields is shown in the orange
  histogram. Decreasing the protocluster redshift interval to $z=2.91\pm0.01$ ($\Delta
  v\approx\pm750\kms$) increases the overdensity significance to $\delta=3.1\pm0.8$.}
  \label{fig:gws_redshifts}
\end{figure}

GWS-CC50 (hereafter CC50, see Figure \ref{fig:cc50_rgb}) at $(\text{RA},\allowbreak
\text{Dec}) \allowbreak=\allowbreak (214.54676\degree,\allowbreak 52.50343\degree)$ was
first identified as part of a spectroscopic survey of $z \sim 3$ Lyman-break galaxies
\citep[LBGs,][]{Steidel2003} within a $15\arcmin\times15\arcmin$ field centered on the
``Groth--Westphal Strip'' (hereafter GWS), a region partially covered by overlapping
\textit{HST}/WFPC2 pointings taken early in the lifetime of the \textit{Hubble Space
Telescope} (\textit{HST}). The original spectroscopic survey used deep
$U_\mathrm{n}G\mathcal{R}$ images from a combination of the KPNO 4\m Mayall telescope and
the Palomar 5.08\m telescope, followed by multi-slit spectroscopy using the Keck Low
Resolution Imaging Spectrometer (LRIS). CC50 is one of 188 objects with $\mathcal{R} \leq
25.5$ and $z > 2$ in the initial GWS spectroscopic sample \citep[see][]{Steidel2003}.
Subsequent LRIS observations of UV-colour-selected galaxies in GWS were obtained as part
of other projects \citep[e.g.,][]{Steidel2004, Steidel2018}; most recently, in preparation
for an approved Cycle 1 \textit{JWST}/NIRSpec micro-shutter assembly (MSA) program
(``LyC22'', GO-1869, PI:\ D.~Schaerer), we made use of deeper images obtained as part of
the Canada--France--Hawaii Telescope (CFHT) Legacy Deep Survey \citep{Gwyn2012} in their
``D3'' field to select fainter LBGs in the same redshift range ($2.5 \lesssim z \lesssim
3.5$) and within the same $15\arcmin\times15\arcmin$ GWS field covered by
\citet{Steidel2003}. Keck/LRIS observations in semester 2023A increased the number of
spectroscopically confirmed objects in the targeted redshift range, $2.5 \lesssim z
\lesssim 3.5$, to 334 (Figure \ref{fig:gws_redshifts}).

Although CC50 was first spectroscopically identified from LRIS spectra obtained in May
1997, its spectacular morphology was not appreciated until we obtained \textit{JWST}
imaging (Figure \ref{fig:cc50_rgb}) as ``pre-images'' to provide precise astrometry for
design of a NIRSpec MSA configuration, discussed in more detail in Section
\ref{sec:morph_ana}.

Figure \ref{fig:gws_redshifts} shows the redshift histogram for all 334 spectroscopically
identified galaxies with $2.5 < z < 3.6$ over the full $15\arcmin\times15\arcmin$ GWS LBG
survey field. CC50 resides in the significant overdensity\footnote{Note that the GWS field
was not selected to target any particular object or structure. It was initially selected
because the region was among the most extensively imaged by \textit{HST} at the time, and
because the field encompassed one of the survey regions of the Canada--France Redshift
Survey \citep{Lilly1995_intro, Lilly1995_lum_func}, which included galaxies with $I \leq
22.5$ out to $z \sim 1$.} at $z \approx 2.911\pm0.017$ indicated in purple (this is also
clearly present, but less statistically significant, in the redshift histogram presented
in \citealt{Steidel2003} based on a smaller sample, see their figure 11). It turns out
that nearly half of the $2.5 < z < 3.6$ galaxies in the GWS field with
$\log(M_\star/M_\odot) \gtrsim 10.6$ reside in the same overdensity, which contains only
$\sim$12\% of all galaxies shown in Figure \ref{fig:gws_redshifts}.  This is qualitatively
expected in the standard hierarchical model of structure formation, in which the most
massive galaxies preferentially assemble in the most overdense regions of the Universe.
However, despite the concentration of massive galaxies within the $z=2.91$ overdensity,
none of the other identified members exhibits a morphology as remarkable as that of CC50.

\begin{figure}[b]
  \centering
  \includegraphics[width=\columnwidth]{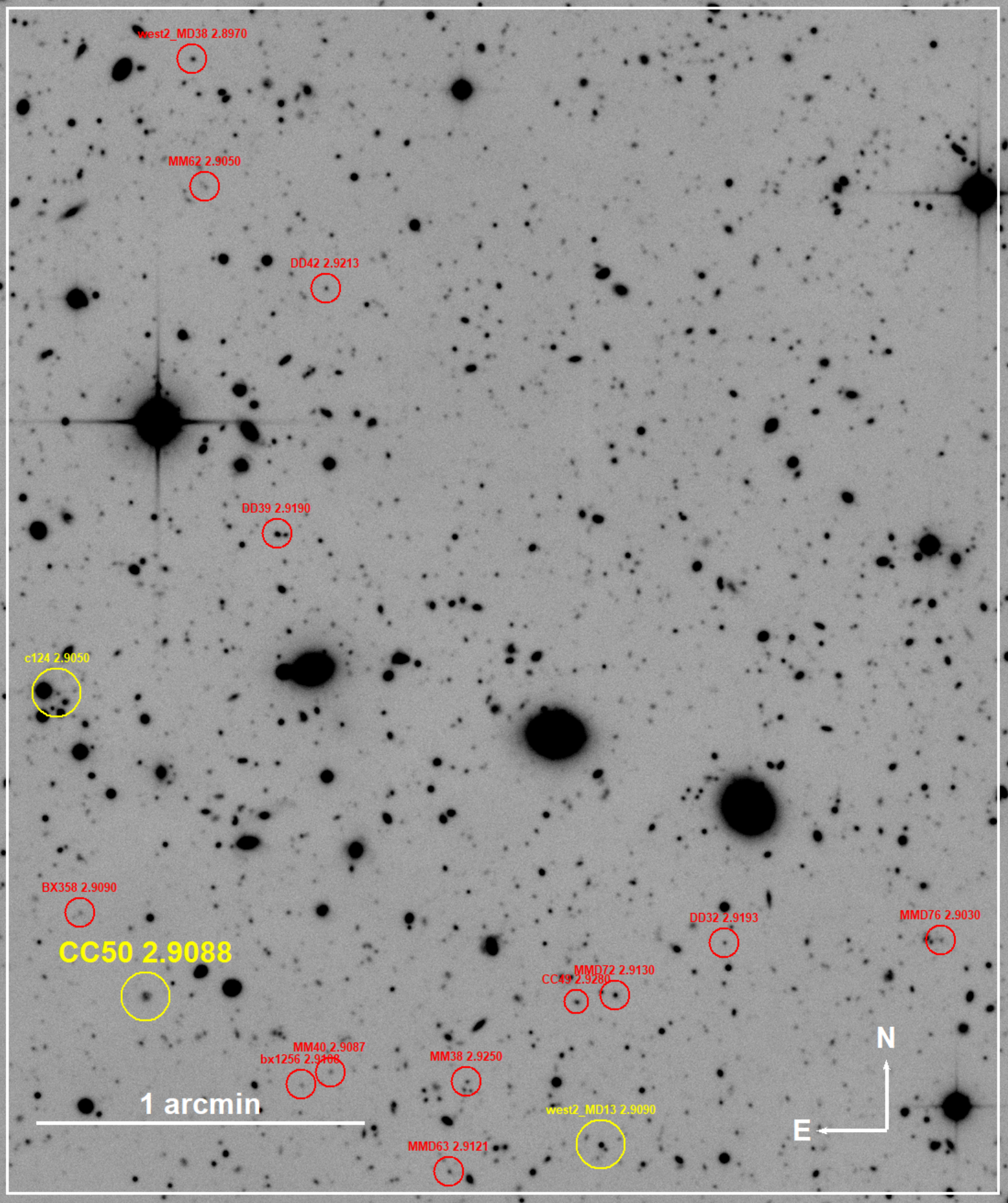}
  \caption{A $3\arcmin \times 4\arcmin$ region of the CFHT Legacy Survey
  \textit{i}$'$-band image \citep{Gwyn2012} showing the locations of 16 protocluster
  members, all of which have spectroscopic redshifts in the interval $z=2.911\pm0.017$
  (i.e., $\pm \sim$1300$\kms$). The three protocluster members with X-ray detections
  (including CC50) are marked in yellow. The distribution of members in this sub-region
  shows clear filamentary structure, with two filaments at nearly right angles appearing
  to converge at the position of CC50.}
  \label{fig:cfht_filaments}
\end{figure}

While a quantitative analysis of the $z=2.91$ overdensity is beyond the scope of this
work, we note that given the similar redshifts and projected positions of galaxies
surrounding CC50 (Figures \ref{fig:gws_redshifts} and \ref{fig:cfht_filaments}), it is
likely to evolve into a massive galaxy cluster by $z \sim 0$; we therefore refer to it as
a ``protocluster'' in what follows. Moreover, like other protoclusters that have been
discovered through blind spectroscopic surveys at similar redshifts---such as 1700+64
\citep[$z=2.30$,][]{Steidel2005, Erb2011} and SSA22 \citep[$z=3.10$,][]{Steidel1998,
Umehata2026a, Umehata2026b}---the overdensity containing CC50 shows clear filamentary
structure. Figure \ref{fig:cfht_filaments} shows a small subsection of the $z=2.91$
protocluster ($\sim$5\% of the total area, $3\arcmin\times4\arcmin = 1.4\times1.9\pMpc$)
that includes CC50 and 15 other identified protocluster members. At least two filaments
appear to converge near CC50, possibly indicating that CC50 lies in a cosmic node, an
environment that may have been important in forming its large disk (discussed further in
Section \ref{sec:formation_pathway}).

Also in common with other known protoclusters at similar redshift, the region near CC50 in
Figure~\ref{fig:cfht_filaments} includes a high fraction of X-ray AGN. CC50 itself was
first identified as an X-ray source by \citet{Nandra2005}, at which time its rest-UV LRIS
spectrum did not reveal obvious AGN signatures; instead, it was classified only as a
galaxy with X-ray emission, following the identification of CC50 as a star-forming galaxy
by {\makeatletter\def\NAT@cmt{---}\makeatother\citet[in fact, it was the only GWS source
in \citealt{Nandra2005} with this classification]{Steidel2003}}. More recently, using
deeper (600\ks) archival \textit{Chandra}/ACIS 0.5--7.0\keV observations, Y.~Ding et al.\
(in prep.)\ measure a rest-frame X-ray luminosity of $\log(L_{\rm x}/\text{erg}\s^{-1}) =
43.48\errs{0.30}{0.24}$.

Two other X-ray AGN are nearby CC50 within the $z=2.91$ structure. GWS-west2\_MD13
($z=2.909$), identified as a Type I (broad-line) quasar by \citet{Steidel2003}, lies near
the southern edge of Figure \ref{fig:cfht_filaments} and has an X-ray luminosity
comparable to that of CC50 ($\log(L_\mathrm{x}/\text{erg}\s^{-1}) =
43.58\errs{0.10}{0.15}$, Y.~Ding et al., in prep.). The other, GWS-c124 ($z=2.905$), is a
newly identified, optically faint and very red source that \textit{JWST}/NIRCam F277W
imaging resolves into two interacting galaxies separated by $\approx\,$$0\farcs35$.
GWS-c124 is approximately 4.5$\times$ brighter than CC50 in the X-ray ($\log(L_{\rm
x}/\text{erg}\s^{-1}) = 44.15\errs{0.10}{0.06}$, Y.~Ding et al., in prep.).

\section{Photometry and SED Modeling}\label{sec:sed}

\begin{deluxetable}{lclrl}
\tablecaption{Broadband photometry of CC50\label{tab:photometry}}
\tabletypesize{\footnotesize}
\tablehead{
    \colhead{Band} &
    \colhead{$m_{\text{AB}}$} &
    \colhead{Instrument} &
    \colhead{$t_{\text{exp}}$ (s)} &
    \colhead{Reference}
}
\startdata
\textit{u}$^*$ & $25.64 \pm 0.10$ & CFHT/MegaCam & 77\,904  & CFHTLS-Deep \\
\textit{g}$'$ & $24.29 \pm 0.10$ & CFHT/MegaCam & 80\,977  & CFHTLS-Deep \\
\textit{r}$'$ & $23.67 \pm 0.10$ & CFHT/MegaCam & 146\,374 & CFHTLS-Deep \\
\textit{i}$'$ & $23.53 \pm 0.10$ & CFHT/MegaCam & 249\,016 & CFHTLS-Deep \\
\textit{z}$'$ & $23.44 \pm 0.10$ & CFHT/MegaCam & 180\,097 & CFHTLS-Deep \\
\textit{J} & $22.81 \pm 0.10$ & \makecell[tl]{CFHT/WIRCam \\ Keck/MOSFIRE} & \makecell[tr]{16\,185 \\ 3\,273} & \makecell[tl]{WIRDS \\ This work} \\
\textit{H} & $22.17 \pm 0.10$ & CFHT/WIRCam & 16\,950 & WIRDS \\
\textit{K}\textsubscript{s} & $21.55 \pm 0.10$ & \makecell[tl]{CFHT/WIRCam \\ Keck/MOSFIRE} & \makecell[tr]{17\,480 \\ 3\,201} & \makecell[tl]{WIRDS \\ This work} \\
F814W & $23.54 \pm 0.15$ & \textit{HST}/WFPC2 & 7\,400 & This work \\
F150W & $22.47 \pm 0.12$ & \textit{JWST}/NIRCam & 773 & This work \\
F277W & $21.27 \pm 0.10$ & \textit{JWST}/NIRCam & 773 & This work \\
3.6\um & $21.00 \pm 0.10$ & \textit{Spitzer}/IRAC & 38\,891 & DAWN \\
4.5\um & $20.67 \pm 0.10$ & \textit{Spitzer}/IRAC & 40\,514 & DAWN \\
5.8\um & $20.51 \pm 0.10$ & \textit{Spitzer}/IRAC & 13\,905 & DAWN \\
8.0\um & $20.38 \pm 0.10$ & \textit{Spitzer}/IRAC & 11\,902 & DAWN \\
\enddata
\tablecomments{All magnitudes are given in the AB system. Minimum photometric
uncertainties of 0.10\magg were enforced to account for systematic errors in cases where
the formal errors were $<\,$0.10\magg. The CFHT/MegaCam, CFHT/WIRCam, and
\textit{Spitzer}/IRAC images are from the Canada--France--Hawaii Telescope Legacy Deep
Survey \citep[CFHTLS-Deep,][]{Gwyn2012}, the WIRCam Deep Survey
\citep[WIRDS,][]{Bielby2012}, and the Cosmic Dawn Survey
\citep[DAWN,][]{EuclidCollaboration2022}, respectively.}
\end{deluxetable}

Table \ref{tab:photometry} summarizes the available photometry for CC50, including new
measurements in the near-IR \textit{J} and \textit{K}\textsubscript{s} bands obtained with
Keck/MOSFIRE \citep{McLean2012} in support of the LyC22 project to supplement the existing
images from CFHT WIRDS \citep{Bielby2012}, as well as new \textit{JWST}/NIRCam images
(Figure \ref{fig:cc50_rgb}), discussed further in Section \ref{sec:nircam}.

We used the photometry of CC50 given in Table~\ref{tab:photometry} to perform SED fits
with \texttt{BAGPIPES} \citep{Carnall2018_BAGPIPES}, adopting a delayed-exponential star
formation history (SFH),
\begin{equation}\label{eq:delayed_tau}
  \text{SFR}(t) \propto
\begin{cases}
  \displaystyle (t - T_0) \exp\left(-\frac{t-T_0}{\tau}\right), & t \geq T_0 \\
  0, &t<T_0
\end{cases},
\end{equation}
where $T_0=t_\text{univ}-\text{(time since SF began)}$ is the cosmic time when star
formation (SF) began and $t_\text{univ}\approx2.19\Gyr$ is the age of the Universe at
$z=2.9088$.

\begin{figure}[htb]
  \centering
  \includegraphics[width=\columnwidth]{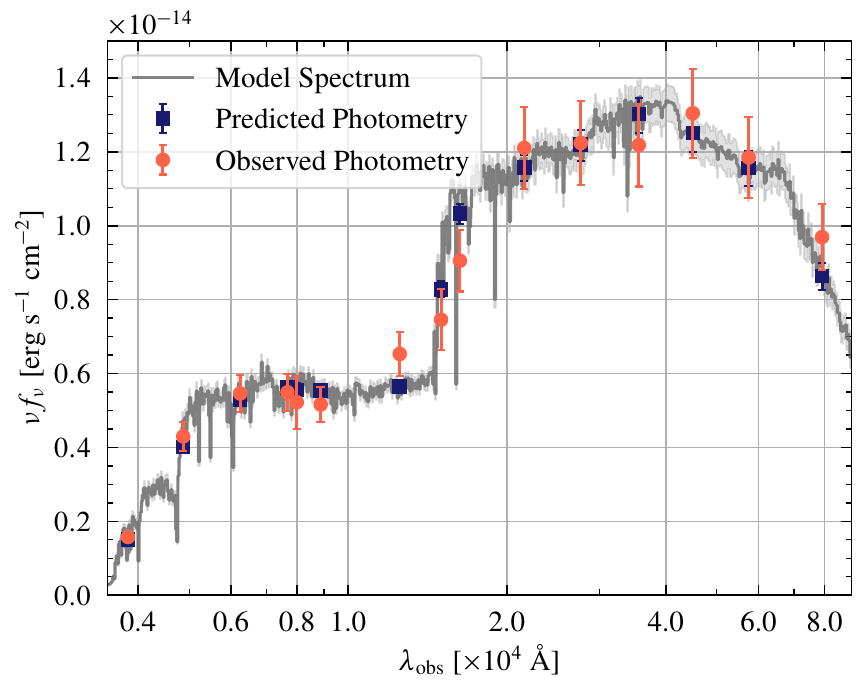}
  \caption{The best-fitting \texttt{BAGPIPES} model with a delayed-exponential SFH. The
  discrepancies near the Balmer break and at 8\um are due to the (unmodeled) AGN emission
  diluting the observed Balmer jump and increasing the rest-frame NIR $\nu f_\nu$ flux.
  Note that the best-fitting stellar mass is unchanged whether or not AGN emission is
  included in the modeling (for reference, the AGN only accounts for $16\%\pm2\%$ of the
  galaxy's total F277W light, see Section \ref{sec:phot_decomp}).}
  \label{fig:bagpipes}
\end{figure}

We used uniform priors with the bounds given in Table \ref{tab:bagpipes_results}. The
adopted stellar metallicity range is motivated by our best-fitting \texttt{pPXF} results
(Section \ref{sec:nuc_stellar_props}). However, allowing the metallicity a larger range of
$[0\Zsun, 1.5\Zsun]$ does not significantly affect the other inferred parameters, and its
best-fitting value ($Z_\star=1.14\errs{0.23}{0.29}\Zsun$) is still consistent with the
\texttt{pPXF}-inferred values. The results are summarized in Table
\ref{tab:bagpipes_results}, and Figure \ref{fig:bagpipes} shows the best-fitting
\texttt{BAGPIPES} model. We do not include a separate nebular component in the SED fits
because \texttt{BAGPIPES} assumes any nebular emission is generated by ionizing radiation
from massive stars, and the inferred stellar population of CC50 is sufficiently mature
that emission line equivalent widths do not---and nebular continuum emission should not
\citep[equation (3)]{Miranda2025}---alter the broadband photometry significantly. Indeed,
refitting the data with nebular emission included and a prior of $\log U \in [-3.5, -1.5]$
changes the values in Table \ref{tab:bagpipes_results} by less than 7\%, with all inferred
parameters remaining within their quoted uncertainties.

\begin{deluxetable}{l c r@{.}l}
\tablecaption{SED fitting results\label{tab:bagpipes_results}}
\tablehead{\multicolumn{1}{c}{Parameter} & Prior & \multicolumn{2}{c}{Value}}
\startdata
$\log(M_\star/M_\odot)$                             & $[9, 13]$ & $11$ & $138\errs{0.035}{0.046}$ \\
SFR ($\mathrm{M}_\odot\yr^{-1}$)                    & N/A & \multicolumn{2}{c}{$208\errs{29}{23}$} \\
sSFR (Gyr$^{-1}$)                                   & N/A & $1$ & $48\errs{0.39}{0.18}$ \\
Stellar Age (Gyr)                                   & $[0.1, t_\text{univ}]$ & $0$ & $65\errs{0.09}{0.14}$ \\
Stellar Metallicity, $Z_\star$ ($\mathrm{Z}_\odot$) & $[0.7, 0.9]$ & $0$ & $82\errs{0.06}{0.07}$ \\
Dust $A_V$ (mag)                                    & $[0, 2]$ & $1$ & $14\errs{0.07}{0.06}$ \\
$\tau$ (Gyr)                                        & $[0, 10]$ & $5$ & $3\errs{3.3}{2.7}$ \\
Time Since SF Began (Gyr)                           & $[0.1, t_\text{univ}]$ & $1$ & $8\errs{0.3}{0.4}$ \\
\enddata
\tablecomments{The quoted values represent the median, 16th, and 84th percentiles of the
posterior distribution. The errors only reflect uncertainties in the photometry, and do
not include systematic uncertainties in the SFH or SPS models. The ages and metallicities
are mass-weighted. As in the rest of our analysis, \texttt{BAGPIPES} uses BC03 models with
$Z_\odot=0.020$. Values have been converted from the \citet{Kroupa2001} IMF to the
\citet{Chabrier03_imf} IMF where necessary, following the standard prescription in, e.g.,
\citet{Madau2014}. The SFR and sSFR are parametric estimates from Equation
\eqref{eq:delayed_tau}. $A_V$ is the dust attenuation assuming the \citet{Calzetti2000}
relation.}
\end{deluxetable}

Both the \texttt{BAGPIPES} SED fit and ``full-spectrum'' fits with \ppxf (Section
\ref{sec:nuc_stellar_props}) indicate that CC50 hosts a relatively mature stellar
population. The best-fitting stellar mass for CC50 also agrees with the estimate from
\texttt{GalfitS}\footnote{\url{https://github.com/RuancunLi/GalfitS-Public}, though we use
a more up-to-date internal version.}, a tool that can simultaneously fit imaging and SEDs
with spectral information, and can decompose the SED into AGN and host galaxy
contributions. These conclusions (i.e., the relative maturity of CC50's stellar population
and its stellar mass) are insensitive to the choice of SFH.

The specific star formation rate (sSFR) of $1.48\errs{0.39}{0.18}\Gyr^{-1}$ (Table
\ref{tab:bagpipes_results}) places CC50 on the star-forming ``main sequence'' at
$z\sim2\text{--}3$, somewhat below the median value of $2.4\Gyr^{-1}$ but well within the
intrinsic scatter of $\pm0.3$\dex \citep[e.g.,][]{Strom2017_KBSS}. Note that the quoted
star formation rate (SFR) in Table \ref{tab:bagpipes_results} is the SFR averaged over the
past 100\Myr.

\section{Morphological Analysis}\label{sec:morph_ana}

\subsection{\textit{JWST}/NIRCam Imaging}\label{sec:nircam}

\begin{figure}[b]
  \centering
  \includegraphics[width=\columnwidth]{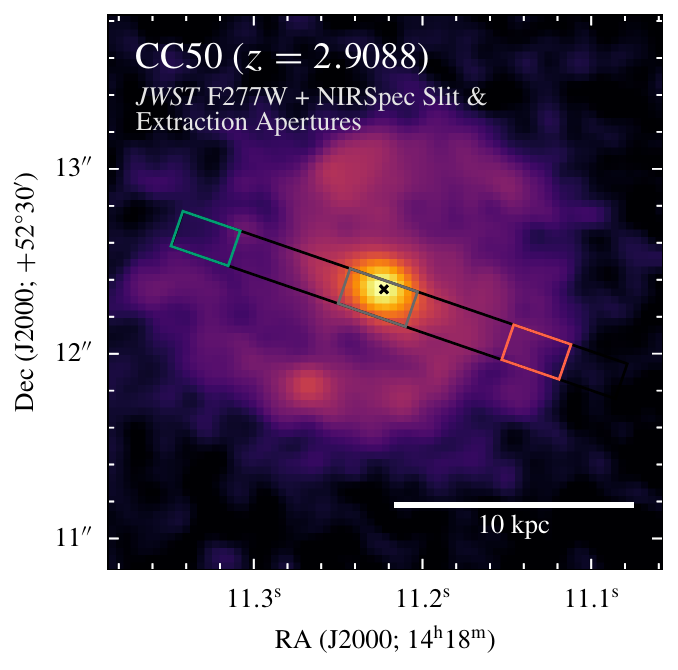}
  \caption{\textit{JWST}/NIRCam F277W image of CC50, showing the full MSA slit coverage
  from the standard three-shutter nod sequence (black rectangle) and the three 1D
  extraction apertures (coloured rectangles). The black ``$\times$'' marks the location of
  the central AGN.}
  \label{fig:cc50_f277w}
\end{figure}

We obtained \textit{JWST}/NIRCam imaging for CC50 as part of the Cycle 1 \textit{JWST}
``LyC22'' program (GO-1869, PI:\ D.~Schaerer), a \textit{JWST} spectroscopic survey of 117
star-forming galaxies at $z\sim3$. LyC22 was designed to explore the relationship between
the rest-optical nebular spectra of star-forming galaxies and their Lyman-continuum (LyC)
properties for a sample with existing or planned LyC measurements. NIRCam observations
covering a $5\farcm7 \times 4\farcm9$ region of the GWS field were obtained in the F150W
and F277W filters as relatively shallow ``pre-images'' to provide precise astrometry
required for the design of NIRSpec MSA configurations. The NIRCam pointing included a
large number of galaxies with measured spectroscopic redshifts in the range optimal for
the LyC22 program ($2.7 \le z \le 3.6$), including CC50.  Inspection of the GWS F277W
image revealed that CC50 appeared to possess an unusually mature ``grand-design'' spiral
morphology (Figure~\ref{fig:cc50_f277w}). Given that CC50 fell within the optimal LyC22
redshift range, we ensured that it was included as one of the 45 objects observed on the
MSA mask configuration for NIRSpec spectroscopy.

The \textit{JWST} images in the GWS field were not intended to support morphological
analysis of the LyC22 sample ($<\,$800\s total integration time in each filter), but the
brightness of CC50 in F277W (Table~\ref{tab:photometry}) and the spatial resolution of the
F277W image ($\approx\,$$0\farcs1$) allows for some useful measurements, detailed in the
rest of this section\footnote{The spiral structure of CC50 is much less apparent in the
NIRCam F150W image. This is in part due to the rest-frame wavelengths probed, but also
because the F150W image is badly affected by detector noise and $1/f$ systematics due to
the finer pixel scale of the NIRCam short-wavelength channel and the lack of redundancy in
the short-exposure nod pattern used for the observations.}.

\subsection{Isophotal Fitting}\label{sec:isophotal_fitting}

\begin{figure}[tb]
  \centering
  \includegraphics[width=\columnwidth]{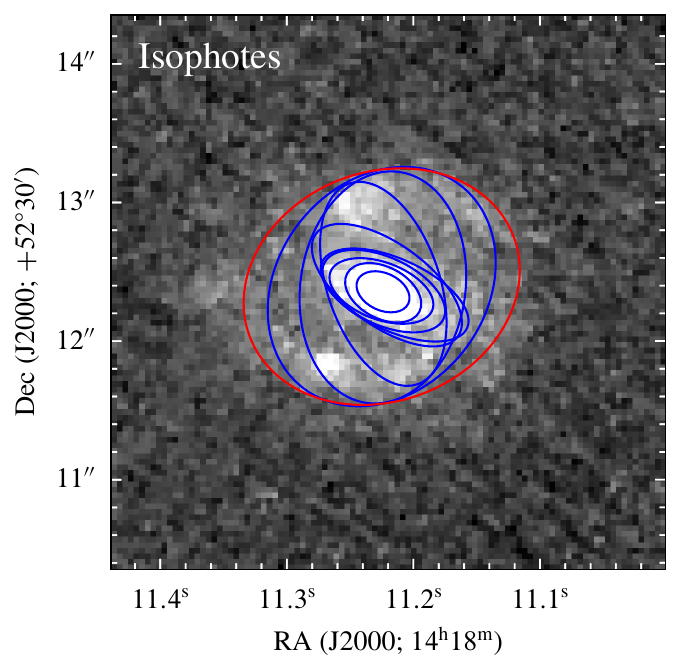}
  \caption{Isophotes of CC50's F277W photometry. The red contour indicates the isophote
  used to obtain the inclination and position angle of the galaxy. The inner isophotes
  suggest the presence of a bar.}
  \label{fig:isophotes}
\end{figure}

To constrain the disk geometry, we determined the inclination and position angle of CC50
by fitting elliptical isophotes to the image using the method of \citet{Jedrzejewski1987},
as implemented in \texttt{photutils} (Figure \ref{fig:isophotes}).

We converted the measured ellipticity of the red isophote in Figure \ref{fig:isophotes},
$e \coloneq 1-b/a = 0.188 \pm 0.020$, to an inclination $i$ following the standard
procedure in, e.g., \citet[section 7.2.1, equation 11]{Jacoby1992}:
\begin{equation}\label{eq:inclination}
  \cos^2 i = \frac{(b/a)^2 - \alpha^2}{1 - \alpha^2}
  \implies i = 35.7\degree\pm2.0\degree,
\end{equation}
where $b/a$ is the observed semiminor-to-semimajor axis ratio and $\alpha$ is the
theoretical axis ratio for an edge-on system. As is common, we assumed a thin disk
geometry such that $\alpha=0$ in Equation \eqref{eq:inclination}. Varying $\alpha$ from 0
to 0.3 changes the inferred inclination by less than the quoted uncertainty.

The position angle of the red isophote, which defines the direction of the projected major
axis of the galaxy, is:
\begin{equation}
  \text{PA} = 110.8\degree\pm3.4\degree \text{ east of north.}
\end{equation}

Finally, the inner, highly elliptical isophotes in Figure \ref{fig:isophotes} suggest the
presence of a stellar bar in CC50 (see also Figure \ref{fig:cc50_f277w} and the following
section).

\subsection{Photometric Decomposition}\label{sec:phot_decomp}

\begin{figure*}[tbp]
  \centering
  \includegraphics[width=\textwidth]{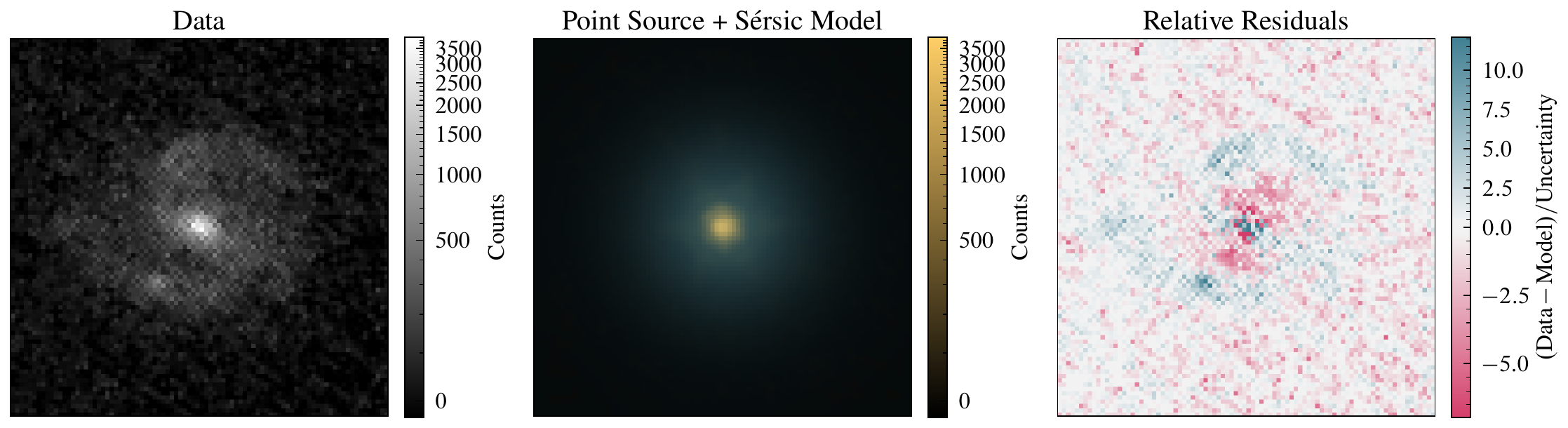}
  \includegraphics[width=\textwidth]{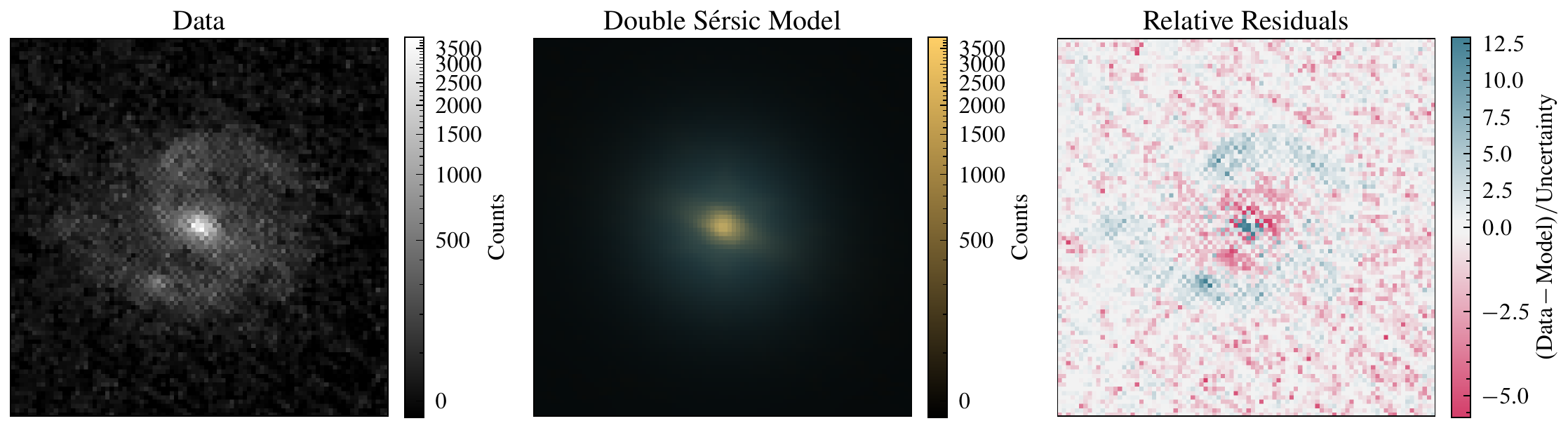}
  \caption{\emph{(Top)} Point source + \sersic fit to the F277W photometry of CC50,
  representing an AGN + disk. \emph{(Bottom)} Double \sersic fit to the same data,
  appearing to trace an inner bar and an outer disk. Neither fit is intended to model
  CC50's spiral structure. The two components in each model are shown in different
  colours.}
  \label{fig:morph_decomposition}
\end{figure*}

To model the light profile of CC50, we considered two decompositions:\ a point source with
an underlying elliptical \sersic component, and a bar/bulge--disk model consisting of two
elliptical \sersic profiles.

We first measured the effective point spread function (PSF) of the data using
\texttt{photutils 2.2.0} \citep{photutils}. To construct the PSF model, we selected six
bright, unsaturated stars located far from the edges of the F277W mosaic. We refined their
initial positions with the \texttt{DAOFIND} algorithm \citep{Stetson87_daophot_computer}
and extracted $81\times81$ pixel cutouts of the stars. These background-subtracted cutouts
were then combined following the methods of \citet{Anderson00_toward_high-precision} and
\citet{Anderson16_empirical_models} to produce the effective PSF.

We then estimated the uncertainties in the image following the approach from
\texttt{photutils}:
\begin{equation}\label{eq:tot_phot_uncer}
  \sigma_\text{tot}(t) = \sqrt{\sigma_\text{bkg}^2(t) + \max(0, I)},
\end{equation}
where $\sigma_\text{bkg}(t)$ is the background uncertainty and $I$ is the
background-subtracted data with an effective gain of unity, such that $\max(0,I)$
approximates the source Poisson variance. Using $\max(0,I)$ prevents pixels with negative
counts from being assigned artificially small uncertainties.

Finally, we input the effective PSF, the F277W uncertainty map, and the
background-subtracted F277W image of CC50 into \texttt{pysersic}
\citep{Pasha23_pysersic_python} to fit \sersic profiles and point source components to the
data. We consider both a point source + \sersic model and a double \sersic decomposition,
adopting the default priors in most cases---a combination of uniform, Gaussian, and
truncated Gaussian distributions---except for the \sersic index. For the disk
component---that is, the single \sersic profile in the point source + \sersic fit or the
outer \sersic component in the double \sersic fit---we adopted a truncated normal prior on
the \sersic index centered at $n=1$ with standard deviation $\sigma_n=1$. For the inner
\sersic component, representing either a bar or a bulge, we used a truncated normal prior
centered at $n=4$ with $\sigma_n=1$. In both cases, the prior was bounded to $0.5 \leq n
\leq 8$. To estimate the posterior, we adopt a Student's $t$ log-likelihood:
\begin{equation}
  \mathcal{L}_{t} \propto \frac{\nu+1}{2} \sum_i
  \ln\!\left[1 + \frac{2(d_i-m_i)^2}{\nu(\nu-2)\sigma_i^2}\right],
\end{equation}
where $d_i$, $m_i$, and $\sigma_i$ are the observed flux, model flux, and root-mean-square
uncertainty in pixel $i$, respectively, and the degrees of freedom are fixed to the
hard-coded value $\nu=5$. The heavier tails of the Student's $t$-distribution relative to
a Gaussian reduce the influence of large residuals, making the fit more robust to
outliers. We note that the final fits are generally insensitive to our choice of priors,
and inspection of the posteriors show them to be well-converged.

Table \ref{tab:morph_params} presents the \sersic indices and effective (i.e., half-light)
radii of the best-fitting models, shown in Figure \ref{fig:morph_decomposition}. Note that
these fits do not attempt to model the spiral structure of CC50.

\begin{deluxetable}{l r@{.}l c}[htb]
\tablecaption{\sersic indices and half-light radii \label{tab:morph_params}}
\tablehead{
\multicolumn{1}{c}{Component} & \multicolumn{2}{c}{$n$} & $\reff$ [kpc]
}
\startdata
Disk (Point Source + \sersic)  & $0$&$67\errs{0.02}{0.02}$ & $4.99\errs{0.05}{0.05}$ \\
Inner Profile (Double \sersic) & $7$&$20\errs{0.51}{0.53}$ & $0.58\errs{0.08}{0.07}$ \\
Outer Profile (Double \sersic) & $0$&$68\errs{0.02}{0.02}$ & $5.34\errs{0.09}{0.09}$ \\
\enddata
\tablecomments{Best-fitting intrinsic (i.e., deconvolved) parameters and associated
1$\sigma$ uncertainties for each \sersic component in Figure
\ref{fig:morph_decomposition}. The inner component in the double \sersic fit appears to
trace a bar in CC50. Note that \reff is the half-light radius measured along the semimajor
axis of the galaxy (i.e., not a ``circularized'' radius).}
\end{deluxetable}

From Figure \ref{fig:morph_decomposition}, we see that both decompositions yield similar
fits to the data. In particular, the outer \sersic component in the double \sersic model
and the sole \sersic component in the point source + \sersic model have nearly identical
parameters, with $n\approx0.7$ and $\reff\approx5\kpc$, consistent with a disk-like
component. We adopt $n = 0.68\errs{0.03}{0.03}$ and $\reff=5.2\errs{0.3}{0.2}\kpc$ as
representative values for CC50's disk, where the errors span the range of the two fits in
Table \ref{tab:morph_params}.

Similar to what we found from the isophotal fits, the inner component of the double
\sersic fit appears to trace a highly elliptical ($b/a=0.153$) bar in CC50, with a very
steep \sersic index to account for a point-like source---the AGN---at the galaxy center.
From the point source + elliptical \sersic fit, we find that the AGN contributes only
$16\% \pm 2\%$ of the galaxy's F277W light, corresponding to an apparent AB magnitude of
\begin{equation}
  m_{\text{F277W},\text{AGN}} = 23.26\pm0.14\magg.
\end{equation}
Thus, the AGN does not overwhelm the stellar light of the host galaxy, consistent with our
detection of both the stellar continuum and AGN emission lines in the nuclear region of
CC50 (Section \ref{sec:physical_conditions}).

\subsection{The High-Redshift Size--Mass Relation}\label{sec:size-mass_relation}

\begin{figure}[htb]
  \centering
  \includegraphics[width=\columnwidth]{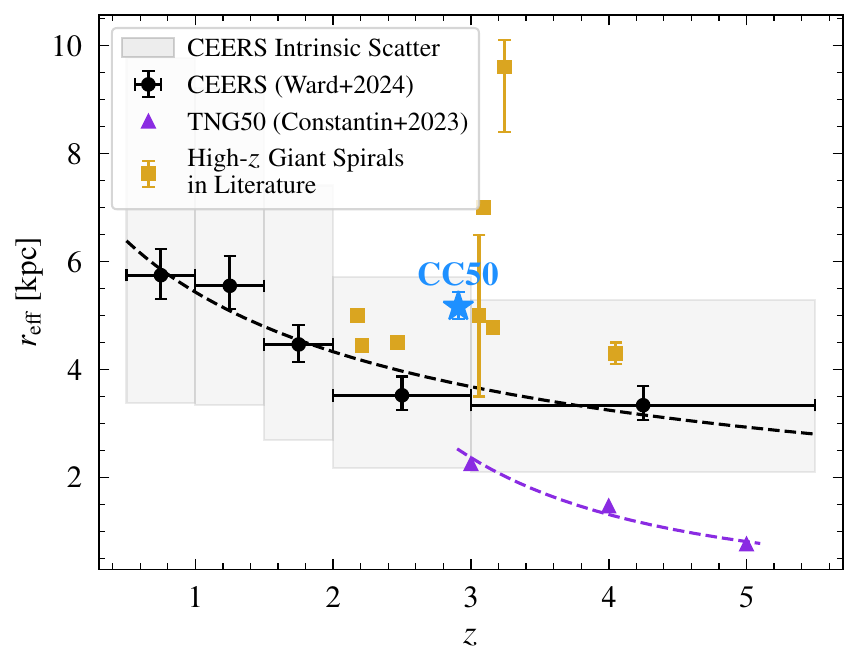}
  \caption{The size--mass relation for a galaxy of CC50's mass ($M_\star =
  1.38\errs{0.11}{0.14}\times10^{11}\Msun$). The black points give the fit from
  \citet[table 1]{Ward2024} and the shaded area shows the range encompassed by the
  intrinsic scatter in the relation. The purple triangles are predicted values from the
  TNG50 simulations \citep[table 4 and equation 2]{Constantin2023}. The dashed lines give
  a power law fit of the form $\reff = r_{\text{eff},0}(1+z)^\beta$, with
  $(r_{\text{eff},0}=8.01\errs{0.96}{0.86}\kpc, \beta=-0.56\errs{0.11}{0.10})$ for the
  CEERS points and $(r_{\text{eff},0}=91.73\kpc, \beta=-2.64)$ for the TNG50 points.
  CC50's \reff is substantially larger than the average observed or simulated
  star-\allowbreak{}forming galaxy of the same stellar mass at $z\sim3$, but is within the
  intrinsic scatter of the CEERS relation. The gold squares show the \reff values of the
  giant spirals listed in Table \ref{tab:superspirals}. Because these literature giant
  spirals have different stellar masses than CC50, they should not be compared directly
  with the black or purple curves; they are included only for visual comparison with
  CC50.}
  \label{fig:ceers_tng50_cc50}
\end{figure}

Following \citet{Umehata2025}, we show how CC50 compares with typical star-forming
galaxies from the CEERS/\emph{JWST} survey \citep[$N=2450$ galaxies]{Ward2024} and with
mock CEERS observations of simulated galaxies from TNG50 \citep[$N=1238$
galaxies]{Constantin2023} in Figure \ref{fig:ceers_tng50_cc50}. For comparison with CC50's
\reff only, Figure \ref{fig:ceers_tng50_cc50} also includes other high-redshift giant
spirals identified in the literature (Section \ref{sec:compare_giant_spirals}). Because
these galaxies have different stellar masses than CC50, their fiducial \reff vs.~$z$
curves will differ and the points should not be directly compared with the CEERS or TNG50
curves.

At the stellar mass of CC50, $\log(M_\star/M_\odot) = 11.14\errs{0.04}{0.05}$, the
observed CEERS relation gives $\reff=3.73\errs{0.20}{0.18}\kpc$ at $z=2.9088$. CC50 is
therefore larger than the typical star-forming galaxy at the same stellar mass and
redshift by a factor of $\approx$1.4, though it remains within the substantial intrinsic
scatter of the CEERS relation---a factor of $\approx$1.6 at $2 < z < 3$. In contrast,
TNG50 consistently underpredicts the sizes of high-$z$ star-forming galaxies\footnote{The
purple curve plotted in Figure \ref{fig:ceers_tng50_cc50} is for mock observations in
F200W. The only other simulated bandpass is F356W, which yields nearly the same size--mass
relation at $z\sim3$. F277W is not simulated by \citet{Constantin2023}.}; when
extrapolated to the redshift of CC50, the predicted $\reff=2.52\kpc$ for CC50 is lower
than its observed value ($\reff=5.2\errs{0.3}{0.2}\kpc$) by a factor of $\approx\,$2. It
should be noted, however, that galaxies as massive as CC50 are rare in both observations
and simulations (see, e.g., \citealt[figure 1]{Ward2024}; \citealt[table
1]{Constantin2023}), so the predicted size--mass relations depend substantially on
extrapolations from lower-mass systems. Nonetheless, CC50 appears to be among the largest
and most massive star-forming galaxies known at this epoch of cosmic history.

\section{The Physical Conditions Within CC50}\label{sec:physical_conditions}

\subsection{\textit{JWST}/NIRSpec MSA Spectra \& Reduction}\label{sec:jwst_spec_reduction}

\begin{figure*}[tbp]
  \centering
  \includegraphics[width=\textwidth]{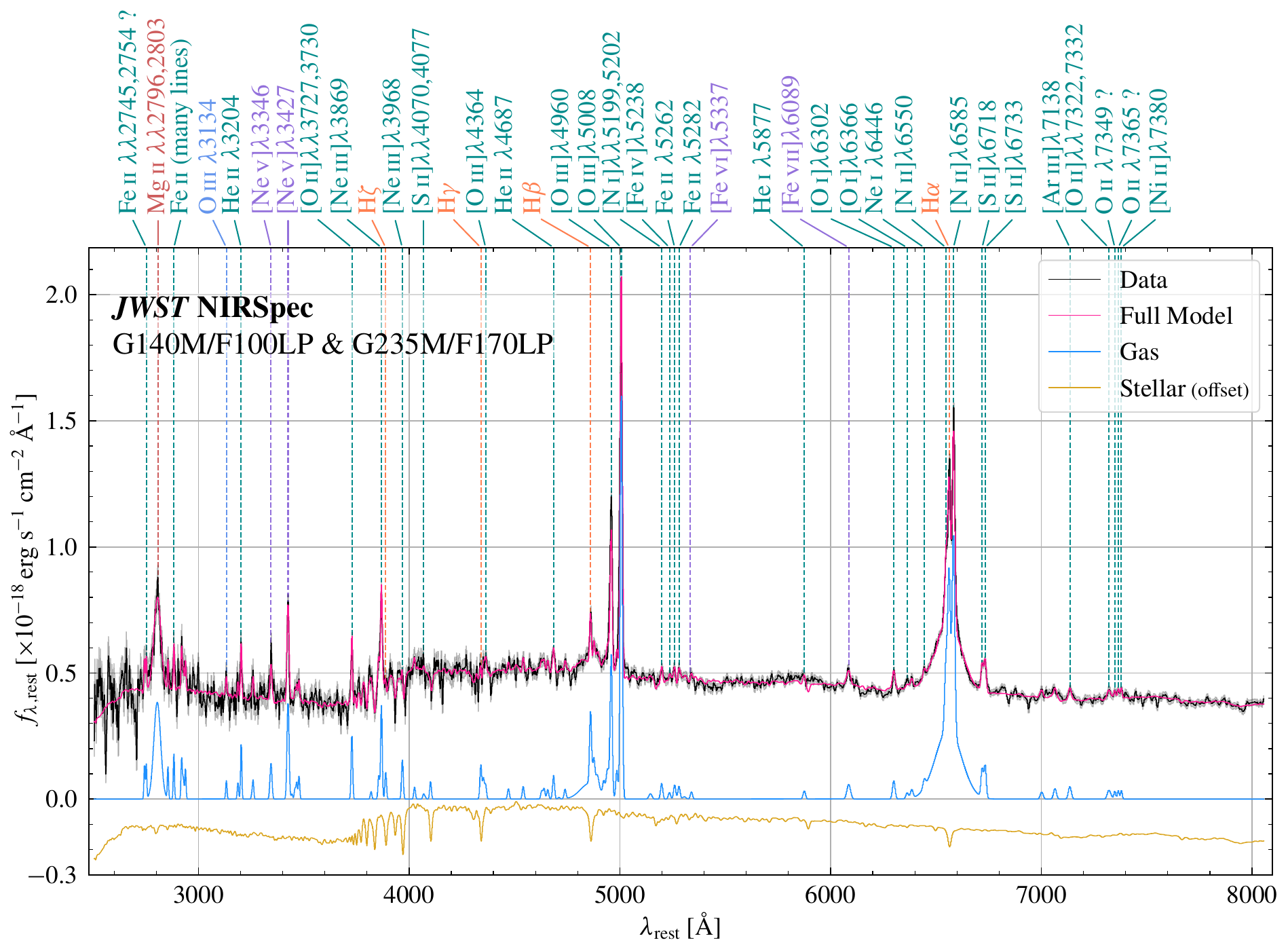}
  \caption{Full-spectrum fit to the \textit{JWST}/NIRSpec spectrum of CC50's nuclear
  region (the grey rectangle in Figure \ref{fig:cc50_f277w}), using Gaussian profiles for
  the emission lines and BC03 SPS models with a Chabrier IMF, the MILES stellar library,
  and Padova 1994 isochrones for the stellar continuum, following the procedure described
  in Sections \ref{sec:nuc_stellar_props} and \ref{sec:neb_kinematics}. The velocities and
  linewidths of the narrow \textcolor{darkcyan}{nebular} lines are tied together,
  including the \textcolor{cornflowerblue}{Bowen fluorescence} lines. The narrow
  \textcolor{mediumpurple}{coronal} lines, the broad Balmer components (i.e.,
  \textcolor{coral}{\Ha}, \textcolor{coral}{\Hb}), and the broad
  \textcolor{indianred}{\Mgii} doublet are additionally fitted as separate groups, as
  described in the text. Line ratios are enforced when they are fixed by atomic physics.
  Not all lines are labelled.}
  \label{fig:spec_nuclear}
\end{figure*}

As part of the LyC22 survey, we obtained \textit{JWST}/NIRSpec MSA spectroscopy of CC50 in
two medium-resolution ($R\sim1000$) grating/filter combinations:\ 9.12\hr with
G140M/F100LP (0.97--1.84\um) and 8.75\hr with G235M/F170LP (1.66--3.07\um). The
observations used the IRS\textsuperscript{2} readout mode to reduce $1/f$ noise
\citep{Rauscher2012} and the standard three-shutter nod pattern, such that the
three-shutter slitlet spans five shutter positions on the sky over the full nod sequence.
Figure \ref{fig:cc50_f277w} shows CC50 with the total NIRSpec/MSA footprint outlined by a
black rectangle; the coloured apertures correspond to the locations of the 1D spectral
extractions discussed below.

To reduce the \textit{JWST} spectra, we retrieved the Level 1 calibrated data produced
using the official \textit{JWST} calibration pipeline from the Mikulski Archive for Space
Telescopes (MAST)\footnote{See \url{https://archive.stsci.edu/} and
\url{https://astroquery.readthedocs.io/en/latest/mast/mast.html}.}. These preliminary data
products are corrected for various detector artifacts, including bad pixels, dark current,
count rate nonlinearity, etc.

Levels 2 and 3 of the data reduction were performed using the \texttt{msaexp 0.9.11}
\citep{Brammer23_msaexp}, \texttt{grizli 1.13.1} \citep{Brammer23_grizli}, and
\texttt{jwst 1.15.1} \citep{Bushouse24_jwst_calibration} packages. Importantly, however,
we have not used the standard background subtraction procedure because this method
estimates the background in one MSA slitlet using the light through the other slitlets;
since CC50 extends across the full slit length (cf.\ Figure \ref{fig:cc50_f277w}), this
approach would result in significant self-subtraction. We describe our custom procedure
below, where we used the Calibration References Data System (CRDS) context
\texttt{jwst\_1464.pmap}.

Using \texttt{msaexp}, we first corrected each exposure for $1/f$ noise, cosmic ray
``snowballs'', and residual bias, followed by flat fielding, bar shadow correction, and
wavelength and flux calibration. We did not apply the default path loss correction because
we correct for wavelength-dependent path losses later, after we extract the 1D spectra.
The slitlets were drizzled onto a common spectral grid to build the final 2D spectrum used
for extraction. We applied the same reduction, using identical parameters, to a second set
of nearby MSA slitlets that were placed on an empty region of sky at a similar position in
the dispersion direction to CC50's slitlets. We used these slitlets to estimate the
background.

Next, we used the optimal extraction method \citep{Horne1986} to create 1D spectra of CC50
from the G140M and G235M data, and we applied the same extraction trace to the background
slitlets. For each grating, we subtracted the background 1D spectrum from the science 1D
spectrum and combined the G140M and G235M data into a single logarithmically-sampled
spectrum. For reference, the wavelength sampling is
$\Delta\lambda\approx8.735\AA\approx147\kms$ near the midpoint of the wavelength grid at
$\lambda_\text{mid}\approx1.78\um$. When combining the two gratings, we rescaled the flux
in the overlapping wavelength region so that the G140M spectrum matched the higher
signal-to-noise (\sn) G235M spectrum, with weights set by the signal-to-noise ratios of
the two spectra. We repeated this 1D extraction procedure for three locations:\ the
nuclear region of CC50 (the grey rectangle in Figure \ref{fig:cc50_f277w}), which contains
the AGN, and two off-nuclear regions (the green and orange rectangles in Figure
\ref{fig:cc50_f277w}):\ one to the northeast (NE) and one to the southwest (SW), which
contain the most prominent \Ha and \Nii emission outside the nucleus.

Finally, we applied a wavelength-dependent path loss correction only to the
background-subtracted nuclear spectrum, assuming that a point source is present at the AGN
location within the slit. This correction accounts for AGN flux losses associated with the
source's position within the slit, and ranges from $\approx\,$5\% at the shortest observed
wavelengths to $\approx\,$10\% at the longest wavelengths. We did not apply path loss
corrections to the off-nuclear spectra because the available corrections assume either a
point source or spatially uniform emission, neither of which is appropriate for CC50's
off-nuclear emission. Moreover, our subsequent analysis does not rely on their absolute
fluxes, but only on the \Nii/\Ha ratios, their line centroids, and line widths, all of
which are largely unaffected by path loss correction.

Figure \ref{fig:spec_nuclear} shows the extracted nuclear spectrum and its decomposition
into the stellar continuum and various emission lines, as described in the following
sections.

\subsection{Rare High-Ionization Forbidden Lines}\label{sec:high_ion_lines}

CC50 exhibits a remarkable assortment of high-ionization forbidden lines, including \Nev,
\Fevii, and \Fevi (see Figure \ref{fig:spec_nuclear}), which all have ionization
potentials $\geq\,$75\eV. These lines are uncommon in high-redshift galaxy
spectra\footnote{\Nev is commonly observed in low-redshift AGN, but this line is often
undetected in high-$z$ AGN spectra from \textit{JWST} \citep[e.g.,][]{Scholtz2025,
Zucchi2026}.}, and the detection of several such species in a single object is
particularly unusual \citep[for statistical discussions of their occurrence,
see][]{Cleri2023, Tang2025}. In this case, the small \textit{JWST}/NIRSpec MSA apertures
may have worked to our advantage by reducing the relative contribution of the surrounding
stellar continuum and lower-ionization emission, thereby increasing the contrast of these
weak coronal lines and making their detection possible.

Most interesting are the lines from highly-ionized Fe, which have been proposed to
originate near the inner surface of the AGN dust torus and are visible only if our line of
sight to the inner torus wall is unobscured \citep{Murayama1998, Nagao2001, Rose2011}.
Sublimation of dust grains at the inner torus releases iron into the gas phase, enhancing
Fe-line emission, and the high critical densities of these transitions allow the narrow
forbidden lines to remain visible despite the high gas densities near the torus
\citep{Rose2011}.

Additionally, the unusual strength of the \Nev and \Fevii emission in Figure
\ref{fig:spec_nuclear} may reflect relatively little dust obscuration along our line of
sight to the torus \citep{Rose2011}. This scenario is consistent with the low extinction
we infer for the NLR from the Balmer decrement (Section \ref{sec:neb_kinematics}).

\subsection{Nuclear Stellar Properties}\label{sec:nuc_stellar_props}

To determine the best-fitting stellar continuum, we masked the three broad lines present
in the spectrum (i.e., \Ha, \Hb, and \Mgii) and used \texttt{pPXF 9.4.2}
\citep{Cappellari17_ppxf,Cappellari23_full_spectrum} to jointly fit the stellar continuum
and narrow emission lines only; we fit all emission lines, including the broad components,
in Section \ref{sec:neb_kinematics} after the stellar continuum has been
fit\footnote{Fitting the stellar and gas kinematics separately is the recommended approach
when using \texttt{pPXF} \citep{Cappellari17_ppxf}.}. Masking the broad lines was
necessary because they adversely affect the fit, even when separate broad components and
additional constraints were included in the \texttt{pPXF} model. We also provided an
extensive narrow-line list to \texttt{pPXF} to prevent the stellar continuum from being
biased high by line emission, and enforced line ratios when they are well constrained by
atomic physics (e.g., $\Nii \lambda\lambda6550,6585\AA$, $\Oiii
\lambda\lambda4960,5008\AA$).

For the stellar continuum, we adopted the BC03 \citep{bc03} stellar population synthesis
(SPS) models. They use a \citet{Chabrier03_imf} initial mass function (IMF) with an upper
mass cutoff of 100\Msun and a lower mass cutoff of 0.1\Msun. The models are based on the
MILES stellar library \citep{FalconBarroso11_updated_miles} and use the Padova 1994
evolutionary tracks \citep{Bertelli94_theoretical_isochrones}. BC03 assumes a solar
metallicity of $Z_\odot = 0.020$. We limited the maximum age of the stellar populations to
be the age of the Universe at $z=2.9$, roughly 2.19\Gyr, and we converted the BC03 air
wavelengths into vacuum to match our data. Additionally, to explore the sensitivity of SPS
model metallicities in our final best-fitting metallicity estimate, we ran three fits:\
one without bounding the metallicities, one with a minimum stellar metallicity of
$Z_\star^\text{min} = 0.2\Zsun = 0.004$, and a third with $Z_\star^\text{min} = 0.4\Zsun =
0.008$.

Note that \texttt{pPXF} broadens the stellar templates to match the instrumental
resolution of the spectrum. The instrumental resolution as a function of wavelength was
determined using the NIRSpec dispersion
curves\footnote{\label{fn:nirspec_dispersion_curves}\url{https://jwst-docs.stsci.edu/jwst-near-infrared-spectrograph/nirspec-instrumentation/nirspec-dispersers-and-filters\#NIRSpecDispersersandFilters-DispersioncurvesfortheNIRSpecdispersers}}.
For wavelengths falling on both the G140M and G235M gratings, we used the average
resolution $\Delta\lambda_\text{avg} = (\Delta\lambda_\text{G140M} +
\Delta\lambda_\text{G235M})/2$ as the nominal wavelength resolution at that point. The
effective dispersion curve of our combined G140M + G235M spectrum was supplied to \ppxf.

Finally, following the MaNGA (Mapping Nearby Galaxies at Apache Point Observatory) data
reduction pipeline, we included an eighth-degree multiplicative Legendre polynomial in the
\texttt{pPXF} fits to account for residual flux calibration inaccuracies, continuum-shape
mismatches, the effects of extinction, and limitations in the stellar population models
\citep{Cappellari17_ppxf, Belfiore19_data_analysis, Westfall19_data_analysis}. Since we
are primarily interested in extracting stellar population properties with \texttt{pPXF},
we did not include any additive Legendre polynomials to the fit, which would otherwise
change absorption line strengths in the stellar templates \citep{Cappellari17_ppxf}.
Likewise, we applied mild regularization (\texttt{regul=10}) to the stellar population
inference to suppress spurious, overly sharp features in our non-parametric star formation
histories \citep[i.e., we damp high-frequency modes in the
solution,][]{Cappellari17_ppxf}, which is often recommended for individual spectral fits
\citep{Cappellari23_full_spectrum}.

\begin{deluxetable}{lccc}[tb]
\tablecaption{Stellar properties of the nuclear region\label{tab:ppxf_properties}}
\tablehead{
\multicolumn{1}{c}{{[}$Z_\star^\text{min}${]}} & {[}None{]} & {[}0.2\Zsun{]} & {[}0.4\Zsun{]} \\
\multicolumn{1}{c}{Parameter} & Value & Value & Value
}
\startdata
Velocity Dispersion, $\sigma_\star$ (km$\s^{-1}$) & $207\errs{41}{33}$ & $227\errs{42}{35}$ & $224\errs{40}{31}$ \\
Stellar Metallicity, $Z_\star$ ($\text{Z}_\odot$) & $0.80\errs{0.32}{0.19}$ & $0.84\errs{0.32}{0.20}$ & $0.76\errs{0.14}{0.05}$ \\
Stellar Age (Gyr) & $0.81\errs{0.14}{0.10}$ & $0.97\errs{0.13}{0.14}$ & $0.95\errs{0.08}{0.09}$ \\
\enddata
\tablecomments{Properties inferred from \texttt{pPXF} full-spectrum fitting with BC03 SPS
models. Stellar velocity dispersions, $\sigma_\star$, are corrected for instrumental
broadening. Stellar metallicities, $Z_\star$, and ages are mass-weighted. The SPS models
assume $Z_\odot = 0.020$. $[Z_\star^\text{min}]$ refers to the minimum stellar metallicity
allowed in the \texttt{pPXF} fits (e.g., $[Z_\star^\text{min}]=[\text{None}]$ means no
minimum stellar metallicity is enforced). The nominal values and uncertainties represent
the median, 16th, and 84th percentiles of 100 bootstrapping iterations with \ppxf.}
\end{deluxetable}

Table \ref{tab:ppxf_properties} lists the best-fitting mass-weighted parameters from our
various fits. All runs yielded consistent stellar parameters:\
$\sigma_\star\approx200\kms$, $Z_\star \approx 0.8\Zsun$, and $\text{stellar age} \approx
0.9\Gyr$. We also repeated the analysis using BPASS 2.2.1 SPS models
\citep{bpass2017,bpass2018}, which account for binary stellar evolution; these fits
favoured older stellar populations than those using BC03. Since all fits inferred a mature
stellar population in CC50, we adopted the BC03 results for our analysis because the BC03
models have been extensively used and tested for more than two decades, and binary
evolution of massive stars has a comparatively small effect on the rest-frame optical
continuum of such populations \citep{bpass2018, Eldridge2022}. Specifically, we used the
best-fitting BC03 continuum with no minimum stellar metallicity enforced (i.e.,
$Z_\star^\text{min} = \text{None}$), but the remainder of our analysis is not strongly
sensitive to this choice and our conclusions are unchanged if any of the other
best-fitting stellar continua are adopted instead\footnote{\label{fn:chi2_stellar}The
$\chi^2$ per degree of freedom are also very similar:\ 1.83 for all BC03 fits and
1.85--1.87 for the BPASS fits, respectively.}. We note that the instrument-corrected
stellar velocity dispersion of $\sigma_\star \approx 200\kms$ (Table
\ref{tab:ppxf_properties}) is typical of classical bulges in nearby galaxies
\citep[e.g.,][]{Fabricius2012}. The best-fitting stellar redshift is
$z_\star=2.9088\pm0.0004$\footnote{The uncertainty on the stellar redshift may be
underestimated, since the $\chi^2$ per degree of freedom is larger than unity (cf.\
footnote \ref{fn:chi2_stellar}). Nonetheless, the current stellar redshift is still
consistent with other independent measurements of redshift (see Table
\ref{tab:redshifts}).}.

\subsection{Nebular Kinematics \& Dust Extinction}\label{sec:neb_kinematics}

Using the continuum-subtracted spectrum, we modeled the narrow and broad emission lines
with Gaussian profiles to determine CC50's nebular properties and kinematics. Most lines
were fit with a single Gaussian, but \Ha and \Hb were each fit with a narrow and a broad
component. We tied the velocities and linewidths of the broad Balmer components to one
another, and likewise tied those of the broad \Mgii doublet, including their relative line
strengths.  We treated the broad Balmer and \Mgii components separately because the broad
\Mgii metal-line emission may not originate from the same physical region as the \Ha and
\Hb broad-line emission. We similarly divided the narrow lines into nebular (e.g., \Oiii,
\Nii, and the narrow Balmer components) and coronal (e.g., \Nev and \Fevii) groups, tying
the velocities and linewidths within each group separately. We again enforce line ratios
when they are well-constrained by atomic physics.

\begin{deluxetable}{l r@{${}\pm{}$}l r@{${}\pm{}$}l}[b]
\tablecaption{Foreground-corrected Balmer decrements and intrinsic extinction magnitudes
\label{tab:extinction}}
\tablehead{
\multicolumn{1}{c}{Component} & \multicolumn{2}{c}{$I(\Ha)/I(\Hb)$}
& \multicolumn{2}{c}{$A_{\Ha}$ (mag)}
}
\startdata
Narrow Lines & \hspace{1ex}2.89 & 0.16 & 0.03 & 0.14 \\
Broad Lines  &             5.94 & 0.55 & 1.70 & 0.24 \\
\enddata
\tablecomments{The observed Balmer decrements, $I(\Ha)/I(\Hb)$, are corrected for Milky
Way foreground extinction; the Milky Way extinction at the location of CC50 is $A_{\Ha,
\text{MW}}=0.0018\magg$ at $\lambda_{\Ha,\text{obs}}=2.566\um$. The intrinsic \Ha
extinction magnitudes, $A_{\Ha}$, are inferred from the foreground-corrected Balmer
decrements using the \citet{Cardelli89_relationship_between} extinction law with
$R_V=3.1$.}
\end{deluxetable}

We corrected measured linewidths for instrumental broadening using the NIRSpec dispersion
curves\footnote{See footnote \ref{fn:nirspec_dispersion_curves} for the dispersion curves.
The corrected linewidths were calculated as $\Delta\lambda_\text{corrected}^2 =
\Delta\lambda_\text{measured}^2 - \Delta\lambda_\text{instrumental}^2$.}. The line fluxes
were corrected for Milky Way foreground extinction using the Galactic reddening from
\citet{Schlafly2011} assuming $R_V=3.1$, and for intrinsic attenuation using the
foreground-corrected Balmer decrements and the \citet{Cardelli89_relationship_between}
extinction law with $R_V=3.1$ (see Table \ref{tab:extinction}). We assumed an intrinsic
Balmer decrement of $I(\Ha)/I(\Hb)=3.06$ for the broad-line region
\citep[BLR;][]{Dong2008} and an intrinsic $I(\Ha)/I(\Hb)=2.86$ for the narrow-line region
\citep[NLR; e.g.,][]{DopitaSutherlandTextbook}. The best fit to the nuclear spectrum of
CC50 is shown in Figure \ref{fig:spec_nuclear}. Note that the blue wing of the broad \Hb
line lies near the edge of the G140M wavelength coverage and may be affected by residual
uncertainties associated with combining the G140M and G235M spectra.

\begin{figure}[tb]
  \centering
  \includegraphics[width=\columnwidth]{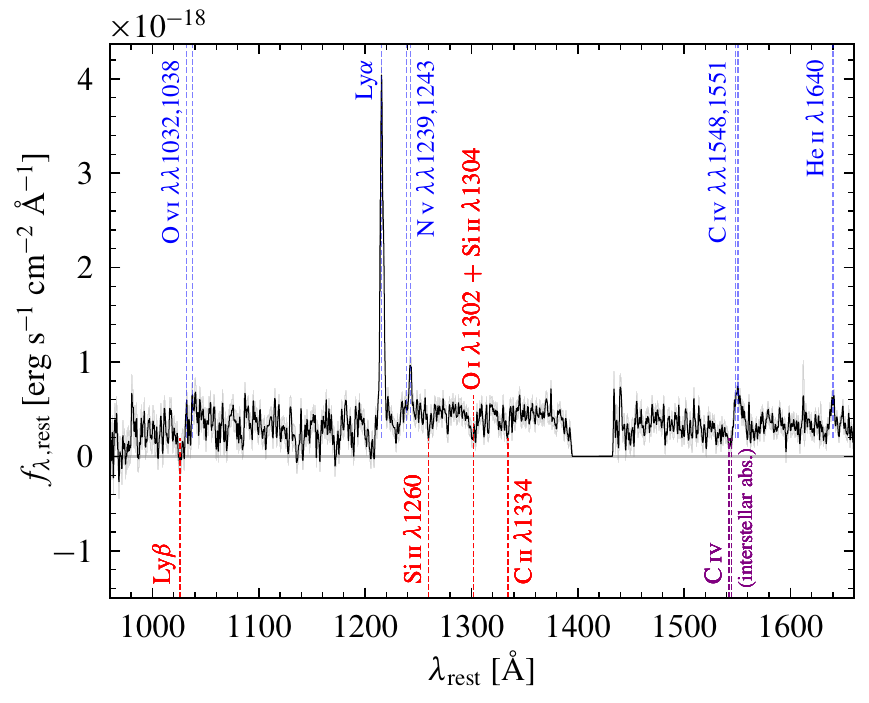}
  \caption{The rest-frame UV spectrum extracted from the KCWI data cube (Section
  \ref{sec:kcwi_reduc}), centered on CC50's AGN. Emission lines are annotated in blue, ISM
  absorption lines in red, and a higher-velocity outflowing component traced by \Civ
  absorption in purple. All emission linewidths are consistent with those of the
  rest-frame optical narrow lines in the nuclear region. In general, the absorption lines
  become more prominent when larger-aperture extractions are used. The gap at
  $\lambda_\text{rest}\sim1420\AA$ is caused by the KCWI dichroic.}
  \label{fig:spec_kcwi}
\end{figure}

The broad lines are observed to have a substantially larger Balmer decrement than the
narrow lines (cf.\ Table \ref{tab:extinction}), indicating greater attenuation in the BLR.
This is consistent with the detection of narrow UV emission lines without corresponding
broad components in the Keck/KCWI spectrum of CC50 (Figure \ref{fig:spec_kcwi}); this
spectrum was extracted from the KCWI data cube described in Section \ref{sec:kcwi_reduc}
using a circular aperture with radius $R=1\px$ ($0\farcs3$) centered on the nucleus of
CC50 (i.e., containing the central spaxel and its four immediate neighbours, entirely
enclosing the extent of the detected \Nv emission). For example, the \Nv and \Civ lines
have instrument-corrected linewidths of $\text{FWHM}_{\Nv} = 620\pm120\kms$ and
$\text{FWHM}_\text{\Civ} = 780\pm250\kms$, which are comparable to the \textit{JWST}
narrow linewidths (Table \ref{tab:nebular_kinematics}). Because dust extinction is
stronger at shorter wavelengths, the observed broad-line extinction of $A_{\Ha}=1.7\magg$
implies UV extinction magnitudes of $A_{\Nv}=7.0\magg$ and $A_{\Civ}=5.4\magg$. In
contrast, the inferred extinction in the NLR is $<0.13\magg$ for both \Nv and \Civ,
naturally explaining why, for example, the narrow \Nv and \Civ emission lines are
detectable while their corresponding broad components are not. These observations suggest
that CC50's BLR is appreciably reddened by dust---in fact, CC50 would likely have been
classified as a Type II AGN had we not observed its broad lines in the \textit{JWST}
spectra.

\begin{deluxetable}{l r@{${}\pm{}$}l r@{${}\pm{}$}l}
\tablecaption{Nebular kinematics\label{tab:nebular_kinematics}}
\tablehead{
\multicolumn{1}{c}{Emission Line} &
\multicolumn{2}{c}{$v$ (km$\s^{-1}$)} &
\multicolumn{2}{c}{FWHM (km$\s^{-1}$)}
}
\startdata
Narrow Nebular Lines & $-97.2$ & 2.5 & 600 & 3   \\
Narrow Coronal Lines & $-123$  & 18  & 944 & 15  \\
Broad \Ha \& \Hb     & $-225$ & 32   & 6578 & 66  \\
Broad \Mgii          & $+645$     & 71  & \hspace{1.9ex} 3981 & 122 \\
Off-Nuclear NE \Ha   & $-149.6$ & 8.9  & 128  & 50  \\
Off-Nuclear SW \Ha   & $+124$    & 11   & 100  & 74  \\
Off-Nuclear NE $\Nii\lambda6585$ & $-147$   & 33   & 296  & 102 \\
Off-Nuclear SW $\Nii\lambda6585$ & $+113$    & 33   & 225  & 121 \\
\enddata
\tablecomments{Kinematics inferred from fitting emission lines to the nuclear spectrum
(Figure \ref{fig:spec_nuclear}) and to the off-nuclear spectra (Figure
\ref{fig:spec_off_nuclear}). The centroid velocities of the lines, $v$, are relative to
the systemic redshift $z_\text{sys}=2.9088$. Quoted FWHM values for the nuclear lines are
mean values, with uncertainties representing the errors on the mean. Because instrumental
broadening varies with wavelength, the narrow nebular lines range from $\text{FWHM}
\approx 566\text{--}643\kms$ and the narrow coronal lines from $\text{FWHM} \approx
938\text{--}960\kms$.}
\end{deluxetable}

\begin{figure}[b]
  \centering
  \includegraphics[width=\columnwidth]{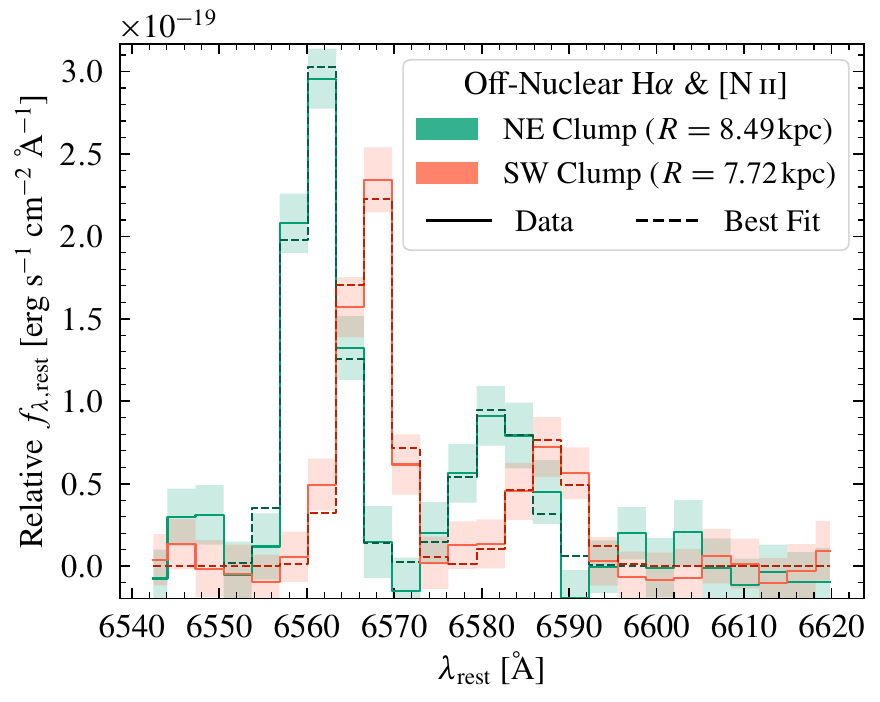}
  \caption{\Ha and \Nii emission in the off-nuclear regions of CC50, with the best-fitting
  Gaussian models shown as dashed lines. The quoted distances are in the plane of the
  galaxy and measured from the position of CC50's AGN. The colour of each spectrum
  corresponds to the location of their extraction marked in Figure \ref{fig:cc50_f277w}.}
  \label{fig:spec_off_nuclear}
\end{figure}

We also fitted the \Ha/\Nii complex in the off-nuclear spectra extracted from the green
and orange apertures in Figure \ref{fig:cc50_f277w} (other features in these off-nuclear
spectra have too low \sn for reliable measurements). The \sn of the continuum in these
regions is too low to permit stellar continuum fitting, so we instead subtracted a linear
continuum from the spectra around the \Ha and \Nii wavelengths. The Gaussian emission line
fits to the (linear-)continuum-subtracted off-nuclear extractions are shown in Figure
\ref{fig:spec_off_nuclear}.

The low \sn of the off-nuclear \Hb lines prevented a reliable measurement of the Balmer
decrement, so we did not apply an extinction correction. We note, however, that our
subsequent analysis relies only on the \Nii/\Ha ratios, their line centroids, and line
widths, all of which are largely insensitive to extinction. We corrected the \Ha and \Nii
lines for instrumental broadening following the method described previously. The nebular
kinematics inferred from the nuclear and off-nuclear spectra are given in Table
\ref{tab:nebular_kinematics}.

Finally, we detect systematically blueshifted interstellar absorption lines
($\SiIIp\,\lambda1260\AA$, $\Oip\,\lambda1302\AA$, $\SiIIp\,\lambda1304\AA$,
$\Ciip\,\lambda1334\AA$) in a Keck/KCWI spectrum extracted over an aperture comparable to
the size of the galaxy. These features are shifted by $\Delta v_\text{abs} \approx
-169\pm30\kms$ from the systemic redshift of CC50, and may be evidence for outflowing gas
driven by stellar feedback (e.g., from enhanced star formation in the spiral arms).

\subsection{Nebular Properties}\label{sec:neb_props}

From the fit to the continuum-subtracted nuclear emission lines, we measured narrow-line
flux ratios of $\Oiii\lambda5008\AA/\Hb = 5.90\pm0.31$ and $\Nii\lambda6585\AA/\Ha =
1.30\pm0.04$, placing the nucleus in the AGN region of the N2-BPT diagram
\citep{Kewley2013_bpt, Kewley2013_bpt_theory}.

Additionally, we estimated the gas-phase nebular metallicity of CC50 from the off-nuclear
$\Nii\lambda6585/\Ha$ ratios. We used the ``N2'' strong-line calibration of
\citet[equation 11]{Steidel16_reconciling_stellar} to infer the oxygen abundance:
\begin{equation}
\begin{aligned}
  12 + \log(\text{O}/\text{H}) &= 8.68 + 0.38\log(\Nii\lambda6585/\Ha) \\
  &=
  \begin{cases}
    8.54\pm0.10 & \text{(NE region)} \\
    8.53\pm0.11 & \text{(SW region)}
  \end{cases},
\end{aligned}
\end{equation}
where we have added an additional 0.09\dex to the uncertainties in quadrature to account
for the scatter in the calibration. Taking the solar oxygen abundance to be $12 +
\log(\text{O}/\text{H})_\odot \allowbreak = 8.69\pm0.04$ \citep{Asplund2021}, we find that
the metallicities of the off-nuclear regions are, relative to solar:\ $\OH = -0.15\pm0.11$
(NE), $\OH = -0.16\pm0.12$ (SW), and $\OH_\text{neb}^\text{off-nuc}=-0.16\pm0.08$
(average).

{
\setlength{\tabcolsep}{3pt}
\begin{deluxetable}{@{}lr@{$\,\pm\,$}llr@{$\,\pm\,$}l@{}}
\tablecaption{Nebular properties\label{tab:nebular_properties}}
\tablehead{
\multicolumn{3}{c}{\underline{Nuclear}} & \multicolumn{3}{c}{\underline{Off-Nuclear}} \\[-2pt]
\colhead{Parameter} & \multicolumn{2}{c}{Value} & \colhead{Parameter} & \multicolumn{2}{c}{Value}
}
\startdata
$\Oiii\lambda5008/\Hb$ & $5.90$ & $0.31$ & NE $\Nii\lambda6585/\Ha$ & $0.42$ & $0.11$ \\
$\Nii\lambda6585/\Ha$ & $1.30$ & $0.04$ & SW $\Nii\lambda6585/\Ha$ & $0.39$ & $0.13$ \\
\Sii \ne ($\times10^3\cm^{-3}$) & $1.5$ & $0.6$ & NE $12+\log(\text{O}/\text{H})$ & $8.54$ & $0.10$ \\
\Oiii \Te ($\times10^4\K$) & $2.2$ & $0.3$ & SW $12+\log(\text{O}/\text{H})$ & $8.53$ & $0.11$ \\
\Oii \Te ($\times10^4\K$) & $1.4$ & $0.3$ & \multicolumn{3}{c}{} \\
$12+\log(\text{O\textsuperscript{2+}}/\text{H\textsuperscript{+}})$ & $7.51$ & $0.21$ & \multicolumn{3}{c}{} \\
$12+\log(\text{O\textsuperscript{+}}/\text{H\textsuperscript{+}})$ & $7.20$ & $0.16$ & \multicolumn{3}{c}{} \\
$\OH_\text{neb}^\text{nuc}$ & $-1.01$ & $0.16$ & $\OH_\text{neb}^\text{off-nuc}$ & $-0.16$ & $0.08$ \\[2pt]
\enddata
\tablecomments{Nuclear line ratios are corrected for extinction, and refer only to the
narrow-line components. The off-nuclear gas-phase nebular metallicity,
$\OH_\text{neb}^\text{off-nuc}$, is calculated from the off-nuclear $\Nii\lambda6585/\Ha$
line ratio using the ``N2'' strong-line prescription from
\citet{Steidel16_reconciling_stellar} and the solar oxygen abundance from
\citet{Asplund2021}. In the nuclear region, the electron temperatures, densities, and
nebular metallicity are inferred from oxygen and sulfur line ratios. The inferred
$\OH_\text{neb}^\text{nuc}$ is not a reliable estimate of the true nuclear-region
metallicity, and the \Te and \ne values may be respectively over- and under-estimated, as
discussed in the text.}
\end{deluxetable}
}

It is also possible in principle to estimate the nebular oxygen abundance of the nuclear
region of CC50 using oxygen and sulfur line ratios and the ``direct \Te'' method. To this
end, we performed local fits to the spectral regions containing the
$\Sii\lambda\lambda6718,\allowbreak6733\AA$,
$\Oiii\lambda\lambda4364,\allowbreak4960,\allowbreak5008\AA$, and
$\Oii\lambda\lambda3727,\allowbreak3730,\allowbreak7322,\allowbreak7332\AA$ lines in the
nuclear spectrum of CC50 to refine our estimates of the electron density, \ne, and
temperature, \Te. The more complex fits are shown in Appendix \ref{appdx:ne_Te_fits}.

We used \texttt{pyneb 1.1.28} \citep{Luridiana15_pyneb_new} to solve for \Te and \ne using
a temperature-sensitive line ratio---either
$\Oiii\lambda4364\AA/(\lambda\lambda4960,5008\AA)$ or
$\Oii(\lambda\lambda3727{,}3729\AA)/(\lambda\lambda7321{,}7332\AA)$---and the
density-sensitive ratio $\Sii\lambda6733\AA/\lambda6718\AA$. The resulting \Te and \ne
values are listed in Table \ref{tab:nebular_properties}, and were used to estimate the
ionic abundances $\text{O\textsuperscript{2+}}/\text{H\textsuperscript{+}}$ and
$\text{O\textsuperscript{+}}/\text{H\textsuperscript{+}}$. Approximating the total oxygen
abundance as $\text{O}/\text{H} \approx (\text{O\textsuperscript{+}} +
\text{O\textsuperscript{2+}}) / \text{H\textsuperscript{+}}$, we obtained
$\OH_\text{neb}^\text{nuc}=-1.01\pm0.16$, adopting the same solar oxygen abundance from
\citet{Asplund2021} used in our off-nuclear estimate. This value for the nuclear nebular
metallicity is almost certainly incorrect, as we now explain.

First, some of the assumptions of the ``direct \Te'' method are likely violated. For
example, the $T_{\rm e}$ method assumes that the levels responsible for the observed
emission lines are populated only through collisional excitation, with no contribution
from photo-excitation or radiative recombination from a higher ionization state
\citep[see, e.g.,][chapter 18.1.1]{Draine2011}. In the strong radiation field of the
NLR---which our nuclear aperture is probing---excitations by photons from the AGN are very
possible. Furthermore, there may be triply ionized oxygen (discussed below), in which case
radiative recombination may contribute to populating the \Oiii levels. Second, although
\texttt{pyneb} accounts for density effects when estimating the electron temperature from
the \Oii or \Oiii line ratios, as well as temperature effects when estimating the electron
density from the \Sii line ratio, the \Sii-emitting gas may be physically distinct from
the \Oii- and \Oiii-emitting regions; in Section \ref{sec:outflows}, we show that the \Sii
and \Oiii lines have different kinematics and discuss the evidence for a spatially
stratified NLR. If the electron densities in the oxygen-emitting regions are higher than
those traced by the low-ionization \Sii lines---a situation that is not uncommon in
high-redshift galaxies or highly ionized regions---then collisional de-excitation would be
underestimated, biasing the inferred \Te high and both \ne and nebular abundances low
\citep[see, e.g., the discussion and examples in][chapter 5.6]{Osterbrock2006}. Finally,
the detection of \Oi and \Heii lines in the nuclear spectrum shown in Figure
\ref{fig:spec_nuclear} indicates the presence of neutral oxygen and potential
O\textsuperscript{3+}, respectively, neither of which is included in our O$/$H abundance
approximation. Therefore, our estimate of $\OH_\text{neb}^\text{nuc}$ is a lower bound on
the nebular metallicity of CC50's nuclear region, and the electron temperature and density
may be overestimated and underestimated, respectively. Previous work has likewise shown
that the direct \Te method can underpredict NLR metallicities by up to a factor of 100
\citep[e.g.,][]{Dors2015}. For these reasons, we consider the off-nuclear measurement of
$\OH_\text{neb}^\text{off-nuc} \approx -0.16$ to be more representative of the nebular
oxygen abundance of CC50.

Thus, CC50's high stellar metallicity ($Z_\star \approx 0.8\Zsun$), high gas-phase oxygen
abundance ($\OH_\text{neb}^\text{off-nuc} \approx -0.16 \implies \Zneb^\text{off-nuc}
\approx 0.7\Zsun$) even at $R \sim 8\kpc$, and large stellar mass ($\log(M_\star/M_\odot)
\approx 11.14$) all indicate that it is surprisingly mature for a galaxy observed only
$\sim$2\Gyr after the Big Bang, at $z\sim2.91$.

\subsection{Black Hole Mass}\label{sec:bh_mass}

We estimate the mass of CC50's central black hole (BH) from the luminosity and width of
the broad \Ha component. Using the \citet{Reines2013} calibration, the virial BH mass is
given by:
\begin{equation}\label{eq:bh_vir_mass}
\begin{split}
  \log\left(\frac{\Mbh}{M_\odot}\right)
  = {}&\log(\epsilon) + 6.57 + 0.47\log\left(\frac{L_{\Ha,\text{broad}}}{10^{42}\erg\s^{-1}}\right) \\
  &+ 2.06\log\left(\frac{\text{FWHM}_{\Ha}}{10^3\kms}\right),
\end{split}
\end{equation}
where $\epsilon$ is an order-unity factor that depends on the geometry, orientation, and
kinematics of the BLR. We adopt $\epsilon=1.075\pm0.325$ \citep{Reines2015} and add an
additional 0.4\dex to our final \Mbh uncertainty in quadrature to account for the
intrinsic scatter in $\epsilon$, as inferred from local $\Mbh$--$\sigma_\star$ relations
\citep{Ubler2023}. Although the luminosity relations underlying Equation
\eqref{eq:bh_vir_mass} were calibrated without corrections for intrinsic
extinction\footnote{The \citet{Greene2005} sample has little intrinsic reddening, as
inferred from the average observed Balmer decrement in their sample \citep[section
5]{Greene2005}.} \citep{Greene2005, Bentz2013}, CC50 almost certainly has modest
extinction at \Ha (cf.\ Table \ref{tab:extinction} and the discussion in Section
\ref{sec:neb_kinematics}). We therefore use the extinction-corrected broad \Ha luminosity
in Equation \eqref{eq:bh_vir_mass}, yielding $\log(\Mbh/M_\odot)=8.84\pm0.42$. Using the
observed, non-extinction-corrected \Ha luminosity instead gives
$\log(\Mbh/M_\odot)=8.52\pm0.42$, which can be regarded as a lower limit. These results
are summarized in Table \ref{tab:bh_masses}.

\begin{deluxetable}{lc}[htb]
\tablecaption{\Ha broad-line luminosities and black hole mass estimates \label{tab:bh_masses}}
\tablehead{
\multicolumn{1}{c}{Measurement} & Value ($\text{erg}\s^{-1}$)
}
\startdata
$L_{\Ha,\text{broad}}$ (extinction-corrected)     & $(1.47\pm0.32)\times10^{43}$ \\
$L_{\Ha,\text{broad}}$ (not extinction-corrected) & $(3.08\pm0.07)\times10^{42}$ \\
\cmidrule(lr){1-2}
\multicolumn{1}{c}{Method} & $\log(\Mbh/M_\odot)$ \\[0.3ex]
\cmidrule(lr){1-2}
Virial Mass (extinction-corrected)     & $8.84\pm0.42$ \\
Virial Mass (not extinction-corrected) & $8.52\pm0.42$ \\
\enddata
\tablecomments{Virial masses are computed following \citet{Reines2013} and
\citet{Ubler2023}. Measurements are corrected for point source slit losses and
instrumental broadening as described in Sections \ref{sec:jwst_spec_reduction} and
\ref{sec:neb_kinematics}.}
\end{deluxetable}

The virial BH mass estimates are consistent with local $\Mbh$--$\sigma_\star$ and
$\Mbh$--$M_\star$ relations, which give $\log(\Mbh/M_\odot) = 8.23\pm0.55$ and
$\log(\Mbh/M_\odot) = 8.5\errs{0.8}{1.2}$, respectively \citep[using their calibrations
fit to the full sample with upper limits on low-mass galaxies included to reduce bias in
the fitted relations]{Greene2020}. This agreement suggests that the BH in CC50 is not
significantly overmassive relative to its host galaxy with respect to the $z=0$ scaling
relations, in contrast to what has been reported for many high-$z$ AGN
\citep[e.g.,][]{Decarli2010, Merloni2010, Zhang2023}. It is important to keep in mind,
however, that Equation \eqref{eq:bh_vir_mass} is calibrated to local reverberation mapping
measurements whose validity at high redshift remains relatively untested. For instance,
lower metallicity in the early Universe could in principle modify the dust sublimation
radius and thus the BLR size--luminosity relation \citep[see also the discussion
in][section 6]{Maiolino2024}, but in the case of CC50, the inferred metallicity is not
especially low, which reduces this concern.

\section{Kinematic Analysis}\label{sec:kinematic_ana}

\subsection{2D Rotation Profile}\label{sec:rot_profile}

\begin{figure*}[tbp]
  \centering
  \includegraphics[width=0.49\textwidth]{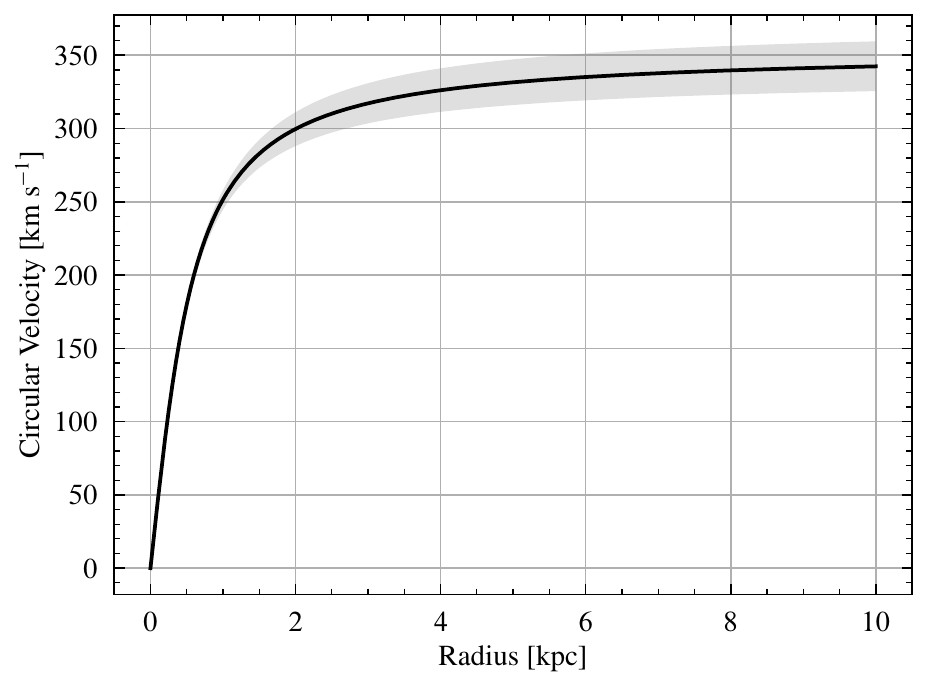}
  \hfill
  \includegraphics[width=0.49\textwidth]{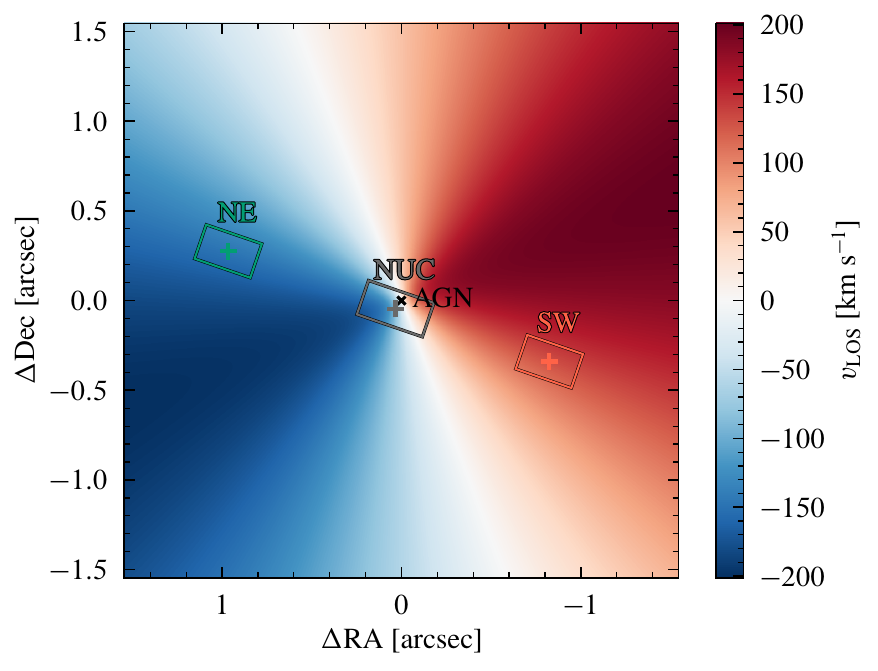}
  \caption{\emph{(Left)} The inferred rotation curve of CC50 and its 68\% confidence
  interval (i.e., Equation \eqref{eq:arctan} with $v_\infty=353\pm19\kms$ and
  $R_t=0.49\pm0.05\kpc$). \emph{(Right)} Modeled 2D rotation profile, centered on the AGN
  (black ``$\times$''). Coloured rectangles correspond to the extraction apertures from
  Figure \ref{fig:cc50_f277w}. The inclination and orientation are fixed by isophotal
  fitting (Section \ref{sec:isophotal_fitting}).}
  \label{fig:rotcurve_and_velfield}
\end{figure*}

Using the galaxy inclination and position angle determined from isophotal fitting (Section
\ref{sec:isophotal_fitting}), we deprojected coordinates in the plane of the sky into the
galaxy plane:
\begin{equation}
  x'=x \quad \text{and} \quad y'=\frac{y}{\cos i},
\end{equation}
where $(x, y)$ are Cartesian coordinates in the plane of the sky and $(x',
y')=(R\cos\theta, R\sin\theta)$ are the corresponding coordinates in the plane of the
galaxy disk \citep[section 8.1.2]{DynamicsAstrophysicsGalaxies}. In these coordinate
systems, the origin corresponds to the galaxy center, and the projected major axis lies
along the $x$-axis. $R$ denotes the galactocentric radius and $\theta$ the azimuthal angle
in the galaxy plane.

We then converted the observed line-of-sight (LOS) velocity offsets of the nuclear and
off-nuclear narrow emission lines (Table \ref{tab:nebular_kinematics}) into circular
velocities in the plane of the galaxy \citep[section 8.1.2]{DynamicsAstrophysicsGalaxies}:
\begin{equation}\label{eq:los_velocity}
  \vlos(x, y) = \vcirc(R) \cos\theta \sin i,
\end{equation}
where $\theta$ and $i$ are known from Section \ref{sec:isophotal_fitting}, and $\vcirc(R)$
is the galactic rotation curve function. We used the $\arctan$ rotation curve since it
generally reproduces the shapes of observed rotation curves with the fewest number of
parameters \citep{Courteau1997}:
\begin{equation}\label{eq:arctan}
  \vcirc(R) = \frac{2}{\pi} V_\infty \arctan\left(\frac{R}{R_t}\right),
\end{equation}
where $V_\infty$ is the asymptotic velocity and $R_t$ is a transition radius between the
rising and flat parts of the rotation curve. Note that $R_t$ is simply a shape parameter,
not the radius at the inflection point. We found that the parameters
\begin{equation}
  V_\infty = 353\pm19\kms \; \text{and} \; R_t = 0.49\pm0.05\kpc
\end{equation}
are able to reproduce all three velocity offsets, as summarized in Table
\ref{tab:vel_offsets}. The implied rotation curve and 2D velocity field are shown in
Figure \ref{fig:rotcurve_and_velfield}.

\begin{deluxetable}{c r@{${}\pm{}$}l r@{${}\pm{}$}l}[htb]
\tablecaption{Measured and modeled LOS velocities \label{tab:vel_offsets}}
\tablehead{
\multicolumn{1}{c}{Aperture} & \multicolumn{2}{c}{Measured $\vlos$ [$\text{km}\s^{-1}$]}
& \multicolumn{2}{c}{Predicted $\vlos$ [$\text{km}\s^{-1}$]}
}
\startdata
Nuclear & $-97.2$                & 2.5  & $-97.2$                & 2.5 \\
NE      & \hspace{1.6em}$-149.6$ & 8.9  & \hspace{1.6em}$-146.4$ & 7.2 \\
SW      & $+124$                 & 11   & $+129.5$               & 6.4 \\
\enddata
\tablecomments{The middle column contains the measured LOS velocities of the narrow
nebular emission lines relative to the systemic redshift $z_\text{sys}=2.9088$, from Table
\ref{tab:nebular_kinematics}. The last column lists the LOS velocities from Equation
\eqref{eq:los_velocity} for $V_\infty=353\pm19\kms$ and $R_t=0.49\pm0.05\kpc$; the
corresponding rotation profile is shown in Figure \ref{fig:rotcurve_and_velfield}.}
\end{deluxetable}

We remark that reproducing all three LOS velocity offsets with only two free parameters,
$V_\infty$ and $R_t$, is itself a nontrivial result. Moreover, the systemic redshift and
rotation curve parameters cannot be adjusted arbitrarily:\ changing $z_\text{sys}$ shifts
all inferred velocity offsets in the same direction, whereas changing the rotation curve
parameters shifts the predicted LOS velocities differently because the extracted regions
lie on opposite sides of the galaxy. Consequently, adjusting $z_\text{sys}$, $V_\infty$,
or $R_t$ to improve agreement for one region can worsen it for another (e.g., no
combination of $V_\infty$ and $R_t$ can reproduce the inferred LOS velocity offsets if we
assumed $z_\text{sys}=2.9090$ instead of $z_\text{sys}=2.9088$). The success of this
rotation profile therefore provides strong support for both our adopted systemic redshift
and the rotation model.

For the rotation model, we took the centers of the apertures as the radial positions used
to evaluate the rotation curve. This is equivalent to assuming that the observed emission
arises, on average, near the aperture centers. This assumption is generally reasonable,
except possibly for the nuclear aperture, which is at a distance of $R\approx0.5\kpc$ from
the AGN and is therefore well within the AGN's NLR. In this case, the NLR may be spatially
stratified such that a single \vlos may not be sufficient. We examine this possibility and
its implications in more detail in Section \ref{sec:outflows}. In any case, the nuclear
aperture's \vlos mainly serves to constrain the transition radius $R_t$ of the rotation
curve and its precise value is not a major concern for our analysis since we only use
predictions from the rotation model at large radii.

Using our rotation model, we calculate a dynamical mass of the galaxy within
$R_\text{proj} \sim 10\kpc$, corresponding to the projected semimajor axis of the galaxy
(for a circular disk, this is equal to the true semimajor axis). At $R=10\kpc$, we find
$\vcirc=342\pm17\kms$, which implies
\begin{equation}\label{eq:dynamical_mass}
  \Mdyn(R=10\kpc) \coloneq \frac{R \vcirc^2}{G} = (2.73\pm0.27) \times 10^{11} \Msun.
\end{equation}
This value is larger than the inferred stellar mass,
$M_\star=1.38\errs{0.11}{0.14}\times10^{11}\Msun$, obtained from SED fitting (Section
\ref{sec:sed}), as expected for a dynamical mass measured near the optical edge of the
galaxy due to the presence of gas and dark matter. The inferred $\Mdyn/M_\star$ ratio is
also consistent with those of other massive (though more compact) high-redshift disks
\citep[e.g.,][]{Wuyts2016}.

Finally, our model allows us to assess the degree of rotational support in the galaxy. The
off-nuclear \Ha linewidths (Table \ref{tab:nebular_kinematics}) correspond to
instrument-corrected velocity dispersions of $\sigma_\text{NE}=54\pm21\kms$ and
$\sigma_\text{SW}=43\pm31\kms$. The modeled circular velocities at these locations are
$V_{\text{circ},\text{NE}}=341\pm17\kms$ and $V_{\text{circ},\text{SW}}=339\pm17\kms$,
yielding:
\begin{equation}
\begin{aligned}
  (\vcirc/\sigma)_\text{NE} &= 6.3\pm2.5, \\
  (\vcirc/\sigma)_\text{SW} &= 8.0\pm5.9.
\end{aligned}
\end{equation}
Note that these values are measured for CC50's gas disk rather than its stellar disk.
However, if the gas motions trace the stellar kinematics in the outer regions of the
galaxy (i.e., where we have evaluated our rotation model), then the inferred
$\vcirc/\sigma$ values should be comparable to those of the stars. Furthermore, although
there is significant scatter when converting between gas and stellar velocity dispersions,
increasing our values of $\sigma$ by $0.13\dex\approx35\%$ \citep{Bezanson2018} would
still leave the inferred $\vcirc/\sigma$ values substantially above unity.

In the analysis above, we took the circular velocity to be the rotation velocity of the
galaxy. Although these quantities are not equal in general, when $\vcirc/\sigma\gg1$,
pressure support is expected to be subdominant, and the circular velocity may therefore
reasonably approximate the rotation velocity \citep{Umehata2025}. The
rotationally-supported, massive spiral morphology of CC50 is similar to that seen in the
small sample of other observed $z\sim3$ giant spirals (\citealp{Wu2023, Umehata2025,
Wang2025}; \citealp{Y_Cheng2026} and \citealp{Ivanov2026}), but such extreme systems are
rare in both observations and simulations \citep{Constantin2023, Ward2024, Jiang2025}. We
provide a more detailed comparison in Section \ref{sec:compare_giant_spirals}.

\subsection{A Spatially Stratified NLR and AGN-Driven Outflows}\label{sec:outflows}

Within the nuclear aperture, the narrow nebular emission lines are offset from the
systemic redshift by $v_\text{sys}=-97.2\pm2.5\kms$ (Table \ref{tab:nebular_kinematics}).
In Section \ref{sec:rot_profile}, we showed that this offset could be explained by the
bulk movement of the NLR (Table \ref{tab:vel_offsets}) \emph{if} the measured \vlos is
representative of emission arising near the center of the aperture ($R\approx0.5\kpc$ from
the AGN) and the NLR moves with the underlying gaseous disk. However, if the line emission
primarily originates closer to the AGN, where the 2D model predicts a smaller disk
rotation speed, then the observed velocity offset cannot be explained by rotation alone.

Such velocity offsets are well-documented in the literature \citep[e.g.,][]{Boroson2005,
Ludwig2012}, with studies finding that emission lines from NLRs are generally blueshifted
by $\sim$100\kms relative to the systemic redshift. These offsets are usually attributed
to AGN-driven winds or outflows, in which the redshifted side is more attenuated due to
dust. Indeed, when we allow the narrow lines to vary independently in our emission line
fitting, we find that higher-ionization lines have, on average, larger blueshifts relative
to lower-ionization lines (e.g., $\Delta v_{\Nev} \approx -152\pm19\kms < \Delta v_{\Oiii}
\approx -100\pm8\kms < \Delta v_{\Sii} \approx 30\pm21\kms$) and broader profiles (e.g.,
$\text{FWHM}_{\Nev} \approx 948 \pm 46\kms > \text{FWHM}_{\Oiii} \approx 598 \pm 38\kms >
\text{FWHM}_{\Sii} \approx 527 \pm 68 \kms$). This trend is consistent with the picture in
which higher-ionization lines are produced closer to the BH and are launched with larger
outward velocities and velocity dispersions, while lower-ionization lines remain closer to
the systemic redshift.

We interpret these results as possible evidence for AGN-driven outflows from a spatially
stratified NLR in CC50. We also find evidence for a blue wing in the \Oiii emission-line
profile. The fits to the \Oiii line complex (see Appendix \ref{appdx:ne_Te_fits}) favour a
broad, blueshifted $\Oiii\lambda\lambda4960,5008\AA$ component with $\Delta v =
-420\pm73\kms$ and $\mathrm{FWHM} = 2\sqrt{2\ln2}\sigma_v = 1187\pm58\kms$. Using the
commonly-adopted definition $v_\text{max}=|\Delta v|+2\sigma_v$
\citep[e.g.,][]{Llerena2023, Liou2026}, this corresponds to a maximum outflow velocity of
$v_\text{max}=1429\pm80\kms$. These \Oiii kinematics are comparable to those observed in
other broad-line AGN \citep[e.g.,][]{Shen2016, Schmidt2021} and likely trace an ionized
outflow in the NLR of CC50. We also see narrow interstellar \Civ absorption blueshifted by
$\Delta v\approx-1200\kms$ in Figure \ref{fig:spec_kcwi}, which also likely traces
outflowing gas associated with the AGN.

\section{The Circumgalactic Environment}\label{sec:cgm}

\subsection{Keck/KCWI IFU Spectra \& Reduction}\label{sec:kcwi_reduc}

We obtained Keck/KCWI integral field unit (IFU) spectroscopy of CC50 on 7 July 2024 and 24
May 2025 using the medium slicer with the BL and RL gratings on the blue and red channels,
respectively, resulting in a spectral resolving power of $\langle R \rangle \sim 1800$.
The total integration times obtained are 3.67 and 3.33 hours in the blue and red channels,
respectively. During the first observing run, we obtained four 1320\s exposures in the
blue channel, each accompanied by four 300\s exposures in the red channel to achieve
comparable integration times while mitigating the much higher cosmic ray rate. During the
second run, we obtained eight 990\s exposures in the blue channel, each accompanied by
three 300\s exposures in the red channel. In both runs, we changed the sky position angle
of the KCWI slicer IFU by 30--45\degree between each set of exposures to improve the
uniformity of the spatial sampling.

We reduced the Keck/KCWI data using the workflow implemented in \texttt{KCWIKit}
\citep{Chen2021_KBSS, Prusinski2024}. In brief, the reduction includes cosmic ray removal,
wavelength calibration, scattered-light subtraction, flat-fielding, sky subtraction,
median filtering, conversion from air to vacuum wavelengths, differential atmospheric
refraction correction, and flux calibration. The reduced cubes from the individual
exposures were then spatially aligned, resampled, and combined onto a common grid with
$0\farcs3\times0\farcs3$ spatial sampling and a spectral sampling of $1\AA$ per pixel. The
final data cube has a spatial resolution of $\approx\,$$0\farcs84$, as measured from the
spatial FWHM of CC50's \Nv emission (which we assume to be an unresolved point-like
source).

We aligned the KCWI astrometry to the NIRCam astrometry by measuring the AGN position in
each dataset and requiring the two positions to coincide. In the KCWI data, we took the
AGN location to be the centroid of the region having significant
$\Nv\,\lambda\lambda1239,1243\AA$ emission, which is coincident with the UV continuum
centroid to within $\sim$$0\farcs03$. In the NIRCam F277W image, we took the AGN position
to be the photometric centroid of CC50's central $0\farcs5 \times 0\farcs5$ concentration.

\subsection{\texorpdfstring{\Lya}{Lyα} Measurements}\label{sec:kcwi_lya}

\begin{figure*}[tbp]
  \centering
  \includegraphics[width=\textwidth]{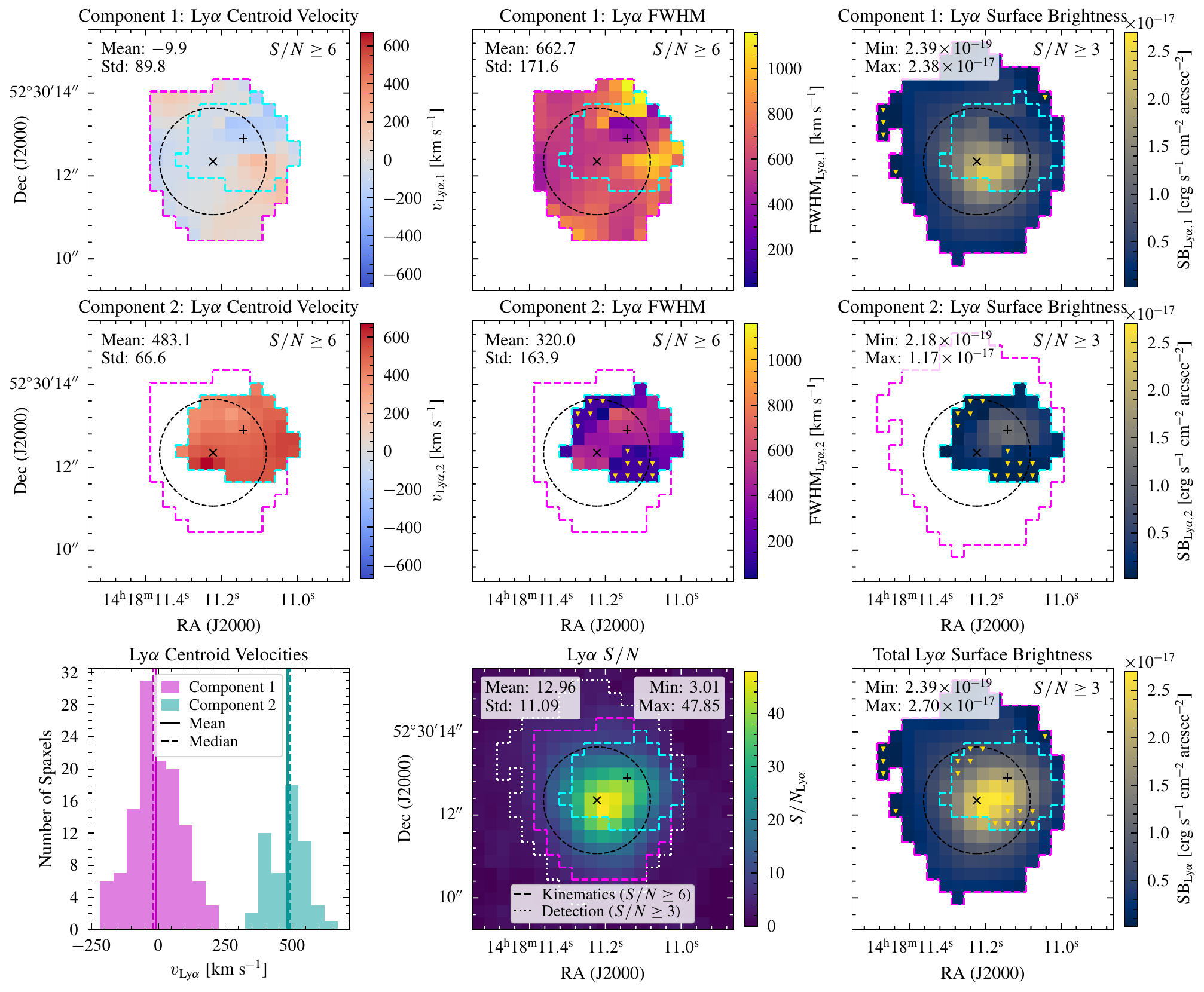}
  \captionof{figure}{2D maps of \Lya kinematics and surface brightnesses around CC50. The
  dotted and dashed contours mark the thresholds for confident detection of \Lya
  ($\sn\geq3$) and confident kinematics ($\sn\geq6$), where the $\sn$ is measured after
  the stacking procedure described in the text. Contour colours distinguish the Gaussian
  components (e.g., magenta traces the \Lya emission fitted with either a single Gaussian
  or the first component of a two-Gaussian fit). The fiducial black circle has a radius of
  $R=10\kpc$ (roughly the size of CC50), and the black ``$\times$'' and ``$+$'' mark the
  locations of CC50's AGN and the centroid of the second \Lya component, respectively.
  Gold downward-pointing triangles indicate upper limits. All measurements have been
  corrected for instrumental broadening. The printed statistics include only spaxels with
  a stacked \sn meeting the indicated threshold.}
  \label{fig:lya_maps}
\end{figure*}

In order to characterize the \Lya emission associated with CC50, we fitted Gaussian line
profiles to the KCWI data. These measurements, in turn, provide insight into the galaxy's
circumgalactic medium (CGM).

We first shifted the spectrum of each spaxel into the rest frame using the systemic
redshift of CC50, $z=2.9088$, and extracted the spectral region within $\pm3000\kms$ of
$\lambda_{\Lya}=1215.67\AA$. The data cube was then smoothed with a $3\times3$ pixel
Gaussian kernel with $\sigma=1\px$ (roughly matched to the seeing) to increase the \sn in
each spaxel without substantially degrading the spatial resolution. The continuum over
this wavelength interval was modeled with a linear polynomial and subtracted prior to line
fitting.

While examining the data, we identified two distinct components in the \Lya emission, with
the second, higher-velocity component confined to a smaller region offset to the northwest
(NW) of CC50's AGN. We therefore fitted both single- and double-Gaussian models to the
\Lya emission in each spaxel, and compared their Bayesian information criterion (BIC) and
$\chi^2$ values to determine the preferred model, as described below. In all fits, the
Gaussian centroids, widths, and amplitudes were allowed to vary independently between
spaxels, with the additional requirement that the FWHM be no smaller than the instrumental
resolution at $\lambda_{\Lya}$, $\Delta v \approx 160\kms$.

We used a two-stage procedure to determine whether a single- or double-Gaussian model was
preferred. First, we selected the spaxels with the strongest evidence for a second
component, requiring $\Delta\text{BIC} \coloneq \text{BIC}_\text{2-Gaussian} -
\text{BIC}_\text{1-Gaussian} < -20$. These spaxels form a compact region NW of CC50, with
the second-component centroid velocities tightly clustered around $\langle v \rangle
\approx +500\kms$. We then expanded the selection to include additional spaxels that could
plausibly belong to the same kinematic component. A spaxel was assigned a double-Gaussian
fit only if the centroid velocity of its second component fell within an allowed interval
around $\langle v \rangle$ and the spaxel was spatially contiguous with the other
identified 2-component spaxels. We set the width of the $\langle v \rangle$ interval based
on how strongly the double-Gaussian model was favoured, using $p$-values from a
$\chi^2$-difference test as a relative measure of model preference. Spaxels with $p > 0.2$
were always assigned a single-Gaussian fit. For the remaining spaxels, the maximum allowed
velocity offset from $\langle v \rangle$ increased from 100\kms at $0.1 \leq p \leq 0.2$
to 200\kms at $p \leq 0.001$, with linear interpolation in $\log p$ between these limits.
These bounds were intentionally generous to avoid excluding spaxels in which a second
component is strongly preferred but offset by a relatively large velocity. In practice,
however, the final second-component velocities remain tightly clustered, with a standard
deviation $< 67\kms$.

Figure \ref{fig:lya_maps} shows the surface brightness and kinematics of the \Lya emission
around CC50. For each spaxel, we calculated the \Lya \sn by integrating the flux within a
$\pm3\sigma$ window centered on the best-fitting single-Gaussian model and combining the
corresponding flux uncertainties in quadrature, where $\sigma$ is the standard deviation
of the single-Gaussian fit. A representative selection of these fits can be found in
Appendix \ref{appdx:lya_fitting}. We adopted $\sn\geq3$ as the threshold for significant
\Lya detections and $\sn\geq6$ for reliable kinematic measurements, with the \sn measured
after the $3\times3\px$ Gaussian smoothing described above (the latter is equivalent to an
individual spaxel having $\sn\approx2.1$ if all spaxels in the Gaussian kernel had the
same \sn). Lowering the kinematic threshold to $\sn\geq3$ does not change the second \Lya
component's results, but it introduces regions with unreliable, highly positive or
negative velocity offsets near the edges of the galaxy in the first component, as well as
isolated single-component spaxels disconnected from the rest of the \Lya emission. These
isolated spaxels were excluded from the component 1 surface brightness map in Figure
\ref{fig:lya_maps}.

\subsection{Minimal \texorpdfstring{\Lya}{Lyα} Scattering in CC50 and Two
\texorpdfstring{\Lya}{Lyα} Components}\label{sec:two_lya_components}

Strikingly, Figure \ref{fig:lya_maps} shows two distinct components of \Lya emission.
Component 1 (C1) lies near the systemic redshift of CC50 and dominates the total \Lya
luminosity, while component 2 (C2), located $0\farcs92\approx7.2\kpc$ NW of the CC50
nucleus, is more spatially compact and has a much narrower linewidth, with a \Lya centroid
velocity of $\Delta v(\text{C2})=+493\pm112\kms$ relative to C1\footnote{A compact \Nv
component with $\Delta v_{\Nv}\sim+270\kms$ is also detected with a spatial offset
consistent with the C2 \Lya emission. We discuss this further in Section
\ref{sec:companion}.}. The kinematic separation between C1 and C2 is especially apparent
in the bottom left panel of Figure \ref{fig:lya_maps}. Given the distinct kinematics and
compact morphology of the \Lya from C2, it is likely to be a faint companion galaxy to
CC50, and the lack of an obvious continuum source in the F277W image suggests that it is
of much lower stellar mass. In Section \ref{sec:companion}, we refer to the putative
companion galaxy as CC50b, and discuss its nature in more detail.

For reference, the total \Lya luminosities of components 1 and 2 are
$L_{\Lya}(\text{C1})=(6.45\pm0.06)\times10^{42}\erg\s^{-1}$ and
$L_{\Lya}(\text{C2})=(1.21\pm0.05)\times10^{42}\erg\s^{-1}$, respectively, giving a
combined luminosity of $L_{\Lya}=(7.65\pm0.04)\times10^{42}\erg\s^{-1}$. The combined
luminosity is more precisely determined because decomposing the emission into two
components introduces additional uncertainty in how the flux is distributed between them.

\begin{figure}[tb]
  \centering
  \includegraphics[width=\columnwidth]{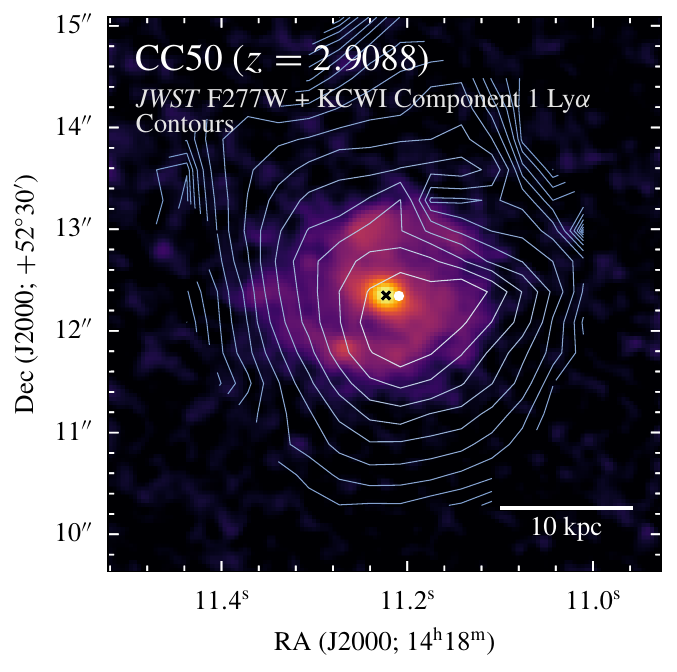}
  \caption{The F277W image with CC50's \Lya contours superposed in white. The \Lya
  contours span surface brightnesses from $2.4\times10^{-19}$ to
  $2.4\times10^{-17}\erg\s^{-1}\cm^{-2}\arcsec^{-2}$ in equal logarithmically-spaced
  levels. The black ``$\times$'' marks the location of CC50's AGN, and the white dot marks
  the centroid of the \Lya emission.}
  \label{fig:cc50_f277w_lya}
\end{figure}

\begin{figure}[tb]
  \centering
  \includegraphics[width=\columnwidth]{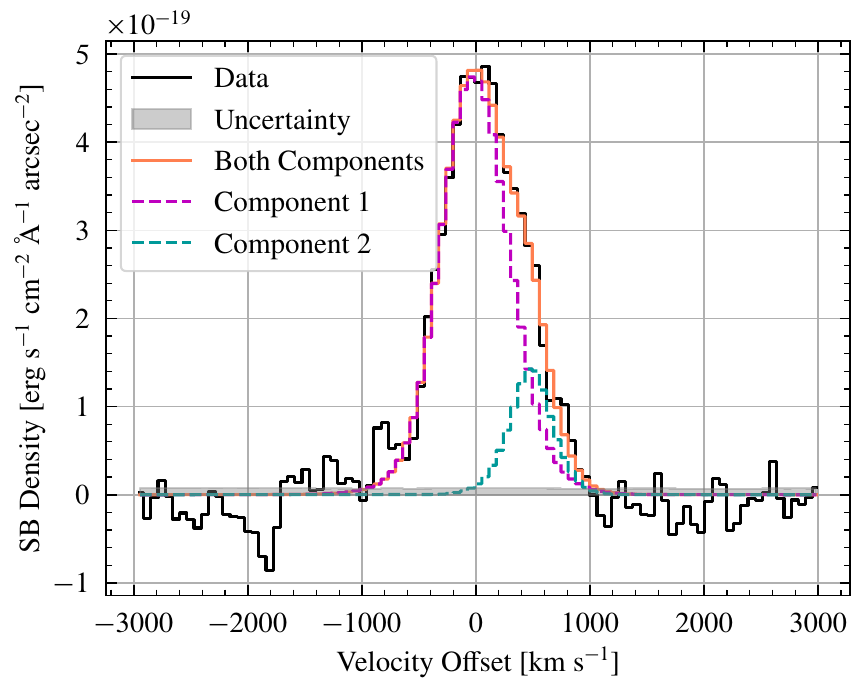}
  \caption{The inverse-variance-weighted average \Lya spectrum for all spaxels with $\sn
  \geq 3$ after spaxel-wise stacking (see Section \ref{sec:kcwi_lya}). The stacked
  spectrum is decomposed into the two components shown in Figure \ref{fig:lya_maps}. The
  stacked emission has $(v, \text{FWHM})=(-10.9\pm1.2\kms, 708.5\pm2.9\kms)$ for C1 and
  $(480.1\pm1.3\kms, 452.0\pm3.2\kms)$ for C2.}
  \label{fig:stacked_lya_spectrum}
\end{figure}

Additionally, the observations suggest there is remarkably little reprocessing of \Lya
photons associated with CC50 (i.e., C1). First, the velocity centroid of \Lya C1 is nearly
at rest with respect to the systemic redshift of CC50, $z=2.9088$, and its spatial
centroid is offset from the nucleus (AGN) of CC50 by $\lesssim 0\farcs13\approx 1 \kpc$ to
the SW\footnote{Even when considering the centroid of the total (C1 $+$ C2) \Lya emission,
the offset from the AGN is only $0\farcs24\approx1.9\kpc$ to the NW.}. If the AGN is
responsible for the majority of the \Lya recombination emission, then this small spatial
offset is consistent with only a minor redistribution of the line emission (cf.\ Figure
\ref{fig:cc50_f277w_lya}, which overlays the \Lya contours associated with CC50 onto the
\textit{JWST}/NIRCam F277W image). Second, the stacked \Lya spectrum (Figure
\ref{fig:stacked_lya_spectrum}) shows a single peak at $v\approx0$ and lacks the
characteristic double-peaked profile with a local minimum near $v \approx 0$ that is
expected when \Lya photons from a central source resonantly scatter through layers of
neutral gas \citep[see, e.g.,][]{Matthee2018}. Third, the linewidths of the C1 \Lya
emission are comparable to those of the narrow nebular lines in the nuclear region of CC50
(cf.\ Figure \ref{fig:lya_maps} and Table \ref{tab:nebular_kinematics}); if \Lya photons
had to scatter through significant neutral gas, one would expect to observe \Lya
linewidths significantly broader than the corresponding Balmer emission lines.

Finally, Figure \ref{fig:cc50_f277w_lya} shows that the \Lya emission is not substantially
more extended than the stellar disk, with significant emission detected to a radius only
$\sim$60\% larger than that of the disk. This is in contrast to many other galaxies at
similar redshift, which typically exhibit \Lya halos several times larger than their UV
continuum extent due to scattering \citep[e.g.,][]{Steidel2011, Wisotzki2016,
Chen2021_KBSS, Trainor2026}. These four lines of evidence together suggest that the gas in
and around CC50 produces \Lya photons with relatively little subsequent scattering.

The most natural explanation for CC50's relatively bright \Lya emission and apparent lack
of strong resonant scattering is direct photoionization of gas by the central AGN, where
the surrounding gas is optically thin to the \Lya photons produced by recombination. In
other words, by ionizing the gas around the galaxy, the AGN produces \Lya recombination
emission \emph{and} reduces the neutral hydrogen that would otherwise scatter these
photons, allowing \Lya to escape without first being shifted out of resonance. Indeed, the
fact that CC50 is a Type I AGN (that is, we see its BLR emission) suggests that other
regions of the galaxy (i.e., the CGM) may likewise be exposed to its radiation field. This
explanation is further supported by the proximity of the \Lya centroid to the AGN
position.

We also considered whether ``halo quenching'' or hot-mode accretion could explain the lack
of \Lya scattering around CC50. Given its large stellar mass ($M_\star\sim10^{11}\Msun$),
CC50 likely resides in a massive halo ($M_\text{halo}\sim10^{12.5\text{--}13}\Msun$) where
infalling gas may be shock-heated to $T\gtrsim10^6\K$ and become collisionally ionized
\citep[see, e.g.,][figure 8.7]{Keres2005, MBW_textbook}. However, most star-forming
galaxies of comparable mass at similar redshifts have \Lya almost entirely in
\emph{absorption} \citep[e.g.,][]{Erb2006, Cooke2013}, suggesting that there must be an
additional mechanism ionizing CC50's gas besides virial shock-heating driven by galaxy
mass.

Likewise, star formation alone is unlikely to explain the apparent lack of strong \Lya
scattering. Although star formation almost certainly produces \Lya photons in CC50's disk,
this does not necessarily mean that we would observe \Lya in emission. For example,
Q2343-BX442, a star-forming spiral galaxy of comparable mass to CC50 at $z\approx2.18$,
exhibits negligible \Lya emission \citep{Law2012_spiral}. Furthermore, supernova-driven
outflows generally become less efficient at removing gas as halo mass increases
\citep[e.g.,][]{Dekel1986, Hopkins2012, Mitchell2022}, making it difficult for stellar
feedback to expel a substantial fraction of the gas from CC50's massive halo. Although
supernova-driven winds can collisionally ionize CGM gas through shocks
\citep{Borthakur2013}, they can also transport cool, neutral material into the halo,
potentially increasing the covering fraction of optically thick \Hi
\citep{Faucher-Giguere2016}; indeed, \citet{Heckman2017} find \emph{enhanced} \Lya
absorption around low-redshift starbursts relative to control galaxies. More generally,
observations of star-forming galaxies at $z\sim2\text{--}3$---even those with SFRs
$\gtrsim200\Msun\yr^{-1}$---reveal substantial reservoirs of neutral gas in their CGM
\citep[e.g.,][]{Steidel2011, Rudie2012, Fu2016, Prusinski2025}. All of these findings
suggest that stellar processes alone are insufficient to account for CC50's \Lya
properties, and a stronger radiation field (i.e., from an AGN) is needed to ionize the gas
surrounding CC50.

Finally, CC50's regular spiral morphology disfavours a scenario in which the galaxy has
already been stripped of its neutral gas by ram pressure from a developing intracluster
medium.

Given that \Lya appears to undergo minimal scattering around CC50, we also attempt to
quantify the leakage of ionizing LyC photons from the galaxy. Following
\citet{Steidel2018}, we measure an ionizing to non-ionizing UV flux density ratio of
$(f_{900\AA}/f_{1500\AA})_\text{obs}=0.086\pm0.050$. The nominal value suggests there is
significant LyC leakage from CC50, but it is also consistent with negligible LyC leakage
at the 2$\sigma$ level. For comparison, the average star-forming galaxy at the redshift of
CC50 would have $\langle f_{900\AA}/f_{1500\AA}\rangle_{\text{obs},\text{max}} \approx
0.11$ if the ionizing radiation escaped the galaxy unattenuated \citep[using the mean
intergalactic transmission at $z\sim2.9$]{Steidel2018}.

\section{CC50\texorpdfstring{\MakeLowercase{b}}{b}, Dwarf Companion to CC50}\label{sec:companion}

\begin{figure}[htb]
  \centering
  \includegraphics[width=\columnwidth]{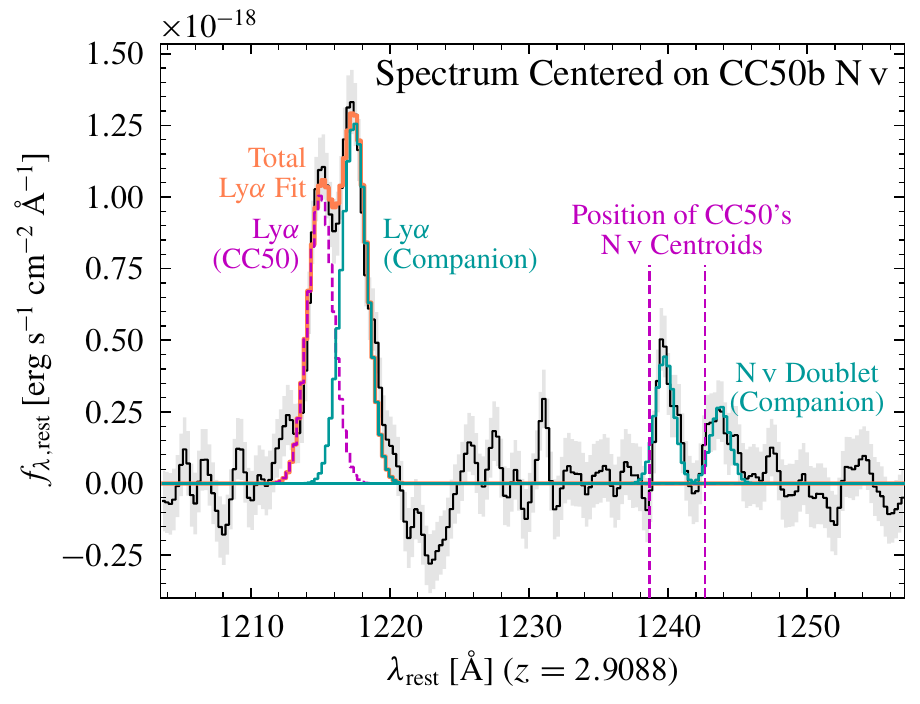}
  \caption{A Keck/KCWI continuum-subtracted spectrum centered on CC50b's \Nv emission. The
  spectrum was extracted using the same circular aperture of radius $R=1$ spaxel as in
  Figure \ref{fig:spec_kcwi} and similarly de-redshifted using $z=2.9088$. The \Nv
  emission from CC50b lies $\approx\,$$1\farcs1$ NW of CC50's AGN with $\Delta
  v_{\Nv}=+266\pm67\kms$ (relative to the \Nv emission from CC50) and
  $\text{FWHM}_{\Nv}=305\pm106\kms$, consistent in position with \Lya C2 shown in Figure
  \ref{fig:lya_maps}. For reference, the positions of the peaks of CC50's \Nv emission
  doublet are indicated with vertical dashed lines.}
  \label{fig:nv}
\end{figure}

We showed in Section \ref{sec:two_lya_components} that \Lya component C2, which we
associate with a galaxy we are calling CC50b, is distinct in both position and velocity
relative to CC50. In addition to the \Nv emission clearly detected in the nuclear spectrum
of CC50 (Figure~\ref{fig:spec_kcwi}), we detect \Nv emission consistent with the position
of the \Lya emission from CC50b (i.e., \Lya C2 in Figure \ref{fig:lya_maps}), with a
centroid $\approx$$1\farcs1$ NW of the AGN in CC50. Like CC50's \Nv emission, this
component is compact (unresolved at the spatial resolution of the KCWI data) but is
clearly separate from the nuclear \Nv emission of CC50, with significantly different
velocity and linewidth:\ $\Delta v_{\Nv}(\text{CC50b})=+266\pm67\kms$ and
$\text{FWHM}_{\Nv}(\text{CC50b})=305\pm106\kms$ (corrected for instrumental resolution).
Figure \ref{fig:nv} compares the \Nv emission from CC50b with that from CC50 (Figure
\ref{fig:spec_kcwi}). We do not detect significant spatially offset \Civ emission, likely
due to the reduced sensitivity of the KCWI red channel resulting from higher background
levels, shorter exposure times, and other observational factors.

The detection of this second \Nv component could indicate either that CC50b hosts its own
AGN or that it lies sufficiently close to CC50 for CC50's AGN to photoionize its gas.
Either scenario could account for the spatially offset \Lya and \Nv emission, which are
coincident in position and are both redshifted relative to systemic, though the \Nv
emission is less redshifted and marginally narrower than \Lya (cf.\ $\Delta
v_{\Lya}(\text{CC50b})\approx480\kms$ and $\text{FWHM}_{\Lya}(\text{CC50b})\approx452\kms$
from the stacked spectrum in Figure \ref{fig:stacked_lya_spectrum}). \Lya resonant
scattering within the \emph{companion} (not CC50) could account for these differences by
shifting the \Lya centroid redward and slightly broadening its profile. If CC50's AGN
provides the ionizing radiation responsible for CC50b's \Nv emission, then the \Nv may
trace gas more directly illuminated by the AGN, whereas \Lya can be produced throughout a
larger fraction of CC50b\footnote{Although $\Nv\,\lambda\lambda1239,1243$ is a resonant
transition, the ionization potential to produce N\textsuperscript{4+} is very high
($\approx\,$77.5\eV), making N\textsuperscript{4+} unlikely to be found outside of the
most intensely irradiated regions of the companion.}. Alternatively, if CC50b hosts its
own AGN, the compact \Nv emission could come from highly ionized gas near CC50b's AGN,
while \Lya could be produced over larger scales. An excess of X-ray emission at the
location of CC50b would confirm the presence of a second AGN. Unfortunately, the current
\textit{Chandra} data do not have the spatial resolution or \sn required to determine
whether there is significant X-ray emission at the position of CC50b.

In fact, these \Nv and \Lya kinematics are consistent with CC50b being a Lyman-$\alpha$
emitter (LAE). Typical LAEs are continuum-faint, low-mass, relatively metal-poor,
star-forming galaxies resembling high-redshift counterparts of local dwarf galaxies
\citep{Ouchi2020}. Their \Lya profiles most commonly exhibit a single peak redshifted by
$\Delta v=200\kms$ relative to systemic \citep[figure 6]{Trainor2015}. Assuming CC50b's
\Nv emission is at rest with respect to the galaxy, then its \Lya peak would be offset by
$\Delta v_{\Lya}=214\pm67\kms$, consistent with typical LAE kinematics.

\begin{figure}[htb]
  \centering
  \includegraphics[width=\columnwidth]{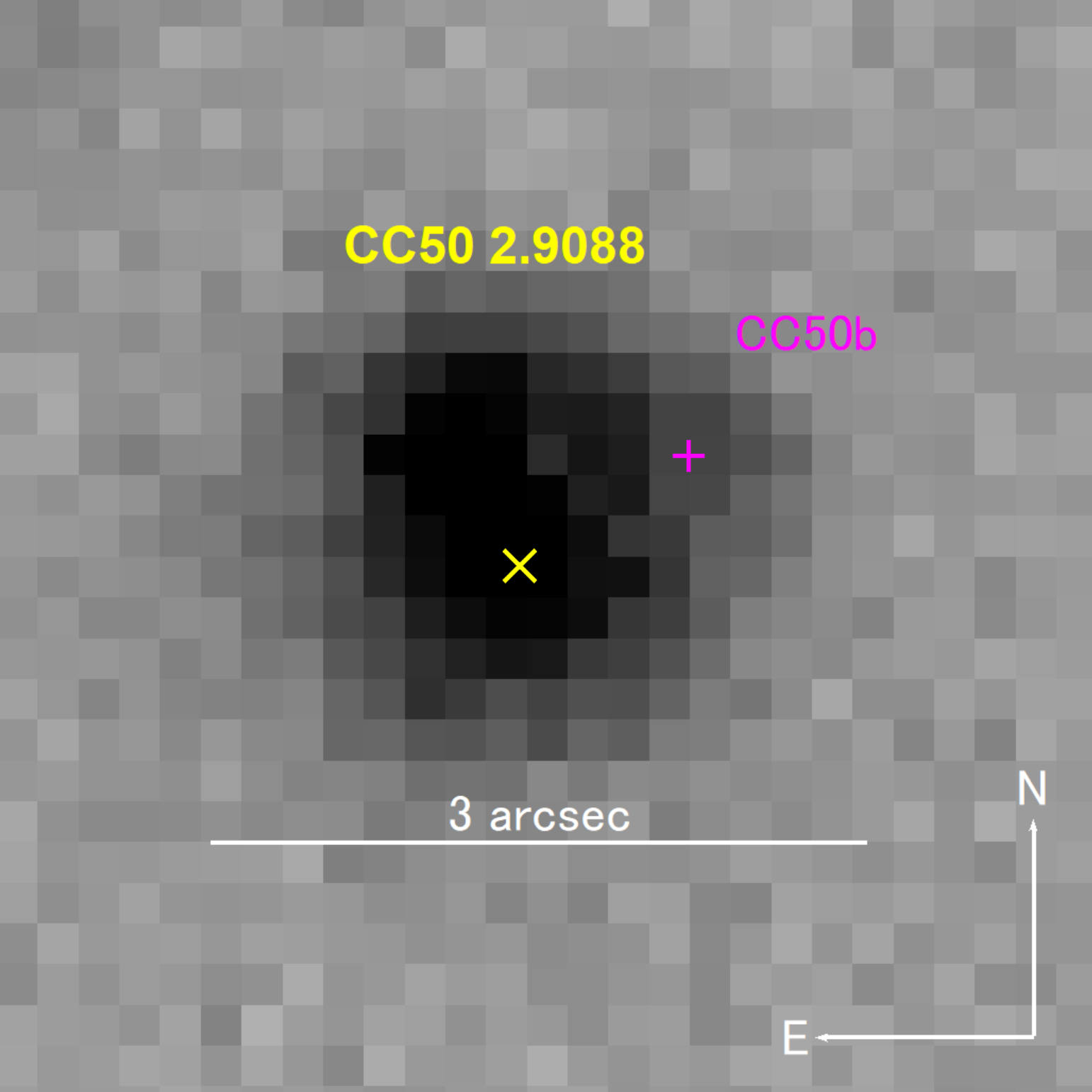}
  \caption{CFHT \textit{i}$'$-band image (69.2\hr integration, seeing
  $\approx\,$$0\farcs66$) showing CC50 and its companion, CC50b, located $\approx\,$1\asec
  NW of CC50. The yellow ``$\times$'' and magenta ``$+$'' mark the location of the AGN in
  CC50 and the \Lya centroid of CC50b, respectively.}
  \label{fig:CC50b_cfht}
\end{figure}

CC50b is also visible in a deep (69.2\hr integration) CFHT \textit{i}$'$-band image
(Figure \ref{fig:CC50b_cfht}), which probes the rest-frame UV ($\lambda_\text{rest} =
1778\text{--}2413\AA$). The detection of broadband UV continuum emission further supports
the interpretation of CC50b as a faint, blue companion galaxy.

The observations also suggest that CC50 may be undergoing a minor merger with CC50b. At
CC50b's position, we detect redshifted ISM absorption lines ($\SiIIp\,\lambda1260\AA$,
$\Oip\,\lambda1302\AA$, $\SiIIp\,\lambda1304\AA$) with velocities consistent with CC50b's
\Nv emission but inconsistent with CC50's inferred disk rotation (Section
\ref{sec:rot_profile}). This suggests that CC50b lies in front of CC50 along our line of
sight and is moving toward CC50 with a velocity of $\approx\,$300\kms. We propose in
Section \ref{sec:formation_pathway} that such galaxy interactions are important in
establishing grand-design, barred-spiral morphology in high-redshift giant spirals.

\section{Comparison With Other High-Redshift Giant Spirals}\label{sec:compare_giant_spirals}

{
\deluxetableshift=-10mm
\movetabledown=5mm

\begin{deluxetable*}{lccccccccc}
\tablecaption{Properties of some high-redshift giant spirals near cosmic noon in the literature\tablenotemark{*}\rotatedpagelabel{tab:superspirals}}
\tablehead{
\colhead{Property} &
\colhead{GWS-CC50} & \colhead{Q2343-BX442} & \colhead{Q2343-BX610} &
\colhead{J0107a} & \colhead{A2744-DSG-z3} & \colhead{ADF22.A1} &
\colhead{COSMOS-74706} & \colhead{Big Wheel} & \colhead{Leviathan}
}
\startdata
\makecell[c]{$z$} & 2.9088 & 2.1765 & 2.2107 & 2.467 & 3.059 & 3.09 & 3.1591 & 3.2452 & 4.0514 \\
\cmidrule(lr){1-10}
$\log(M_\star/M_\odot)$ & $11.14\errs{0.04}{0.05}$ & $10.78\errs{0.14}{0.07}$ & $11.00\errs{0.10}{0.03}$ & $11.65\errs{0.16}{0.14}$ & $10.55$ & $11.4\errs{0.1}{0.2}$ & $10.63\errs{0.13}{0.13}$ & $11.57\errs{0.31}{0.26}$ & $11.34\errs{0.15}{0.22}$ \\
Stellar Age (Gyr) & $\sim$0.65--0.9\tablenotemark{a} & $1.1\errs{1.0}{0.5}$ & $2.75\errs{0.17}{0.65}$ & \nodata & \nodata & \nodata & $0.91\pm0.16$ & \nodata & $0.435\errs{0.317}{0.225}$\tablenotemark{b} \\
SFR ($\mathrm{M}_\odot\yr^{-1}$) & $208\errs{29}{23}$ & $52\errs{37}{21}$ & $141\errs{37}{29}$ & $499\errs{357}{179}$ & $85\pm30$ & $610\errs{340}{270}$ & $42\pm29$ & $250\errs{750}{210}$ & $410\errs{130}{90}$ \\
sSFR\tablenotemark{c} ($\mathrm{Gyr}^{-1}$) & $1.48\errs{0.39}{0.18}$ & $0.87\errs{0.68}{0.38}$ & $1.41\errs{0.38}{0.40}$ & $1.2\errs{1.0}{0.5}$ & $2.40\errs{0.85}{0.56}$ & $2.4\errs{1.5}{1.6}$ & $0.98\pm0.74$ & $0.7\errs{2.1}{0.7}$ & $1.9\errs{1.1}{0.8}$ \\
\cmidrule(lr){1-10}
AGN Present?\tablenotemark{d} & \makecell{Type I\\[3pt](BL, BPT, HIL, X-ray)} & No & Unclear & \makecell{Yes\\[3pt](X-ray)} & No & \makecell{Type II\\[3pt](X-ray)} & No & \makecell{Type II\\[3pt](X-ray, BPT)} & No \\
$\log(\Mbh/M_\odot)$ & $8.84\pm0.42$ & \nodata & \nodata & \nodata & \nodata & $8.5\errs{0.2}{0.3}$\tablenotemark{e} & \nodata & \nodata & \nodata \\
\cmidrule(lr){1-10}
$M_\text{gas}$ ($\times 10^{11}\Msun$) & \nodata & $0.2\errs{0.2}{0.1}$ & $1.2\pm0.2$ & 0.9--3.2 & \nodata & $2.0\pm0.4$\tablenotemark{f} & \nodata & $1.8\errs{1.0}{0.8}$ & $\sim$1--3 \\
$12 + \log(\text{O}/\text{H})$ & $8.5\pm0.1$ & $8.50\errs{0.06}{0.07}$ & $8.63\pm0.02$ & \nodata & \nodata & \nodata & \nodata & \nodata & \nodata \\
\cmidrule(lr){1-10}
$\reff$ (kpc) & $5.2\errs{0.3}{0.2}$ & $\sim$5 & $4.44\pm0.08$ & $\sim$4.5 & $5.0\pm1.5$ & $7.0\pm0.1$ & $\approx$4.78\tablenotemark{g} & $9.6\errs{0.5}{1.2}$ & $4.3\pm0.2$\tablenotemark{h} \\
\sersic Index & $0.68\errs{0.03}{0.03}$ & \nodata & $0.57\pm0.04$ & \nodata & \nodata & $1.7\pm0.1$ & $\approx$0.33\tablenotemark{g} & \nodata & $1.18\pm0.02$\tablenotemark{h} \\
Galactic Bar? & Yes & No & Likely & Yes & No & Yes & Likely & No & No \\
\cmidrule(lr){1-10}
$R_t$ (kpc) & $0.49\pm0.05$ & $3.4\pm0.1$ & \nodata & \nodata & \nodata & 0.52 & \nodata & \nodata & \nodata \\
$\vcirc$ ($\mathrm{km}\s^{-1}$) & $340\pm12$\tablenotemark{i} & $234\errs{49}{29}$ & $295$ & $640\pm100$ & $\sim$200 & $530\pm10$ & \nodata & $304\errs{32}{31}$ & \nodata \\
$\sigma$ ($\mathrm{km}\s^{-1}$) & $48\pm19$\tablenotemark{i} & $71\pm1$ & $60$ & $\lesssim\,$200 & \nodata & $\sim$60 & \nodata & $61\errs{17}{13}$ & $\lesssim\,$110 \\
$\vcirc/\sigma$\tablenotemark{c} & $7.1\pm3.2$\tablenotemark{i} & $3.30\errs{0.69}{0.41}$ & $4.9$ & $\gtrsim\,$3 & \nodata & $8.8\pm1.5$ & \nodata & $5.0\errs{1.5}{1.2}$ & \nodata \\
Toomre $Q$ & $0.5\pm0.2$\tablenotemark{i} & $\lesssim1$ & $0.47$ & 0.2--0.7 & \nodata & $0.7\pm0.2$ & \nodata & \nodata & \nodata \\
\cmidrule(lr){1-10}
\makecell[l]{Current\\Environment\,\tablenotemark{j}} &
\makecell{Overdensity, Companion,\\Likely Minor Merger} & Minor Merger &
\makecell{Wide Companion,\\Possible Overdensity} &
\makecell{No Obvious\\Companion} &
\makecell{Minor Merger,\\Possible Overdensity} & Overdensity &
\makecell{Possible\\Companion} &
\makecell{Overdensity,\\Possible Companion} &
\makecell{Overdensity,\\Companion}\\[6pt]
\enddata
\tablerefs{GWS-CC50:\ this work. Q2343-BX442:\ \citet{Law2012_spiral}. Q2343-BX610:\
\citet{ForsterSchreiber2011, Newman2014, Brisbin2019, Genzel2023, Lee2024,
Arriagada-Neira2025, Chen2026_BX610}. J0107a:\ \citet{Huang2023,Huang2025}. A2744-DSG-z3:\
\citet{Wu2023}. ADF22.A1:\ \citet{Umehata2025}. COSMOS-74706:\ \citet{Ivanov2026,
Y_Cheng2026}. Big Wheel:\ \citet{Wang2025}. Leviathan:\ \citet{Baker2026}. All values and
errors are as originally reported.}
\tablenotetext{*}{Two other high-redshift giant spirals without observed AGN activity (see
also the Acknowledgements):\ EGS-23205 \cite[$z=2.136$ and barred with a possible
companion,][]{Guo2023} and K20-ID7 \citep[$z=2.224$ and possibly undergoing a minor
merger,][]{ForsterSchreiber2018, Genzel2023, Parlanti2026}.}
\tablenotetext{a}{The stellar age of CC50 inferred from SED fitting is
$0.65\errs{0.09}{0.14}$\Gyr (Table \ref{tab:bagpipes_results}), while the age inferred in
the nuclear region using full-spectrum fitting is $\sim$0.9\Gyr (Table
\ref{tab:ppxf_properties}). Both estimates suggest that the stellar population in CC50 is
relatively mature.}
\tablenotetext{b}{The age quoted for Leviathan is the lookback time for the galaxy to form
50\% of its stellar mass ($t_{50}$).}
\tablenotetext{c}{The values for sSFR and $\vcirc/\sigma$ are calculated from the
tabulated values if not explicitly reported in the corresponding paper.}
\tablenotetext{d}{BL = broad line(s) observed (e.g., \Ha, \Hb, \Mgii), BPT = object is in
the AGN portion of the $\Oiii/\Hb$ vs.\ $\Nii/\Ha$ diagram of \citet{BPT}, HIL =
high-ionization lines associated with the AGN (e.g., \Nv, \Civ, \Nev, \Fevii) observed,
X-ray = detected in X-rays.}
\tablenotetext{e}{The mass of the Type II AGN in ADF22.A1 was inferred from SED fitting to
broadband photometry \citep{Monson2023, Umehata2025}.}
\tablenotetext{f}{This $M_\text{gas}$ for ADF22.A1 assumes a molecular gas conversion
factor of $\alpha_\text{CO}=2.5\Msun\,(\mathrm{K}\kms\pc^2)^{-1}$ \citep[section
3.6]{Umehata2025}.}
\tablenotetext{g}{These \reff and $n$ correspond to the outer disk component of
COSMOS-74706 (i.e., not the inner region modeled as a bar) measured in F277W, the same
filter as our NIRCam observations of CC50.}
\tablenotetext{h}{These \reff and $n$ are for a single-\sersic fit to Leviathan in F444W.}
\tablenotetext{i}{These values are the average for CC50's off-nuclear (NE and SW)
regions.}
\tablenotetext{j}{Only companions, mergers, and overdensities (or their absence) that are
explicitly mentioned are included here.}
\end{deluxetable*}
}

To date, only a small number of similarly large disk galaxies have been reported at high
redshift (e.g., at $z\sim3$:\ \citealp{Wu2023,Umehata2025,Wang2025}; \citealp{Y_Cheng2026}
and \citealp{Ivanov2026}). Their properties are summarized in Table
\ref{tab:superspirals}, and these systems share several broad similarities with CC50. By
construction, the giant spirals included in Table~\ref{tab:superspirals} are all massive
($M_\star \gtrsim 10^{10.5}\Msun$), with large ($\reff\gtrsim5\kpc$)
rotationally-supported disks ($\vcirc/\sigma > 3$), and sSFRs consistent with the
star-forming main sequence at their respective redshifts.

Their Toomre $Q$ parameters are also consistent with ongoing gravitational instability and
star formation. As a rough estimate of CC50's Toomre $Q$, we assume a constant stellar
surface density across the disk:\ $\Sigma_\star=M_\star/(\pi R^2)$ with $R=10\kpc$
corresponding to the optical radius of the galaxy, a constant gas surface density:\
$\Sigma_\text{gas}=10^7\Msun\kpc^{-2}$ from measurements of $z\sim1.5\text{--}3$ galaxies
\citep{Tacchella2016_density}, and comparable stellar and gas radial velocity
dispersions:\ $\sigma_{r,\text{gas}}=\sigma_{r,\star}$. For a flat rotation curve, the
epicyclic frequency is $\kappa=\sqrt{2}\Omega=\sqrt{2}\vcirc/R$. Using these values, the
effective Toomre $Q$ parameter for a two-component (stellar + gas) disk is
\citep{Wang1994}:
\begin{equation}\label{eq:toomre_q}
  Q_\text{eff} \approx \frac{\kappa}{\pi G}
  \left(\frac{\Sigma_\text{gas}}{\sigma_{r,\text{gas}}}
  + \frac{\Sigma_\star}{\sigma_{r,\star}}\right)^{-1}
  \approx 0.5\pm0.2
\end{equation}
at CC50's NE and SW regions, where there is substantial \Ha emission. Here, the quoted
error reflects only measurement uncertainties and does not include systematics from the
assumed surface densities, equality of velocity dispersions, etc. The derived value of
$Q\lesssim1$ indicates that the disk is gravitationally unstable in these regions,
consistent with active star formation inferred from SED fitting and with the theoretical
expectation that star-forming regions self-regulate toward $Q\sim1$. We note that Equation
\eqref{eq:toomre_q} can underpredict the true Toomre $Q$ by up to $\approx\,$40\%
\citep{Romeo2011}, but this correction would not change our qualitative conclusion.

Another common feature of these high-redshift giant spirals is their overdense
environment. All but one of the $z\gtrsim3$ systems in Table \ref{tab:superspirals} are
reported to reside in overdensities (the environment of CC50 is described in Section
\ref{sec:protocluster}). With the exception of ADF22.1 \citep{Umehata2025} and the Big
Wheel \citep{Wang2025}, the galaxies in Table \ref{tab:superspirals} were discovered
serendipitously in fields not specifically targeting overdensities at their redshifts. As
we discuss in Section \ref{sec:formation_pathway}, such environments may be important---or
even required---for assembling large stellar masses with giant rotationally-supported
disks at high redshifts.

An overwhelming majority of the giant spirals in Table \ref{tab:superspirals} also show
evidence for some form of ongoing interaction, such as companion galaxies or minor
mergers. These interactions may help facilitate the development of spiral structure, as
discussed further in Section \ref{sec:formation_pathway}.

It is also worth noting that the apparent morphology of these high-redshift giant spirals,
CC50 included, varies substantially with passband:\ the giant spiral structure becomes
less evident at shorter rest-frame wavelengths (e.g., blue optical and UV for CC50). From
the small sample known to date, it appears that high-resolution imaging at rest-optical
wavelengths or longer is necessary to reliably identify these systems. Identifying
high-redshift giant spirals also depends on viewing angle (e.g., it would be hard to
characterize a galaxy as a high-$z$ giant spiral if it were nearly edge-on). Suppose that
high-$z$ giant spirals can be confidently identified only at inclinations $i\leq
60\degree$ (i.e., $b/a \geq 0.5$). For isotropically distributed orientations, the
probability density of observing a galaxy at inclination $i$ is $p(i)=\sin i$, implying
that only half of all high-$z$ giant spirals would be identified as such. Thus, projection
effects alone could imply that the true abundance of high-redshift giant spirals is
roughly twice the observed rate.

Finally, CC50 is the only high-redshift giant spiral in Table \ref{tab:superspirals} where
we see the AGN \emph{unobscured} (i.e., is broad-lined, or Type
I)\footnote{\label{fn:M1149}\citet{Wang2026} report that the barred-spiral galaxy
M1149-BSG-z5 ($z=5.102$) may host a broad-line AGN, but the disk is not nearly as large
($\reff=2.61\pm0.02$) as the other tabulated giant spirals and it is at a very different
redshift. Note that M1149-BSG-z5 has a companion and resides in a possible overdensity.}.
Yet despite hosting a Type I AGN, CC50's AGN emission does not dominate the stellar
continuum\footnote{This is possibly because the AGN emission suffers much greater dust
attenuation than the starlight (cf.\ Sections \ref{sec:sed} and
\ref{sec:neb_kinematics}).}, which has allowed us to characterize both the AGN and the
host galaxy stellar population, nebular properties, disk structure, and stability.

\section{Possible Formation Pathway and Future Evolution}\label{sec:formation_pathway}

We now outline a possible formation scenario for CC50 that accounts for its key observed
properties. We also consider which aspects of this scenario may apply to the broader
population of high-$z$ giant spirals.

As noted in Section \ref{sec:compare_giant_spirals}, nearly all known giant spirals at
$z\gtrsim3$ reside in overdense regions of the cosmic web, suggesting that their
environments may play an important role in producing their unusual morphologies. The
abundant gas reservoirs associated with these overdensities may facilitate rapid gas
accretion and the build-up of large stellar masses, as previously suggested by studies of
individual high-$z$ giant spirals \citep[e.g.,][]{Wang2025, Umehata2025}. Hydrodynamical
simulations indicate that the gas may be supplied by large-scale inflows from the cosmic
web that become approximately coplanar with the disk \citep[e.g.,][]{Danovich2015,
Kretschmer2020, Kretschmer2022} or by accretion from a CGM whose net angular momentum is
aligned with the galaxy's \citep{Jiang2025}. In either case, the inflowing gas can grow
the disk and coherently contribute to its rotation.

\begin{figure*}[tb]
  \centering
  \includegraphics[width=\textwidth]{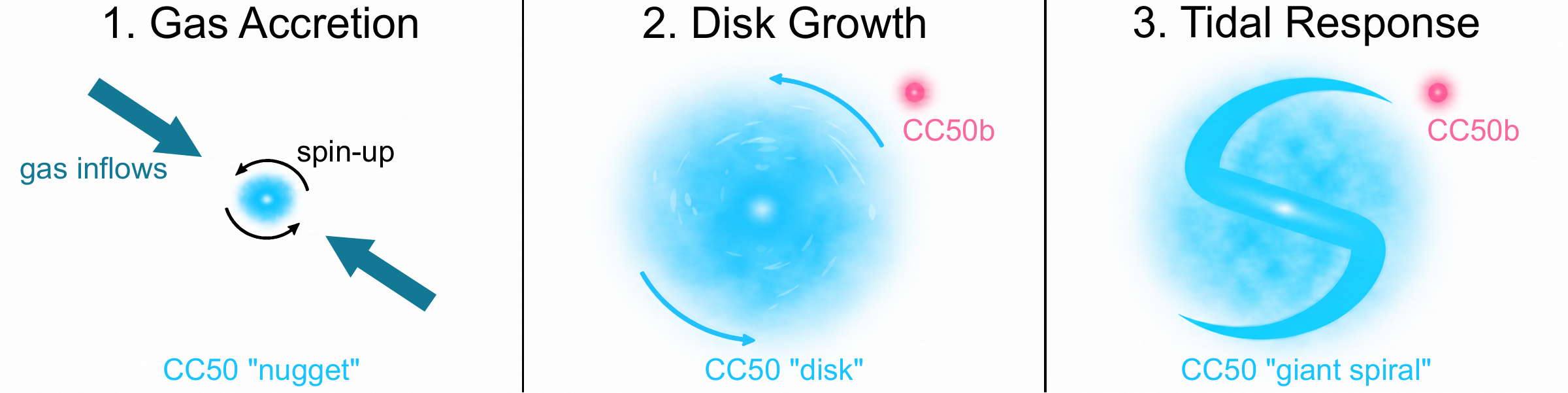}
  \caption{A three-panel cartoon illustrating a possible formation pathway for high-$z$
  giant spirals (using CC50 as an example). Panel 1:\ filaments (oriented in the plane of
  the sky in the case of CC50, cf.\ Figure \ref{fig:cfht_filaments}) supply gas to a
  high-$z$ galaxy located in a cosmic node, ``spinning up'' the galaxy. Panel 2:\ the
  coherent gas accretion produces a giant disk with net angular momentum (oriented
  approximately along our line of sight in the case of CC50). Panel 3:\ tidal torques from
  protocluster members (such as CC50b, cf.\ Figures \ref{fig:lya_maps} and
  \ref{fig:CC50b_cfht}) induce grand-design spiral structure (e.g., Figure
  \ref{fig:cc50_rgb}). This figure was generated by GPT-6.1 Sol High with careful
  prompting by the authors.}
  \label{fig:cartoon}
\end{figure*}

Importantly, although many galaxies reside in overdense regions, very few are \emph{giant
high-redshift spirals} (cf.\ Table \ref{tab:superspirals}). A possible explanation for
their rarity is that they require unusual conditions even within overdense environments,
e.g., in specific locations within overdensities---namely cosmic nodes---where gas streams
from multiple filaments could generate vorticity and supply the angular momentum needed to
form giant disks. In the case of CC50, Figure~\ref{fig:cfht_filaments} suggests that at
least two filaments traced by known $z=2.91$ protocluster members appear to converge near
CC50. Gas flowing toward the cosmic node along these filaments oriented approximately in
the plane of the sky could have generated net angular momentum along our line of sight,
consistent with the nearly face-on orientation of CC50's disk. A cartoon schematically
illustrating this idea is shown in Figure \ref{fig:cartoon}.

Recent theoretical work further suggests that a relatively quiescent assembly history may
be required to form these giant disks at high-$z$ \citep{Jiang2025, Quadri2026}.
Alternatively, a formation pathway proposed for some low-redshift ``super-spirals''
involves gas-rich major mergers in which the large disk survives or reforms after the
merger \citep{Ogle2016}. A similar mechanism may operate at high redshift, although our
observations do not favour one scenario over another.

\setlength{\savedfootins}{\skip\footins}
\setlength{\skip\footins}{11pt}
\AddToHookNext{shipout/after}{\global\skip\footins=\savedfootins\relax}
Once a disk has formed, interactions within the protocluster can tidally torque it and
excite non-axisymmetric modes, producing spiral arms and galactic bars
\citep[e.g.,][]{Oh2008}, as illustrated in Figure \ref{fig:cartoon}. Indeed, nearly all
known high-$z$ giant spirals show evidence for a companion galaxy (Table
\ref{tab:superspirals}). The resulting spiral structure may then be strengthened through
bar-driven perturbations \citep[e.g.,][]{Baba2015} and/or swing amplification
\citep{Goldreich1965, Julian1966}.

Regardless of the precise mechanisms involved, what appears fairly convincing is that the
protocluster environment and galaxy interactions are critical for establishing the giant
spiral morphology. Comparison with other known high-$z$ giant spirals suggests that
overdense regions may provide the gas and angular momentum needed to build unusually
massive, extended disks, and interactions with neighbouring galaxies may help excite and
maintain their spiral structure.

CC50's structure may also have influenced its nuclear activity. In particular, its bar
could have helped fuel the AGN, as bar formation can drive gas toward galactic centers
\citep{Fanali2015}. Notably, all but one of the high-$z$ giant spirals with evidence for
AGN activity also appear to have a galactic bar. Radiation from CC50's AGN could, in turn,
ionize the CGM, producing \Lya emission in situ while reducing \Lya resonant scattering.
The observed \Lya linewidths are consistent with gravitational gas motions in CC50's CGM.
Adopting $M_{200c}\sim10^{12.5}\Msun$ and a Navarro--Frenk--White halo density profile
\citep{Navarro1997} with $c\approx3.57$ at $z=2.9088$ \citep{Dutton2014} gives
$M_\text{NFW}(10<R<50\kpc)\approx 1.26\times10^{12}\Msun$. Adding the measured
$\Mdyn(R<10\kpc)=(2.73\pm0.27)\times10^{11}\Msun$ (Section \ref{sec:rot_profile}) yields
$M_\text{tot}(R<50\kpc)\approx1.5\times10^{12}\Msun$. At a fiducial
$R_\text{CGM}\sim50\kpc$, this corresponds to $\text{FWHM}\sim490\text{--}850\kms$,
assuming the gas dispersions in the halo range from $\sigma_\text{LOS} \sim
\vcirc/\sqrt{3}$ to $\sigma_\text{LOS} \sim \vcirc$. Finally, if CC50b is sufficiently
close to CC50, then (as discussed in Section \ref{sec:companion}) CC50's AGN could also
contribute to the nearby spatially offset \Nv emission (alternatively, CC50b may host an
AGN of its own).

As discussed in Sections \ref{sec:neb_kinematics} and \ref{sec:outflows}, CC50 shows
evidence for outflows traced by \Oiii emission ($v_\text{max}=1429\pm80\kms$),
interstellar \Civ absorption ($\Delta v \approx -1200\kms$), and potentially several other
emission and absorption lines associated with AGN or stellar feedback. If some of this
outflowing material remains gravitationally bound (for reference,
$v_\text{esc}\sim1000\kms$ at $R=R_\text{disk}\sim10\kpc$ for an NFW halo with
$M_{200c}\sim10^{12.5}\Msun$ and $c=3.57$), it may enter the CGM and later re-accrete onto
the galaxy, forming a so-called galactic fountain. Such recycling has been proposed as a
mechanism that could promote coherent disk growth \citep{Rizzo2026}, although there is
currently no direct evidence for a galactic fountain in CC50. Simulations of high-$z$
giant disks also show strong angular momentum alignment between the disk and CGM
\citep{Jiang2025}, raising the speculative possibility that galactic fountains could help
establish or maintain this alignment.

Recent simulations suggest that disk instabilities can reduce the unusually large sizes of
high-$z$ giant disks over just a few dynamical times \citep{Jiang2025}. External
perturbations can also disrupt dynamically cold disks:\ in one $z\sim3.5$ simulation,
mergers and counter-rotating streams disrupted a thin disk ($v_\phi/\sigma_r\approx5$)
after $\sim$5 rotation periods \citep{Kretschmer2022}\footnote{In contrast, simulations
evolving a high-$z$ giant disk \emph{in isolation} find that it can remain stable for
several Gyr \citep{Quadri2026}. These isolated simulations do not, however, capture the
interactions and environmental perturbations likely to affect CC50 and other known
$z\gtrsim2$ giant spirals.}. CC50's grand-design spiral morphology may likewise be
short-lived. If it is driven in part by interaction with the companion, the spiral pattern
is expected to evolve substantially on timescales of $\sim$0.1--1\Gyr \citep{Oh2008,
Law2012_spiral}. The relatively short lifetimes of both the grand-design spiral structure
and the extreme disk size may partly explain the rarity of such galaxies at high redshift.

In the long term, CC50's location in a protocluster and the presence of a companion will
strongly influence its subsequent evolution. Future mergers, cluster virialization, and
the development of a hot intracluster medium are likely to substantially reshape CC50 and
may ultimately transform it into an elliptical or S0-type galaxy by $z=0$. We are
therefore observing CC50 during a fleeting phase of its evolution---after the emergence of
its giant barred-spiral structure, AGN activity, and surprisingly mature stellar
population, but before disk instabilities, galaxy interactions, and cluster evolution
substantially disrupt the galaxy.

\section{Summary}\label{sec:summary}

How giant disks with well-developed spiral structure form in the turbulent early Universe
remains an open question in galaxy formation. In this work, we have presented the
discovery and detailed analysis of an unusually large and well-formed grand-design
barred-spiral galaxy hosting a broad-line AGN at $z=2.9088$ known as GWS-CC50. We
summarize our main findings below.

\begin{itemize}[leftmargin=*]
  \item CC50 is a giant barred-spiral galaxy at $z_\text{sys}=2.9088$ with
  $\log(M_\star/M_\odot)=11.14\errs{0.04}{0.05}$ (Section \ref{sec:sed}) and
  $\reff=5.2\errs{0.3}{0.2}\kpc$ (Section \ref{sec:phot_decomp}) that hosts an active
  supermassive black hole with $\log(\Mbh/M_\odot)=8.84\pm0.42$ (Section
  \ref{sec:bh_mass}) and resides in a protocluster environment (Section
  \ref{sec:protocluster}). Its disk is \mbox{$\approx\,$2$\times$} larger than those
  predicted by TNG50 simulations for similar $M_{\star}$ (Section
  \ref{sec:size-mass_relation}).

  \item CC50 appears to be remarkably similar to $z=0$ disk galaxies. It is relatively
  metal-rich ($Z_\star \approx 0.8\Zsun$, Section \ref{sec:nuc_stellar_props};
  $\OH_\text{neb}\approx-0.16$ at $R\sim8\kpc$, Section \ref{sec:neb_props}), is
  consistent with local BH--galaxy scaling relations (Section \ref{sec:bh_mass}), and its
  nebular line ratios place it within the AGN region of the low-redshift BPT diagram
  (Section \ref{sec:neb_props}).

  \item The nuclear spectrum of CC50 contains several high-ionization forbidden lines
  rarely observed in high-redshift AGN spectra, possibly owing to minimal dust obscuration
  of the NLR (Section \ref{sec:high_ion_lines}). However, CC50's BLR is appreciably
  attenuated by dust (Section \ref{sec:neb_kinematics}).

  \item From modeling the observed kinematics, we infer a circular velocity of
  $\vcirc=340\pm12\kms$ and rotation-dominated dynamics ($\vcirc/\sigma=7.1\pm3.2$) for
  the disk (Section \ref{sec:rot_profile}).

  \item Emission line kinematics are consistent with a spatially stratified NLR in CC50
  (Section \ref{sec:outflows}). The spectra of the nuclear region of CC50 also show clear
  evidence for AGN-driven outflows (Section \ref{sec:outflows}), and possibly
  supernova-driven outflows (Section \ref{sec:neb_kinematics}). The velocity offsets
  relative to $z_\text{sys}$ of features identified in the rest-optical (\textit{JWST})
  and rest-UV (KCWI) spectra are summarized in Table \ref{tab:redshifts}.

{
\setlength{\tabcolsep}{1pt}
\begin{deluxetable}{l r@{$\,\pm\,$}l}[tb]
\tablecaption{Velocity offsets in CC50 relative to $z_\text{sys}=2.9088$\label{tab:redshifts}}
\tablehead{\multicolumn{1}{c}{Feature} & \multicolumn{2}{c}{$\Delta v$ (km$\s^{-1}$)}}
\startdata
Stellar Continuum (Section \ref{sec:nuc_stellar_props}) & 0 & 31 \\
Nebular Emission Lines in Nucleus (Section \ref{sec:neb_kinematics}) & $-$97.2 & 2.5 \\
Coronal Emission Lines in Nucleus (Section \ref{sec:neb_kinematics}) & $-$123 & 18 \\
UV ISM Absorption Lines (Section \ref{sec:neb_kinematics}) & $-$169 & 30 \\
Redshift Implied by the 2D Rotation Model (Section \ref{sec:rot_profile}) & \multicolumn{2}{c}{\hspace*{2.5ex}$\approx\,$0} \\
Low-Ionization Emission Lines (Section \ref{sec:outflows}) & $+$30 & 21 \\
$v_\text{max}$ from \Oiii Emission Blue Wing (Section \ref{sec:outflows}) & $-$1429 & 80 \\
Interstellar \Civ Absorption (Section \ref{sec:outflows}) & \multicolumn{2}{c}{$\approx\,$$-$1200} \\
\Lya Emission Line (Section \ref{sec:two_lya_components}) & $-$10.9 & 1.2 \\
\enddata
\tablecomments{Four independent methods give redshifts consistent with the best-fitting
stellar redshift from Section \ref{sec:nuc_stellar_props}:\ $z_\star=2.9088\pm0.0004$.}
\end{deluxetable}
}

  \item The kinematics and spatial distribution of \Lya emission from the CGM of CC50
  suggest that the emission is relatively unaffected by resonant scattering, favouring
  direct photoionization of CGM gas by the extreme UV (EUV) spectrum of the AGN (Section
  \ref{sec:two_lya_components}). There may also be significant LyC leakage from CC50
  (Section \ref{sec:two_lya_components}).

  \item CC50 may be undergoing a minor merger with a companion galaxy, which we call
  ``CC50b'' (Section \ref{sec:companion}). The detection of \Nv emission coincident with
  the redshift and position of CC50b suggests either that CC50b hosts its own AGN or that
  it lies sufficiently close to CC50 for EUV radiation from CC50's AGN to photoionize its
  gas (Section \ref{sec:companion}).

  \item CC50 and other known high-$z$ giant spirals preferentially form in overdense
  regions of the Universe, and nearly all have at least one companion galaxy (Section
  \ref{sec:compare_giant_spirals}). By considering the properties that these high-redshift
  giant spirals have in common, we argued that their overdense environments were crucial
  in forming their large disks, and tidal interactions from neighbouring galaxies helped
  form their spiral structure (Section \ref{sec:formation_pathway}). In particular,
  high-$z$ giant spirals such as CC50 may form at cosmic nodes, where converging gas
  streams generate vorticity and supply the angular momentum needed to create their giant
  disks (Section \ref{sec:formation_pathway}).

  \item The formation of CC50's galactic bar may have helped trigger and fuel its AGN
  activity (Section \ref{sec:formation_pathway}). Notably, all but one of the high-$z$
  giant spirals hosting AGN also exhibit bars (Section \ref{sec:compare_giant_spirals}).

  \item CC50's extraordinarily large disk and well-formed spiral structure are expected to
  be transient, lasting only a few dynamical times (Section \ref{sec:formation_pathway});
  this may help explain the rarity of such systems at high-redshift. By $z=0$, CC50 will
  almost certainly have transformed into an S0-type or elliptical galaxy (Section
  \ref{sec:formation_pathway}).
\end{itemize}

Although we have characterized CC50 in detail, the broader \emph{population} of high-$z$
giant spirals remains poorly understood. Beyond observational challenges associated with
finding these rare systems (see also Section \ref{sec:compare_giant_spirals}), it is still
unclear whether the properties of such galaxies in simulations \citep{Jiang2025} are
representative of observations. A systematic search for additional high-$z$ giant disks
with detailed measurements of their physical properties and environments is therefore
essential to testing theories of galaxy formation and to understanding how such extreme
systems could emerge so early in cosmic history.

\begin{acknowledgments}

We thank Fangzhou Jiang, Nik Prusinski, and Tirth Surti for helpful discussions, as well
as for the many productive conversations at the Cosmic Ecosystems Conference, held at
Perimeter Institute from 28 July to 1 August 2025, and the 2026 Keck Science Meeting at
Caltech (3--4 September 2026).

I.C.\ is generously supported by a Canada Graduate Research Scholarship from the Natural
Sciences and Engineering Research Council of Canada (NSERC), funding reference number
721706999. Cette recherche a été financée en partie par le Conseil de recherches en
sciences naturelles et en génie du Canada (CRSNG), numéro de référence 721706999. This
work was additionally supported in part by grant JWST-GO-01869.002-A from the Space
Telescope Science Institute (STScI).

This work is based in part on observations made with the NASA/ESA/CSA \textit{James Webb
Space Telescope}. The data were obtained from the Mikulski Archive for Space Telescopes at
the Space Telescope Science Institute, which is operated by the Association of
Universities for Research in Astronomy, Inc., under NASA contract NAS5-03127 for
\textit{JWST}. These observations are associated with program GO-1869 (PI:\ D.~Schaerer).
This work also used data from the Canadian Astronomy Data Centre operated by the National
Research Council of Canada with the support of the Canadian Space Agency, and the
NASA/IPAC Infrared Science Archive at the Infrared Processing and Analysis Center at
Caltech. The authors wish to recognize and acknowledge the very significant cultural role
and reverence that the summit of Maunakea has always had within the Native Hawaiian
community. We are most fortunate to have the opportunity to conduct observations from this
mountain.

After completing the manuscript, GPT 6.1-Sol High was used to double-check the authors'
initial (manual) literature search of high-redshift giant spirals, where it identified the
following additional galaxies:\ EGS-23205, Q2343-BX610, and K20-ID7. These were presumably
missed because they are not at $z\sim3$, but are now included in Table
\ref{tab:superspirals} for completeness. The authors consulted the original papers before
including these objects. GPT-6.1 Sol High was also used to create Figure
\ref{fig:cartoon}, with careful prompting by the authors.

\end{acknowledgments}

\facilities{CFHT (MegaCam, WIRCam), Keck:I (MOSFIRE), Keck:II (KCWI), \textit{HST}
(WFPC2), \textit{JWST} (NIRCam, NIRSpec MSA), \textit{Spitzer} (IRAC), \textit{CXO}
(ACIS)}

\software{\texttt{numpy} \citep{numpy}, \texttt{matplotlib} \citep{matplotlib},
\texttt{astropy} \citep{astropy},
\texttt{lineid\_plot}\footnote{\url{https://github.com/phn/lineid_plot} and
\url{https://asd.gsfc.nasa.gov/archive/idlastro/ftp/pro/plot/lineid_plot.pro}},
\texttt{OverCite} \citep{Shariat2026}, and other software stated in the text.}

\bibliography{citations}{}

@article{Anderson00_toward_high-precision,
  author        = {{Anderson}, Jay and {King}, Ivan R.},
  title         = {{Toward High-Precision Astrometry with WFPC2. I. Deriving an Accurate Point-Spread Function}},
  journal       = {\pasp},
  year          = 2000,
  month         = oct,
  volume        = {112},
  number        = {776},
  pages         = {1360-1382},
  doi           = {10.1086/316632},
  archiveprefix = {arXiv},
  eprint        = {astro-ph/0006325},
  primaryclass  = {astro-ph},
  adsurl        = {https://ui.adsabs.harvard.edu/abs/2000PASP..112.1360A},
}

@misc{Anderson16_empirical_models,
  author       = {{Anderson}, Jay},
  title        = {{Empirical Models for the WFC3/IR PSF}},
  howpublished = {Instrument Science Report WFC3 2016-12, 42 pages},
  year         = 2016,
  month        = mar,
  pages        = {12},
  adsurl       = {https://ui.adsabs.harvard.edu/abs/2016wfc..rept...12A},
}

@article{Arriagada-Neira2025,
  author        = {{Arriagada-Neira}, Sebasti{\'a}n and {Herrera-Camus}, Rodrigo and {Villanueva}, Vicente and {F{\"o}rster Schreiber}, Natascha M. and {Lee}, Minju and {Bolatto}, Alberto and {Chen}, Jianhang and {Genzel}, Reinhard and {Liu}, Daizhong and {Renzini}, Alvio and {Tacconi}, Linda J. and {Tozzi}, Giulia and {{\"U}bler}, Hannah},
  title         = {{Deep kiloparsec view of the molecular gas in a massive star-forming galaxy at cosmic noon}},
  journal       = {\aap},
  year          = 2025,
  month         = apr,
  volume        = {696},
  eid           = {A83},
  pages         = {A83},
  doi           = {10.1051/0004-6361/202452652},
  archiveprefix = {arXiv},
  eprint        = {2410.14781},
  primaryclass  = {astro-ph.GA},
  adsurl        = {https://scixplorer.org/abs/2025A&A...696A..83A},
}

@article{Asplund2021,
  author        = {{Asplund}, M. and {Amarsi}, A.~M. and {Grevesse}, N.},
  title         = {{The chemical make-up of the Sun: A 2020 vision}},
  journal       = {\aap},
  year          = 2021,
  month         = sep,
  volume        = {653},
  eid           = {A141},
  pages         = {A141},
  doi           = {10.1051/0004-6361/202140445},
  archiveprefix = {arXiv},
  eprint        = {2105.01661},
  primaryclass  = {astro-ph.SR},
  adsurl        = {https://ui.adsabs.harvard.edu/abs/2021A&A...653A.141A},
}

@article{astropy,
  author        = {{Astropy Collaboration} and {Price-Whelan}, Adrian M. and {Lim}, Pey Lian and {Earl}, Nicholas and {Starkman}, Nathaniel and {Bradley}, Larry and {Shupe}, David L. and {Patil}, Aarya A. and {Corrales}, Lia and {Brasseur}, C.~E. and et al.},
  title         = {{The Astropy Project: Sustaining and Growing a Community-oriented Open-source Project and the Latest Major Release (v5.0) of the Core Package}},
  journal       = {\apj},
  year          = 2022,
  month         = aug,
  volume        = {935},
  number        = {2},
  eid           = {167},
  pages         = {167},
  doi           = {10.3847/1538-4357/ac7c74},
  archiveprefix = {arXiv},
  eprint        = {2206.14220},
  primaryclass  = {astro-ph.IM},
  adsurl        = {https://ui.adsabs.harvard.edu/abs/2022ApJ...935..167A},
}

@article{Baba2015,
  author        = {{Baba}, Junichi},
  title         = {{Short-term dynamical evolution of grand-design spirals in barred galaxies}},
  journal       = {\mnras},
  year          = 2015,
  month         = dec,
  volume        = {454},
  number        = {3},
  pages         = {2954-2964},
  doi           = {10.1093/mnras/stv2220},
  archiveprefix = {arXiv},
  eprint        = {1509.07239},
  primaryclass  = {astro-ph.GA},
  adsurl        = {https://ui.adsabs.harvard.edu/abs/2015MNRAS.454.2954B},
}

@article{Baker2026,
  author        = {{Baker}, William M. and {Valentino}, Francesco and {Hjorth}, Jens and {Brammer}, Gabriel and {Dudzevi{\v{c}}i{\={u}}t{\.{e}}}, Ugn{\.{e}} and {Ito}, Kei and {Pensabene}, Antonio and {Zhu}, Pengpei},
  title         = {{Leviathan: a very massive, extended sub-millimetre galaxy spectroscopically confirmed at $\rm z = 4.05$}},
  journal       = {arXiv e-prints},
  year          = 2026,
  month         = oct,
  eid           = {arXiv:2610.27101},
  pages         = {arXiv:2610.27101},
  doi           = {10.48550/arXiv.2610.27101},
  archiveprefix = {arXiv},
  eprint        = {2610.27101},
  primaryclass  = {astro-ph.GA},
  adsurl        = {https://ui.adsabs.harvard.edu/abs/2026arXiv261027101B},
}

@article{bc03,
  author        = {{Bruzual}, G. and {Charlot}, S.},
  title         = {{Stellar population synthesis at the resolution of 2003}},
  journal       = {\mnras},
  year          = 2003,
  month         = oct,
  volume        = {344},
  number        = {4},
  pages         = {1000-1028},
  doi           = {10.1046/j.1365-8711.2003.06897.x},
  archiveprefix = {arXiv},
  eprint        = {astro-ph/0309134},
  primaryclass  = {astro-ph},
  adsurl        = {https://ui.adsabs.harvard.edu/abs/2003MNRAS.344.1000B},
}

@article{Belfiore19_data_analysis,
  author        = {{Belfiore}, Francesco and {Westfall}, Kyle B. and {Schaefer}, Adam and {Cappellari}, Michele and {Ji}, Xihan and {Bershady}, Matthew A. and {Tremonti}, Christy and {Law}, David R. and {Yan}, Renbin and {Bundy}, Kevin and {Shetty}, Shravan and {Drory}, Niv and {Thomas}, Daniel and {Emsellem}, Eric and {S{\'a}nchez}, Sebasti{\'a}n F.},
  title         = {{The Data Analysis Pipeline for the SDSS-IV MaNGA IFU Galaxy Survey: Emission-line Modeling}},
  journal       = {\aj},
  year          = 2019,
  month         = oct,
  volume        = {158},
  number        = {4},
  eid           = {160},
  pages         = {160},
  doi           = {10.3847/1538-3881/ab3e4e},
  archiveprefix = {arXiv},
  eprint        = {1901.00866},
  primaryclass  = {astro-ph.GA},
  adsurl        = {https://ui.adsabs.harvard.edu/abs/2019AJ....158..160B},
}

@article{Bentz2013,
  author        = {{Bentz}, Misty C. and {Denney}, Kelly D. and {Grier}, Catherine J. and {Barth}, Aaron J. and {Peterson}, Bradley M. and {Vestergaard}, Marianne and {Bennert}, Vardha N. and {Canalizo}, Gabriela and {De Rosa}, Gisella and {Filippenko}, Alexei V. and {Gates}, Elinor L. and {Greene}, Jenny E. and {Li}, Weidong and {Malkan}, Matthew A. and {Pogge}, Richard W. and {Stern}, Daniel and {Treu}, Tommaso and {Woo}, Jong-Hak},
  title         = {{The Low-luminosity End of the Radius-Luminosity Relationship for Active Galactic Nuclei}},
  journal       = {\apj},
  year          = 2013,
  month         = apr,
  volume        = {767},
  number        = {2},
  eid           = {149},
  pages         = {149},
  doi           = {10.1088/0004-637X/767/2/149},
  archiveprefix = {arXiv},
  eprint        = {1303.1742},
  primaryclass  = {astro-ph.CO},
  adsurl        = {https://ui.adsabs.harvard.edu/abs/2013ApJ...767..149B},
}

@article{Bertelli94_theoretical_isochrones,
  author   = {{Bertelli}, G. and {Bressan}, A. and {Chiosi}, C. and {Fagotto}, F. and {Nasi}, E.},
  title    = {{Theoretical isochrones from models with new radiative opacities}},
  journal  = {\aaps},
  year     = 1994,
  month    = aug,
  volume   = {106},
  pages    = {275-302},
  adsurl   = {https://ui.adsabs.harvard.edu/abs/1994A&AS..106..275B},
}

@article{Bezanson2018,
  author        = {{Bezanson}, Rachel and {van der Wel}, Arjen and {Straatman}, Caroline and {Pacifici}, Camilla and {Wu}, Po-Feng and {Bari{\v{s}}i{\'c}}, Ivana and {Bell}, Eric F. and {Conroy}, Charlie and {D'Eugenio}, Francesco and {Franx}, Marijn and {Gallazzi}, Anna and {van Houdt}, Josha and {Maseda}, Michael V. and {Muzzin}, Adam and {van de Sande}, Jesse and {Sobral}, David and {Spilker}, Justin},
  title         = {{1D Kinematics from Stars and Ionized Gas at z {\ensuremath{\sim}} 0.8 from the LEGA-C Spectroscopic Survey of Massive Galaxies}},
  journal       = {\apjl},
  year          = 2018,
  month         = dec,
  volume        = {868},
  number        = {2},
  eid           = {L36},
  pages         = {L36},
  doi           = {10.3847/2041-8213/aaf16b},
  archiveprefix = {arXiv},
  eprint        = {1811.07900},
  primaryclass  = {astro-ph.GA},
  adsurl        = {https://ui.adsabs.harvard.edu/abs/2018ApJ...868L..36B},
}

@article{Bielby2012,
  author        = {{Bielby}, R. and {Hudelot}, P. and {McCracken}, H.~J. and {Ilbert}, O. and {Daddi}, E. and {Le F{\`e}vre}, O. and {Gonzalez-Perez}, V. and {Kneib}, J.-P. and {Marmo}, C. and {Mellier}, Y. and {Salvato}, M. and {Sanders}, D.~B. and {Willott}, C.~J.},
  title         = {{The WIRCam Deep Survey. I. Counts, colours, and mass-functions derived from near-infrared imaging in the CFHTLS deep fields}},
  journal       = {\aap},
  year          = 2012,
  month         = sep,
  volume        = {545},
  eid           = {A23},
  pages         = {A23},
  doi           = {10.1051/0004-6361/201118547},
  archiveprefix = {arXiv},
  eprint        = {1111.6997},
  primaryclass  = {astro-ph.CO},
  adsurl        = {https://ui.adsabs.harvard.edu/abs/2012A&A...545A..23B},
}

@article{Boroson2005,
  author        = {{Boroson}, Todd},
  title         = {{Blueshifted [O III] Emission: Indications of a Dynamic Narrow-Line Region}},
  journal       = {\aj},
  year          = 2005,
  month         = aug,
  volume        = {130},
  number        = {2},
  pages         = {381-386},
  doi           = {10.1086/431722},
  archiveprefix = {arXiv},
  eprint        = {astro-ph/0505127},
  primaryclass  = {astro-ph},
  adsurl        = {https://ui.adsabs.harvard.edu/abs/2005AJ....130..381B},
}

@article{Borthakur2013,
  author        = {{Borthakur}, Sanchayeeta and {Heckman}, Timothy and {Strickland}, David and {Wild}, Vivienne and {Schiminovich}, David},
  title         = {{The Impact of Starbursts on the Circumgalactic Medium}},
  journal       = {\apj},
  year          = 2013,
  month         = may,
  volume        = {768},
  number        = {1},
  eid           = {18},
  pages         = {18},
  doi           = {10.1088/0004-637X/768/1/18},
  archiveprefix = {arXiv},
  eprint        = {1303.1183},
  primaryclass  = {astro-ph.CO},
  adsurl        = {https://ui.adsabs.harvard.edu/abs/2013ApJ...768...18B},
}

@article{bpass2017,
  author        = {{Eldridge}, J.~J. and {Stanway}, E.~R. and {Xiao}, L. and {McClelland}, L.~A.~S. and {Taylor}, G. and {Ng}, M. and {Greis}, S.~M.~L. and {Bray}, J.~C.},
  title         = {{Binary Population and Spectral Synthesis Version 2.1: Construction, Observational Verification, and New Results}},
  journal       = {\pasa},
  year          = 2017,
  month         = nov,
  volume        = {34},
  eid           = {e058},
  pages         = {e058},
  doi           = {10.1017/pasa.2017.51},
  archiveprefix = {arXiv},
  eprint        = {1710.02154},
  primaryclass  = {astro-ph.SR},
  adsurl        = {https://ui.adsabs.harvard.edu/abs/2017PASA...34...58E},
}

@article{bpass2018,
  author        = {{Stanway}, E.~R. and {Eldridge}, J.~J.},
  title         = {{Re-evaluating old stellar populations}},
  journal       = {\mnras},
  year          = 2018,
  month         = sep,
  volume        = {479},
  number        = {1},
  pages         = {75-93},
  doi           = {10.1093/mnras/sty1353},
  archiveprefix = {arXiv},
  eprint        = {1805.08784},
  primaryclass  = {astro-ph.GA},
  adsurl        = {https://ui.adsabs.harvard.edu/abs/2018MNRAS.479...75S},
}

@article{BPT,
  author   = {{Baldwin}, J.~A. and {Phillips}, M.~M. and {Terlevich}, R.},
  title    = {{Classification parameters for the emission-line spectra of extragalactic objects.}},
  journal  = {\pasp},
  year     = 1981,
  month    = feb,
  volume   = {93},
  pages    = {5-19},
  doi      = {10.1086/130766},
  adsurl   = {https://ui.adsabs.harvard.edu/abs/1981PASP...93....5B},
}

@software{Brammer23_grizli,
  author    = {{Brammer}, Gabriel},
  title     = {{grizli}},
  year      = 2023,
  month     = sep,
  eid       = {10.5281/zenodo.8370018},
  doi       = {10.5281/zenodo.8370018},
  version   = {1.9.11},
  publisher = {Zenodo},
  adsurl    = {https://ui.adsabs.harvard.edu/abs/2023zndo...8370018B},
}

@software{Brammer23_msaexp,
  author    = {{Brammer}, Gabriel},
  title     = {{msaexp: NIRSpec analyis tools}},
  year      = 2023,
  month     = sep,
  eid       = {10.5281/zenodo.8319596},
  doi       = {10.5281/zenodo.8319596},
  version   = {0.6.17},
  publisher = {Zenodo},
  adsurl    = {https://ui.adsabs.harvard.edu/abs/2023zndo...8319596B},
}

@article{Brisbin2019,
  author        = {{Brisbin}, Drew and {Aravena}, Manuel and {Daddi}, Emanuele and {Dannerbauer}, Helmut and {Decarli}, Roberto and {Gonz{\'a}lez-L{\'o}pez}, Jorge and {Riechers}, Dominik and {Wagg}, Jeff},
  title         = {{Neutral carbon and highly excited CO in a massive star-forming main sequence galaxy at z = 2.2}},
  journal       = {\aap},
  year          = 2019,
  month         = aug,
  volume        = {628},
  eid           = {A104},
  pages         = {A104},
  doi           = {10.1051/0004-6361/201935148},
  archiveprefix = {arXiv},
  eprint        = {1907.04936},
  primaryclass  = {astro-ph.GA},
  adsurl        = {https://scixplorer.org/abs/2019A&A...628A.104B},
}

@software{Bushouse24_jwst_calibration,
  author    = {{Bushouse}, Howard and {Eisenhamer}, Jonathan and {Dencheva}, Nadia and {Davies}, James and {Greenfield}, Perry and {Morrison}, Jane and {Hodge}, Phil and {Simon}, Bernie and {Grumm}, David and {Droettboom}, Michael and {Slavich}, Edward and {Sosey}, Megan and {Pauly}, Tyler and {Miller}, Todd and {Jedrzejewski}, Robert and {Hack}, Warren and {Davis}, David and {Crawford}, Steven and {Law}, David and {Gordon}, Karl and {Regan}, Michael and {Cara}, Mihai and {MacDonald}, Ken and {Bradley}, Larry and {Shanahan}, Clare and {Jamieson}, William and {Teodoro}, Mairan and {Williams}, Thomas and {Pena-Guerrero}, Maria},
  title     = {{JWST Calibration Pipeline}},
  year      = 2024,
  month     = jul,
  eid       = {10.5281/zenodo.12692459},
  doi       = {10.5281/zenodo.12692459},
  version   = {1.15.1},
  publisher = {Zenodo},
  adsurl    = {https://ui.adsabs.harvard.edu/abs/2024zndo..12692459B},
}

@article{Calzetti2000,
  author        = {{Calzetti}, Daniela and {Armus}, Lee and {Bohlin}, Ralph C. and {Kinney}, Anne L. and {Koornneef}, Jan and {Storchi-Bergmann}, Thaisa},
  title         = {{The Dust Content and Opacity of Actively Star-forming Galaxies}},
  journal       = {\apj},
  year          = 2000,
  month         = apr,
  volume        = {533},
  number        = {2},
  pages         = {682-695},
  doi           = {10.1086/308692},
  archiveprefix = {arXiv},
  eprint        = {astro-ph/9911459},
  primaryclass  = {astro-ph},
  adsurl        = {https://ui.adsabs.harvard.edu/abs/2000ApJ...533..682C},
}

@article{Cappellari17_ppxf,
  author        = {{Cappellari}, Michele},
  title         = {{Improving the full spectrum fitting method: accurate convolution with Gauss-Hermite functions}},
  journal       = {\mnras},
  year          = 2017,
  month         = apr,
  volume        = {466},
  number        = {1},
  pages         = {798-811},
  doi           = {10.1093/mnras/stw3020},
  archiveprefix = {arXiv},
  eprint        = {1607.08538},
  primaryclass  = {astro-ph.GA},
  adsurl        = {https://ui.adsabs.harvard.edu/abs/2017MNRAS.466..798C},
}

@article{Cappellari23_full_spectrum,
  author        = {{Cappellari}, Michele},
  title         = {{Full spectrum fitting with photometry in PPXF: stellar population versus dynamical masses, non-parametric star formation history and metallicity for 3200 LEGA-C galaxies at redshift z {\ensuremath{\approx}} 0.8}},
  journal       = {\mnras},
  year          = 2023,
  month         = dec,
  volume        = {526},
  number        = {3},
  pages         = {3273-3300},
  doi           = {10.1093/mnras/stad2597},
  archiveprefix = {arXiv},
  eprint        = {2208.14974},
  primaryclass  = {astro-ph.GA},
  adsurl        = {https://ui.adsabs.harvard.edu/abs/2023MNRAS.526.3273C},
}

@article{Cardelli89_relationship_between,
  author   = {{Cardelli}, Jason A. and {Clayton}, Geoffrey C. and {Mathis}, John S.},
  title    = {{The Relationship between Infrared, Optical, and Ultraviolet Extinction}},
  journal  = {\apj},
  year     = 1989,
  month    = oct,
  volume   = {345},
  pages    = {245},
  doi      = {10.1086/167900},
  adsurl   = {https://ui.adsabs.harvard.edu/abs/1989ApJ...345..245C},
}

@article{Carnall2018_BAGPIPES,
  author        = {{Carnall}, A.~C. and {McLure}, R.~J. and {Dunlop}, J.~S. and {Dav{\'e}}, R.},
  title         = {{Inferring the star formation histories of massive quiescent galaxies with BAGPIPES: evidence for multiple quenching mechanisms}},
  journal       = {\mnras},
  year          = 2018,
  month         = nov,
  volume        = {480},
  number        = {4},
  pages         = {4379-4401},
  doi           = {10.1093/mnras/sty2169},
  archiveprefix = {arXiv},
  eprint        = {1712.04452},
  primaryclass  = {astro-ph.GA},
  adsurl        = {https://ui.adsabs.harvard.edu/abs/2018MNRAS.480.4379C},
}

@article{Chabrier03_imf,
  author        = {{Chabrier}, Gilles},
  title         = {{Galactic Stellar and Substellar Initial Mass Function}},
  journal       = {\pasp},
  year          = 2003,
  month         = jul,
  volume        = {115},
  number        = {809},
  pages         = {763-795},
  doi           = {10.1086/376392},
  archiveprefix = {arXiv},
  eprint        = {astro-ph/0304382},
  primaryclass  = {astro-ph},
  adsurl        = {https://ui.adsabs.harvard.edu/abs/2003PASP..115..763C},
}

@article{Chen2021_KBSS,
  author        = {{Chen}, Yuguang and {Steidel}, Charles C. and {Erb}, Dawn K. and {Law}, David R. and {Trainor}, Ryan F. and {Reddy}, Naveen A. and {Shapley}, Alice E. and {Pahl}, Anthony J. and {Strom}, Allison L. and {Lamb}, Noah R. and {Li}, Zhihui and {Rudie}, Gwen C.},
  title         = {{The KBSS-KCWI survey: the connection between extended Ly {\ensuremath{\alpha}} haloes and galaxy azimuthal angle at z   2-3}},
  journal       = {\mnras},
  year          = 2021,
  month         = nov,
  volume        = {508},
  number        = {1},
  pages         = {19-43},
  doi           = {10.1093/mnras/stab2383},
  archiveprefix = {arXiv},
  eprint        = {2104.10173},
  primaryclass  = {astro-ph.GA},
  adsurl        = {https://ui.adsabs.harvard.edu/abs/2021MNRAS.508...19C},
}

@article{Chen2026_BX610,
  author        = {{Chen}, Jianhang and {F{\"o}rster Schreiber}, Natascha M. and {Herrera Camus}, Rodrigo and {Lee}, Lilian L. and {Lee}, Minju M. and {Pulsoni}, Claudia and {Liu}, Daizhong and {Arriagada-Neira}, Sebasti{\'a}n and {Barfety}, Capucine and {Davies}, Ric and {Eisenhauer}, Frank and {Espejo Salcedo}, Juan Manuel and {Genzel}, Reinhard and {Jolly}, Jean-Baptiste and {Lutz}, Dieter and {Mazzolari}, Giovanni and {Pastras}, Stavros and {Renzini}, Alvio and {Tacconi}, Linda J. and {Tozzi}, Giulia and {{\"U}bler}, Hannah},
  title         = {{The first detection of dense gas in a massive main-sequence galaxy at cosmic noon}},
  journal       = {\aap},
  year          = 2026,
  month         = sep,
  volume        = {713},
  eid           = {A40},
  pages         = {A40},
  doi           = {10.1051/0004-6361/202661507},
  archiveprefix = {arXiv},
  eprint        = {2606.19282},
  primaryclass  = {astro-ph.GA},
  adsurl        = {https://ui.adsabs.harvard.edu/abs/2026A&A...713A..40C},
}

@article{Cleri2023,
  author        = {{Cleri}, Nikko J. and {Yang}, Guang and {Papovich}, Casey and {Trump}, Jonathan R. and {Backhaus}, Bren E. and {Estrada-Carpenter}, Vicente and {Finkelstein}, Steven L. and {Giavalisco}, Mauro and {Hutchison}, Taylor A. and {Ji}, Zhiyuan and {Jung}, Intae and {Matharu}, Jasleen and {Momcheva}, Ivelina and {Olivier}, Grace M. and {Simons}, Raymond and {Weiner}, Benjamin},
  title         = {{CLEAR: High-ionization [Ne V] {\ensuremath{\lambda}}3426 Emission-line Galaxies at 1.4 < z < 2.3}},
  journal       = {\apj},
  year          = 2023,
  month         = may,
  volume        = {948},
  number        = {2},
  eid           = {112},
  pages         = {112},
  doi           = {10.3847/1538-4357/acc1e6},
  archiveprefix = {arXiv},
  eprint        = {2209.06247},
  primaryclass  = {astro-ph.GA},
  adsurl        = {https://ui.adsabs.harvard.edu/abs/2023ApJ...948..112C},
}

@article{Constantin2023,
  author        = {{Costantin}, Luca and {P{\'e}rez-Gonz{\'a}lez}, Pablo G. and {Vega-Ferrero}, Jes{\'u}s and {Huertas-Company}, Marc and {Bisigello}, Laura and {Buitrago}, Fernando and {Bagley}, Micaela B. and {Cleri}, Nikko J. and {Cooper}, Michael C. and {Finkelstein}, Steven L. and {Holwerda}, Benne W. and {Kartaltepe}, Jeyhan S. and {Koekemoer}, Anton M. and {Nelson}, Dylan and {Papovich}, Casey and {Pillepich}, Annalisa and {Pirzkal}, Nor and {Tacchella}, Sandro and {Yung}, L.~Y. Aaron},
  title         = {{Expectations of the Size Evolution of Massive Galaxies at 3 {\ensuremath{\leq}} z {\ensuremath{\leq}} 6 from the TNG50 Simulation: The CEERS/JWST View}},
  journal       = {\apj},
  year          = 2023,
  month         = apr,
  volume        = {946},
  number        = {2},
  eid           = {71},
  pages         = {71},
  doi           = {10.3847/1538-4357/acb926},
  archiveprefix = {arXiv},
  eprint        = {2208.00007},
  primaryclass  = {astro-ph.GA},
  adsurl        = {https://ui.adsabs.harvard.edu/abs/2023ApJ...946...71C},
}

@article{Cooke2013,
  author        = {{Cooke}, J. and {Omori}, Y. and {Ryan-Weber}, E.~V.},
  title         = {{Nurturing Lyman break galaxies: observed link between environment and spectroscopic features}},
  journal       = {\mnras},
  year          = 2013,
  month         = aug,
  volume        = {433},
  number        = {3},
  pages         = {2122-2141},
  doi           = {10.1093/mnras/stt875},
  archiveprefix = {arXiv},
  eprint        = {1305.0562},
  primaryclass  = {astro-ph.CO},
  adsurl        = {https://ui.adsabs.harvard.edu/abs/2013MNRAS.433.2122C},
}

@article{Courteau1997,
  author        = {{Courteau}, Stephane},
  title         = {{Optical Rotation Curves and Linewidths for Tully-Fisher Applications}},
  journal       = {\aj},
  year          = 1997,
  month         = dec,
  volume        = {114},
  pages         = {2402},
  doi           = {10.1086/118656},
  archiveprefix = {arXiv},
  eprint        = {astro-ph/9709201},
  primaryclass  = {astro-ph},
  adsurl        = {https://ui.adsabs.harvard.edu/abs/1997AJ....114.2402C},
}

@article{Danovich2015,
  author        = {{Danovich}, Mark and {Dekel}, Avishai and {Hahn}, Oliver and {Ceverino}, Daniel and {Primack}, Joel},
  title         = {{Four phases of angular-momentum buildup in high-z galaxies: from cosmic-web streams through an extended ring to disc and bulge}},
  journal       = {\mnras},
  year          = 2015,
  month         = may,
  volume        = {449},
  number        = {2},
  pages         = {2087-2111},
  doi           = {10.1093/mnras/stv270},
  archiveprefix = {arXiv},
  eprint        = {1407.7129},
  primaryclass  = {astro-ph.GA},
  adsurl        = {https://ui.adsabs.harvard.edu/abs/2015MNRAS.449.2087D},
}

@article{Decarli2010,
  author        = {{Decarli}, R. and {Falomo}, R. and {Treves}, A. and {Labita}, M. and {Kotilainen}, J.~K. and {Scarpa}, R.},
  title         = {{The quasar MBH-Mhost relation through cosmic time - II. Evidence for evolution from z = 3 to the present age}},
  journal       = {\mnras},
  year          = 2010,
  month         = mar,
  volume        = {402},
  number        = {4},
  pages         = {2453-2461},
  doi           = {10.1111/j.1365-2966.2009.16049.x},
  archiveprefix = {arXiv},
  eprint        = {0911.2988},
  primaryclass  = {astro-ph.CO},
  adsurl        = {https://ui.adsabs.harvard.edu/abs/2010MNRAS.402.2453D},
}

@article{Dekel1986,
  author   = {{Dekel}, A. and {Silk}, J.},
  title    = {{The Origin of Dwarf Galaxies, Cold Dark Matter, and Biased Galaxy Formation}},
  journal  = {\apj},
  year     = 1986,
  month    = apr,
  volume   = {303},
  pages    = {39},
  doi      = {10.1086/164050},
  adsurl   = {https://ui.adsabs.harvard.edu/abs/1986ApJ...303...39D},
}

@article{Dong2008,
  author        = {{Dong}, Xiaobo and {Wang}, Tinggui and {Wang}, Jianguo and {Yuan}, Weimin and {Zhou}, Hongyan and {Dai}, Haifeng and {Zhang}, Kai},
  title         = {{Broad-line Balmer decrements in blue active galactic nuclei}},
  journal       = {\mnras},
  year          = 2008,
  month         = jan,
  volume        = {383},
  number        = {2},
  pages         = {581-592},
  doi           = {10.1111/j.1365-2966.2007.12560.x},
  archiveprefix = {arXiv},
  eprint        = {0710.1458},
  primaryclass  = {astro-ph},
  adsurl        = {https://ui.adsabs.harvard.edu/abs/2008MNRAS.383..581D},
}

@book{DopitaSutherlandTextbook,
  author  = {{Dopita}, Michael A. and {Sutherland}, Ralph S.},
  title   = {{Astrophysics of the diffuse universe}},
  year    = 2003,
  doi     = {10.1007/978-3-662-05866-4},
  adsurl  = {https://ui.adsabs.harvard.edu/abs/2003adu..book.....D},
}

@article{Dors2015,
  author        = {{Dors}, O.~L. and {Cardaci}, M.~V. and {H{\"a}gele}, G.~F. and {Rodrigues}, I. and {Grebel}, E.~K. and {Pilyugin}, L.~S. and {Freitas-Lemes}, P. and {Krabbe}, A.~C.},
  title         = {{On the central abundances of active galactic nuclei and star-forming galaxies}},
  journal       = {\mnras},
  year          = 2015,
  month         = nov,
  volume        = {453},
  number        = {4},
  pages         = {4102-4111},
  doi           = {10.1093/mnras/stv1916},
  archiveprefix = {arXiv},
  eprint        = {1508.07802},
  primaryclass  = {astro-ph.GA},
  adsurl        = {https://ui.adsabs.harvard.edu/abs/2015MNRAS.453.4102D},
}

@book{Draine2011,
  author  = {{Draine}, Bruce T.},
  title   = {{Physics of the Interstellar and Intergalactic Medium}},
  year    = 2011,
  adsurl  = {https://ui.adsabs.harvard.edu/abs/2011piim.book.....D},
}

@article{Dutton2014,
  author        = {{Dutton}, Aaron A. and {Macci{\`o}}, Andrea V.},
  title         = {{Cold dark matter haloes in the Planck era: evolution of structural parameters for Einasto and NFW profiles}},
  journal       = {\mnras},
  year          = 2014,
  month         = jul,
  volume        = {441},
  number        = {4},
  pages         = {3359-3374},
  doi           = {10.1093/mnras/stu742},
  archiveprefix = {arXiv},
  eprint        = {1402.7073},
  primaryclass  = {astro-ph.CO},
  adsurl        = {https://ui.adsabs.harvard.edu/abs/2014MNRAS.441.3359D},
}

@book{DynamicsAstrophysicsGalaxies,
  title     = {Dynamics and Astrophysics of Galaxies},
  author    = {{Bovy}, J.},
  year      = {2026},
  publisher = {Princeton University Press},
  address   = {Princeton, NJ},
  isbn      = {9780691212876},
}

@article{Eldridge2022,
  author        = {{Eldridge}, Jan J. and {Stanway}, Elizabeth R.},
  title         = {{New Insights into the Evolution of Massive Stars and Their Effects on Our Understanding of Early Galaxies}},
  journal       = {\araa},
  year          = 2022,
  month         = aug,
  volume        = {60},
  pages         = {455-494},
  doi           = {10.1146/annurev-astro-052920-100646},
  archiveprefix = {arXiv},
  eprint        = {2202.01413},
  primaryclass  = {astro-ph.GA},
  adsurl        = {https://ui.adsabs.harvard.edu/abs/2022ARA&A..60..455E},
}

@article{ElmegreenElmegreen2005,
  author        = {{Elmegreen}, Bruce G. and {Elmegreen}, Debra Meloy},
  title         = {{Stellar Populations in 10 Clump-Cluster Galaxies of the Hubble Ultra Deep Field}},
  journal       = {\apj},
  year          = 2005,
  month         = jul,
  volume        = {627},
  number        = {2},
  pages         = {632-646},
  doi           = {10.1086/430514},
  archiveprefix = {arXiv},
  eprint        = {astro-ph/0504032},
  primaryclass  = {astro-ph},
  adsurl        = {https://ui.adsabs.harvard.edu/abs/2005ApJ...627..632E},
}

@article{Erb2006,
  author        = {{Erb}, Dawn K. and {Shapley}, Alice E. and {Pettini}, Max and {Steidel}, Charles C. and {Reddy}, Naveen A. and {Adelberger}, Kurt L.},
  title         = {{The Mass-Metallicity Relation at z>\raisebox{-0.5ex}\textasciitilde2}},
  journal       = {\apj},
  year          = 2006,
  month         = jun,
  volume        = {644},
  number        = {2},
  pages         = {813-828},
  doi           = {10.1086/503623},
  archiveprefix = {arXiv},
  eprint        = {astro-ph/0602473},
  primaryclass  = {astro-ph},
  adsurl        = {https://ui.adsabs.harvard.edu/abs/2006ApJ...644..813E},
}

@article{Erb2011,
  author        = {{Erb}, Dawn K. and {Bogosavljevi{\'c}}, Milan and {Steidel}, Charles C.},
  title         = {{Filamentary Large-scale Structure Traced by Six Ly{\ensuremath{\alpha}} Blobs at z = 2.3}},
  journal       = {\apjl},
  year          = 2011,
  month         = oct,
  volume        = {740},
  number        = {1},
  eid           = {L31},
  pages         = {L31},
  doi           = {10.1088/2041-8205/740/1/L31},
  archiveprefix = {arXiv},
  eprint        = {1109.2167},
  primaryclass  = {astro-ph.CO},
  adsurl        = {https://ui.adsabs.harvard.edu/abs/2011ApJ...740L..31E},
}

@article{Eskridge2000,
  author        = {{Eskridge}, Paul B. and {Frogel}, Jay A. and {Pogge}, Richard W. and {Quillen}, Alice C. and {Davies}, Roger L. and {DePoy}, D.~L. and {Houdashelt}, Mark L. and {Kuchinski}, Leslie E. and {Ram{\'\i}rez}, Solange V. and {Sellgren}, K. and {Terndrup}, Donald M. and {Tiede}, Glenn P.},
  title         = {{The Frequency of Barred Spiral Galaxies in the Near-Infrared}},
  journal       = {\aj},
  year          = 2000,
  month         = feb,
  volume        = {119},
  number        = {2},
  pages         = {536-544},
  doi           = {10.1086/301203},
  archiveprefix = {arXiv},
  eprint        = {astro-ph/9910479},
  primaryclass  = {astro-ph},
  adsurl        = {https://ui.adsabs.harvard.edu/abs/2000AJ....119..536E},
}

@article{EuclidCollaboration2022,
  author        = {{Euclid Collaboration} and {Moneti}, A. and {McCracken}, H.~J. and {Shuntov}, M. and {Kauffmann}, O.~B. and {Capak}, P. and {Davidzon}, I. and {Ilbert}, O. and {Scarlata}, C. and {Toft}, S. and {Weaver}, J. and {Chary}, R. and {Cuby}, J. and {Faisst}, A.~L. and {Masters}, D.~C. and {McPartland}, C. and {Mobasher}, B. and {Sanders}, D.~B. and {Scaramella}, R. and {Stern}, D. and {Szapudi}, I. and {Teplitz}, H. and {Zalesky}, L. and {Amara}, A. and {Auricchio}, N. and {Bodendorf}, C. and {Bonino}, D. and {Branchini}, E. and {Brau-Nogue}, S. and {Brescia}, M. and {Brinchmann}, J. and {Capobianco}, V. and {Carbone}, C. and {Carretero}, J. and {Castander}, F.~J. and {Castellano}, M. and {Cavuoti}, S. and {Cimatti}, A. and {Cledassou}, R. and {Congedo}, G. and {Conselice}, C.~J. and {Conversi}, L. and {Copin}, Y. and {Corcione}, L. and {Costille}, A. and {Cropper}, M. and {Da Silva}, A. and {Degaudenzi}, H. and {Douspis}, M. and {Dubath}, F. and {Duncan}, C.~A.~J. and {Dupac}, X. and {Dusini}, S. and {Farrens}, S. and {Ferriol}, S. and {Fosalba}, P. and {Frailis}, M. and {Franceschi}, E. and {Fumana}, M. and {Garilli}, B. and {Gillis}, B. and {Giocoli}, C. and {Granett}, B.~R. and {Grazian}, A. and {Grupp}, F. and {Haugan}, S.~V.~H. and {Hoekstra}, H. and {Holmes}, W. and {Hormuth}, F. and {Hudelot}, P. and {Jahnke}, K. and {Kermiche}, S. and {Kiessling}, A. and {Kilbinger}, M. and {Kitching}, T. and {Kohley}, R. and {K{\"u}mmel}, M. and {Kunz}, M. and {Kurki-Suonio}, H. and {Ligori}, S. and {Lilje}, P.~B. and {Lloro}, I. and {Maiorano}, E. and {Mansutti}, O. and {Marggraf}, O. and {Markovic}, K. and {Marulli}, F. and {Massey}, R. and {Maurogordato}, S. and {Meneghetti}, M. and {Merlin}, E. and {Meylan}, G. and {Moresco}, M. and {Moscardini}, L. and {Munari}, E. and {Niemi}, S.~M. and {Padilla}, C. and {Paltani}, S. and {Pasian}, F. and {Pedersen}, K. and {Pires}, S. and {Poncet}, M. and {Popa}, L. and {Pozzetti}, L. and {Raison}, F. and {Rebolo}, R. and {Rhodes}, J. and {Rix}, H. and {Roncarelli}, M. and {Rossetti}, E. and {Saglia}, R. and {Schneider}, P. and {Secroun}, A. and {Seidel}, G. and {Serrano}, S. and {Sirignano}, C. and {Sirri}, G. and {Stanco}, L. and {Tallada-Cresp{\'\i}}, P. and {Taylor}, A.~N. and {Tereno}, I. and {Toledo-Moreo}, R. and {Torradeflot}, F. and {Wang}, Y. and {Welikala}, N. and {Weller}, J. and {Zamorani}, G. and {Zoubian}, J. and {Andreon}, S. and {Bardelli}, S. and {Camera}, S. and {Graci{\'a}-Carpio}, J. and {Medinaceli}, E. and {Mei}, S. and {Polenta}, G. and {Romelli}, E. and {Sureau}, F. and {Tenti}, M. and {Vassallo}, T. and {Zacchei}, A. and {Zucca}, E. and {Baccigalupi}, C. and {Balaguera-Antol{\'\i}nez}, A. and {Bernardeau}, F. and {Biviano}, A. and {Bolzonella}, M. and {Bozzo}, E. and {Burigana}, C. and {Cabanac}, R. and {Cappi}, A. and {Carvalho}, C.~S. and {Casas}, S. and {Castignani}, G. and {Colodro-Conde}, C. and {Coupon}, J. and {Courtois}, H.~M. and {Di Ferdinando}, D. and {Farina}, M. and {Finelli}, F. and {Flose-Reimberg}, P. and {Fotopoulou}, S. and {Galeotta}, S. and {Ganga}, K. and {Garcia-Bellido}, J. and {Gaztanaga}, E. and {Gozaliasl}, G. and {Hook}, I. and {Joachimi}, B. and {Kansal}, V. and {Keihanen}, E. and {Kirkpatrick}, C.~C. and {Lindholm}, V. and {Mainetti}, G. and {Maino}, D. and {Maoli}, R. and {Martinelli}, M. and {Martinet}, N. and {Maturi}, M. and {Metcalf}, R.~B. and {Morgante}, G. and {Morisset}, N. and {Nucita}, A. and {Patrizii}, L. and {Potter}, D. and {Renzi}, A. and {Riccio}, G. and {S{\'a}nchez}, A.~G. and {Sapone}, D. and {Schirmer}, M. and {Schultheis}, M. and {Scottez}, V. and {Sefusatti}, E. and {Teyssier}, R. and {Tubio}, O. and {Tutusaus}, I. and {Valiviita}, J. and {Viel}, M. and {Hildebrandt}, H.},
  title         = {{Euclid preparation. XVII. Cosmic Dawn Survey: Spitzer Space Telescope observations of the Euclid deep fields and calibration fields}},
  journal       = {\aap},
  year          = 2022,
  month         = feb,
  volume        = {658},
  eid           = {A126},
  pages         = {A126},
  doi           = {10.1051/0004-6361/202142361},
  archiveprefix = {arXiv},
  eprint        = {2110.13928},
  primaryclass  = {astro-ph.GA},
  adsurl        = {https://ui.adsabs.harvard.edu/abs/2022A&A...658A.126E},
}

@article{Fabricius2012,
  author        = {{Fabricius}, Maximilian H. and {Saglia}, Roberto P. and {Fisher}, David B. and {Drory}, Niv and {Bender}, Ralf and {Hopp}, Ulrich},
  title         = {{Kinematic Signatures of Bulges Correlate with Bulge Morphologies and S{\'e}rsic Index}},
  journal       = {\apj},
  year          = 2012,
  month         = jul,
  volume        = {754},
  number        = {1},
  eid           = {67},
  pages         = {67},
  doi           = {10.1088/0004-637X/754/1/67},
  archiveprefix = {arXiv},
  eprint        = {1204.5188},
  primaryclass  = {astro-ph.CO},
  adsurl        = {https://ui.adsabs.harvard.edu/abs/2012ApJ...754...67F},
}

@article{FalconBarroso11_updated_miles,
  author        = {{Falc{\'o}n-Barroso}, J. and {S{\'a}nchez-Bl{\'a}zquez}, P. and {Vazdekis}, A. and {Ricciardelli}, E. and {Cardiel}, N. and {Cenarro}, A.~J. and {Gorgas}, J. and {Peletier}, R.~F.},
  title         = {{An updated MILES stellar library and stellar population models}},
  journal       = {\aap},
  year          = 2011,
  month         = aug,
  volume        = {532},
  eid           = {A95},
  pages         = {A95},
  doi           = {10.1051/0004-6361/201116842},
  archiveprefix = {arXiv},
  eprint        = {1107.2303},
  primaryclass  = {astro-ph.CO},
  adsurl        = {https://ui.adsabs.harvard.edu/abs/2011A&A...532A..95F},
}

@article{Fanali2015,
  author        = {{Fanali}, R. and {Dotti}, M. and {Fiacconi}, D. and {Haardt}, F.},
  title         = {{Bar formation as driver of gas inflows in isolated disc galaxies}},
  journal       = {\mnras},
  year          = 2015,
  month         = dec,
  volume        = {454},
  number        = {4},
  pages         = {3641-3652},
  doi           = {10.1093/mnras/stv2247},
  archiveprefix = {arXiv},
  eprint        = {1509.08474},
  primaryclass  = {astro-ph.GA},
  adsurl        = {https://ui.adsabs.harvard.edu/abs/2015MNRAS.454.3641F},
}

@article{Faucher-Giguere2016,
  author        = {{Faucher-Gigu{\`e}re}, Claude-Andr{\'e} and {Feldmann}, Robert and {Quataert}, Eliot and {Kere{\v{s}}}, Du{\v{s}}an and {Hopkins}, Philip F. and {Murray}, Norman},
  title         = {{A stellar feedback origin for neutral hydrogen in high-redshift quasar-mass haloes}},
  journal       = {\mnras},
  year          = 2016,
  month         = sep,
  volume        = {461},
  number        = {1},
  pages         = {L32-L36},
  doi           = {10.1093/mnrasl/slw091},
  archiveprefix = {arXiv},
  eprint        = {1601.07188},
  primaryclass  = {astro-ph.GA},
  adsurl        = {https://ui.adsabs.harvard.edu/abs/2016MNRAS.461L..32F},
}

@article{ForsterSchreiber2009,
  author        = {{F{\"o}rster Schreiber}, N.~M. and {Genzel}, R. and {Bouch{\'e}}, N. and {Cresci}, G. and {Davies}, R. and {Buschkamp}, P. and {Shapiro}, K. and {Tacconi}, L.~J. and {Hicks}, E.~K.~S. and {Genel}, S. and {Shapley}, A.~E. and {Erb}, D.~K. and {Steidel}, C.~C. and {Lutz}, D. and {Eisenhauer}, F. and {Gillessen}, S. and {Sternberg}, A. and {Renzini}, A. and {Cimatti}, A. and {Daddi}, E. and {Kurk}, J. and {Lilly}, S. and {Kong}, X. and {Lehnert}, M.~D. and {Nesvadba}, N. and {Verma}, A. and {McCracken}, H. and {Arimoto}, N. and {Mignoli}, M. and {Onodera}, M.},
  title         = {{The SINS Survey: SINFONI Integral Field Spectroscopy of z \raisebox{-0.5ex}\textasciitilde 2 Star-forming Galaxies}},
  journal       = {\apj},
  year          = 2009,
  month         = dec,
  volume        = {706},
  number        = {2},
  pages         = {1364-1428},
  doi           = {10.1088/0004-637X/706/2/1364},
  archiveprefix = {arXiv},
  eprint        = {0903.1872},
  primaryclass  = {astro-ph.CO},
  adsurl        = {https://ui.adsabs.harvard.edu/abs/2009ApJ...706.1364F},
}

@article{ForsterSchreiber2011,
  author        = {{F{\"o}rster Schreiber}, N.~M. and {Shapley}, A.~E. and {Erb}, D.~K. and {Genzel}, R. and {Steidel}, C.~C. and {Bouch{\'e}}, N. and {Cresci}, G. and {Davies}, R.},
  title         = {{Constraints on the Assembly and Dynamics of Galaxies. I. Detailed Rest-frame Optical Morphologies on Kiloparsec Scale of z \raisebox{-0.5ex}\textasciitilde 2 Star-forming Galaxies}},
  journal       = {\apj},
  year          = 2011,
  month         = apr,
  volume        = {731},
  number        = {1},
  eid           = {65},
  pages         = {65},
  doi           = {10.1088/0004-637X/731/1/65},
  archiveprefix = {arXiv},
  eprint        = {1011.1507},
  primaryclass  = {astro-ph.CO},
  adsurl        = {https://scixplorer.org/abs/2011ApJ...731...65F},
}

@article{ForsterSchreiber2018,
  author        = {{F{\"o}rster Schreiber}, N.~M. and {Renzini}, A. and {Mancini}, C. and {Genzel}, R. and {Bouch{\'e}}, N. and {Cresci}, G. and {Hicks}, E.~K.~S. and {Lilly}, S.~J. and {Peng}, Y. and {Burkert}, A. and {Carollo}, C.~M. and {Cimatti}, A. and {Daddi}, E. and {Davies}, R.~I. and {Genel}, S. and {Kurk}, J.~D. and {Lang}, P. and {Lutz}, D. and {Mainieri}, V. and {McCracken}, H.~J. and {Mignoli}, M. and {Naab}, T. and {Oesch}, P. and {Pozzetti}, L. and {Scodeggio}, M. and {Shapiro Griffin}, K. and {Shapley}, A.~E. and {Sternberg}, A. and {Tacchella}, S. and {Tacconi}, L.~J. and {Wuyts}, S. and {Zamorani}, G.},
  title         = {{The SINS/zC-SINF Survey of z {\ensuremath{\sim}} 2 Galaxy Kinematics: SINFONI Adaptive Optics-assisted Data and Kiloparsec-scale Emission-line Properties}},
  journal       = {\apjs},
  year          = 2018,
  month         = oct,
  volume        = {238},
  number        = {2},
  eid           = {21},
  pages         = {21},
  doi           = {10.3847/1538-4365/aadd49},
  archiveprefix = {arXiv},
  eprint        = {1802.07276},
  primaryclass  = {astro-ph.GA},
  adsurl        = {https://ui.adsabs.harvard.edu/abs/2018ApJS..238...21F},
}

@article{Fu2016,
  author        = {{Fu}, Hai and {Hennawi}, J.~F. and {Prochaska}, J.~X. and {Mutel}, R. and {Casey}, C. and {Cooray}, A. and {Kere{\v{s}}}, D. and {Zhang}, Z.-Y. and {Clements}, D. and {Isbell}, J. and {Lang}, C. and {McGinnis}, D. and {Micha{\l}owski}, M.~J. and {Mooley}, K. and {Perley}, D. and {Stockton}, A. and {Thompson}, D.},
  title         = {{The Circumgalactic Medium of Submillimeter Galaxies. I. First Results from a Radio-identified Sample}},
  journal       = {\apj},
  year          = 2016,
  month         = nov,
  volume        = {832},
  number        = {1},
  eid           = {52},
  pages         = {52},
  doi           = {10.3847/0004-637X/832/1/52},
  archiveprefix = {arXiv},
  eprint        = {1607.00016},
  primaryclass  = {astro-ph.GA},
  adsurl        = {https://ui.adsabs.harvard.edu/abs/2016ApJ...832...52F},
}

@article{Genzel2008,
  author        = {{Genzel}, R. and {Burkert}, A. and {Bouch{\'e}}, N. and {Cresci}, G. and {F{\"o}rster Schreiber}, N.~M. and {Shapley}, A. and {Shapiro}, K. and {Tacconi}, L.~J. and {Buschkamp}, P. and {Cimatti}, A. and {Daddi}, E. and {Davies}, R. and {Eisenhauer}, F. and {Erb}, D.~K. and {Genel}, S. and {Gerhard}, O. and {Hicks}, E. and {Lutz}, D. and {Naab}, T. and {Ott}, T. and {Rabien}, S. and {Renzini}, A. and {Steidel}, C.~C. and {Sternberg}, A. and {Lilly}, S.~J.},
  title         = {{From Rings to Bulges: Evidence for Rapid Secular Galaxy Evolution at z \raisebox{-0.5ex}\textasciitilde 2 from Integral Field Spectroscopy in the SINS Survey}},
  journal       = {\apj},
  year          = 2008,
  month         = nov,
  volume        = {687},
  number        = {1},
  pages         = {59-77},
  doi           = {10.1086/591840},
  archiveprefix = {arXiv},
  eprint        = {0807.1184},
  primaryclass  = {astro-ph},
  adsurl        = {https://ui.adsabs.harvard.edu/abs/2008ApJ...687...59G},
}

@article{Genzel2023,
  author        = {{Genzel}, R. and {Jolly}, J.-B. and {Liu}, D. and {Price}, S.~H. and {Lee}, L.~L. and {F{\"o}rster Schreiber}, N.~M. and {Tacconi}, L.~J. and {Herrera-Camus}, R. and {Barfety}, C. and {Burkert}, A. and {Cao}, Y. and {Davies}, R.~I. and {Dekel}, A. and {Lee}, M.~M. and {Lutz}, D. and {Naab}, T. and {Neri}, R. and {Nestor Shachar}, A. and {Pastras}, S. and {Pulsoni}, C. and {Renzini}, A. and {Schuster}, K. and {Shimizu}, T.~T. and {Stanley}, F. and {Sternberg}, A. and {{\"U}bler}, H.},
  title         = {{Evidence for Large-scale, Rapid Gas Inflows in z 2 Star-forming Disks}},
  journal       = {\apj},
  year          = 2023,
  month         = nov,
  volume        = {957},
  number        = {1},
  eid           = {48},
  pages         = {48},
  doi           = {10.3847/1538-4357/acef1a},
  archiveprefix = {arXiv},
  eprint        = {2305.02959},
  primaryclass  = {astro-ph.GA},
  adsurl        = {https://ui.adsabs.harvard.edu/abs/2023ApJ...957...48G},
}

@article{Goldreich1965,
  author  = {{Goldreich}, P. and {Lynden-Bell}, D.},
  title   = {{I. Gravitational stability of uniformly rotating disks}},
  journal = {\mnras},
  year    = 1965,
  month   = jan,
  volume  = {130},
  pages   = {97},
  doi     = {10.1093/mnras/130.2.97},
  adsurl  = {https://ui.adsabs.harvard.edu/abs/1965MNRAS.130...97G},
}

@article{Greene2005,
  author        = {{Greene}, Jenny E. and {Ho}, Luis C.},
  title         = {{Estimating Black Hole Masses in Active Galaxies Using the H{\ensuremath{\alpha}} Emission Line}},
  journal       = {\apj},
  year          = 2005,
  month         = sep,
  volume        = {630},
  number        = {1},
  pages         = {122-129},
  doi           = {10.1086/431897},
  archiveprefix = {arXiv},
  eprint        = {astro-ph/0508335},
  primaryclass  = {astro-ph},
  adsurl        = {https://ui.adsabs.harvard.edu/abs/2005ApJ...630..122G},
}

@article{Greene2020,
  author        = {{Greene}, Jenny E. and {Strader}, Jay and {Ho}, Luis C.},
  title         = {{Intermediate-Mass Black Holes}},
  journal       = {\araa},
  year          = 2020,
  month         = aug,
  volume        = {58},
  pages         = {257-312},
  doi           = {10.1146/annurev-astro-032620-021835},
  archiveprefix = {arXiv},
  eprint        = {1911.09678},
  primaryclass  = {astro-ph.GA},
  adsurl        = {https://ui.adsabs.harvard.edu/abs/2020ARA&A..58..257G},
}

@article{Guo2015,
  author        = {{Guo}, Yicheng and {Ferguson}, Henry C. and {Bell}, Eric F. and {Koo}, David C. and {Conselice}, Christopher J. and {Giavalisco}, Mauro and {Kassin}, Susan and {Lu}, Yu and {Lucas}, Ray and {Mandelker}, Nir and {McIntosh}, Daniel H. and {Primack}, Joel R. and {Ravindranath}, Swara and {Barro}, Guillermo and {Ceverino}, Daniel and {Dekel}, Avishai and {Faber}, Sandra M. and {Fang}, Jerome J. and {Koekemoer}, Anton M. and {Noeske}, Kai and {Rafelski}, Marc and {Straughn}, Amber},
  title         = {{Clumpy Galaxies in CANDELS. I. The Definition of UV Clumps and the Fraction of Clumpy Galaxies at 0.5 < z < 3}},
  journal       = {\apj},
  year          = 2015,
  month         = feb,
  volume        = {800},
  number        = {1},
  eid           = {39},
  pages         = {39},
  doi           = {10.1088/0004-637X/800/1/39},
  archiveprefix = {arXiv},
  eprint        = {1410.7398},
  primaryclass  = {astro-ph.GA},
  adsurl        = {https://ui.adsabs.harvard.edu/abs/2015ApJ...800...39G},
}

@article{Guo2023,
  author        = {{Guo}, Yuchen and {Jogee}, Shardha and {Finkelstein}, Steven L. and {Chen}, Zilei and {Wise}, Eden and {Bagley}, Micaela B. and {Barro}, Guillermo and {Wuyts}, Stijn and {Kocevski}, Dale D. and {Kartaltepe}, Jeyhan S. and {McGrath}, Elizabeth J. and {Ferguson}, Henry C. and {Mobasher}, Bahram and {Giavalisco}, Mauro and {Lucas}, Ray A. and {Zavala}, Jorge A. and {Lotz}, Jennifer M. and {Grogin}, Norman A. and {Huertas-Company}, Marc and {Vega-Ferrero}, Jes{\'u}s and {Hathi}, Nimish P. and {Arrabal Haro}, Pablo and {Dickinson}, Mark and {Koekemoer}, Anton M. and {Papovich}, Casey and {Pirzkal}, Nor and {Yung}, L.~Y. Aaron and {Backhaus}, Bren E. and {Bell}, Eric F. and {Calabr{\`o}}, Antonello and {Cleri}, Nikko J. and {Coogan}, Rosemary T. and {Cooper}, M.~C. and {Costantin}, Luca and {Croton}, Darren and {Davis}, Kelcey and {Dekel}, Avishai and {Franco}, Maximilien and {Gardner}, Jonathan P. and {Holwerda}, Benne W. and {Hutchison}, Taylor A. and {Pandya}, Viraj and {P{\'e}rez-Gonz{\'a}lez}, Pablo G. and {Ravindranath}, Swara and {Rose}, Caitlin and {Trump}, Jonathan R. and {de la Vega}, Alexander and {Wang}, Weichen},
  title         = {{First Look at z > 1 Bars in the Rest-frame Near-infrared with JWST Early CEERS Imaging}},
  journal       = {\apjl},
  year          = 2023,
  month         = mar,
  volume        = {945},
  number        = {1},
  eid           = {L10},
  pages         = {L10},
  doi           = {10.3847/2041-8213/acacfb},
  archiveprefix = {arXiv},
  eprint        = {2210.08658},
  primaryclass  = {astro-ph.GA},
  adsurl        = {https://ui.adsabs.harvard.edu/abs/2023ApJ...945L..10G},
}

@article{Gwyn2012,
  author        = {{Gwyn}, Stephen D.~J.},
  title         = {{The Canada-France-Hawaii Telescope Legacy Survey: Stacked Images and Catalogs}},
  journal       = {\aj},
  year          = 2012,
  month         = feb,
  volume        = {143},
  number        = {2},
  eid           = {38},
  pages         = {38},
  doi           = {10.1088/0004-6256/143/2/38},
  archiveprefix = {arXiv},
  eprint        = {1101.1084},
  primaryclass  = {astro-ph.CO},
  adsurl        = {https://ui.adsabs.harvard.edu/abs/2012AJ....143...38G},
}

@article{Heckman2017,
  author        = {{Heckman}, Timothy and {Borthakur}, Sanchayeeta and {Wild}, Vivienne and {Schiminovich}, David and {Bordoloi}, Rongmon},
  title         = {{COS-burst: Observations of the Impact of Starburst-driven Winds on the Properties of the Circum-galactic Medium}},
  journal       = {\apj},
  year          = 2017,
  month         = sep,
  volume        = {846},
  number        = {2},
  eid           = {151},
  pages         = {151},
  doi           = {10.3847/1538-4357/aa80dc},
  archiveprefix = {arXiv},
  eprint        = {1707.05933},
  primaryclass  = {astro-ph.GA},
  adsurl        = {https://ui.adsabs.harvard.edu/abs/2017ApJ...846..151H},
}

@article{Hopkins2012,
  author        = {{Hopkins}, Philip F. and {Quataert}, Eliot and {Murray}, Norman},
  title         = {{Stellar feedback in galaxies and the origin of galaxy-scale winds}},
  journal       = {\mnras},
  year          = 2012,
  month         = apr,
  volume        = {421},
  number        = {4},
  pages         = {3522-3537},
  doi           = {10.1111/j.1365-2966.2012.20593.x},
  archiveprefix = {arXiv},
  eprint        = {1110.4638},
  primaryclass  = {astro-ph.CO},
  adsurl        = {https://ui.adsabs.harvard.edu/abs/2012MNRAS.421.3522H},
}

@article{Horne1986,
  author   = {{Horne}, K.},
  title    = {{An optimal extraction algorithm for CCD spectroscopy.}},
  journal  = {\pasp},
  year     = 1986,
  month    = jun,
  volume   = {98},
  pages    = {609-617},
  doi      = {10.1086/131801},
  adsurl   = {https://ui.adsabs.harvard.edu/abs/1986PASP...98..609H},
}

@article{Huang2023,
  author        = {{Huang}, Shuo and {Kawabe}, Ryohei and {Kohno}, Kotaro and {Saito}, Toshiki and {Mizukoshi}, Shoichiro and {Iono}, Daisuke and {Michiyama}, Tomonari and {Tamura}, Yoichi and {Hayward}, Christopher C. and {Umehata}, Hideki},
  title         = {{J0107a: A Barred Spiral Dusty Star-forming Galaxy at z = 2.467}},
  journal       = {\apjl},
  year          = 2023,
  month         = dec,
  volume        = {958},
  number        = {2},
  eid           = {L26},
  pages         = {L26},
  doi           = {10.3847/2041-8213/acff63},
  archiveprefix = {arXiv},
  eprint        = {2310.01782},
  primaryclass  = {astro-ph.GA},
  adsurl        = {https://ui.adsabs.harvard.edu/abs/2023ApJ...958L..26H},
}

@article{Huang2025,
  author        = {{Huang}, Shuo and {Kawabe}, Ryohei and {Umehata}, Hideki and {Kohno}, Kotaro and {Tamura}, Yoichi and {Saito}, Toshiki},
  title         = {{Large gas inflow driven by a matured galactic bar in the early Universe}},
  journal       = {\nat},
  year          = 2025,
  month         = may,
  volume        = {641},
  number        = {8064},
  pages         = {861-865},
  doi           = {10.1038/s41586-025-08914-2},
  archiveprefix = {arXiv},
  eprint        = {2511.16078},
  primaryclass  = {astro-ph.GA},
  adsurl        = {https://ui.adsabs.harvard.edu/abs/2025Natur.641..861H},
}

@article{Ivanov2026,
  author   = {{Ivanov}, Daniel and {Giavalisco}, Mauro and {Cheng}, Yingjie and {Guo}, Yuchen and {Costantin}, Luca and {D'Onghia}, Elena and {Weaver}, John R. and {Jogee}, Shardha and {Whitaker}, Katherine E.},
  title    = {{Discovery of a Barred-spiral Galaxy at z$_{spec}$ = 3.16. I. Bar Identification and Properties}},
  journal  = {\apj},
  year     = 2026,
  month    = aug,
  volume   = {1007},
  number   = {1},
  eid      = {24},
  pages    = {24},
  doi      = {10.3847/1538-4357/ae8023},
  adsurl   = {https://ui.adsabs.harvard.edu/abs/2026ApJ..1007...24I},
}

@article{Jacoby1992,
  author   = {{Jacoby}, George H. and {Branch}, David and {Ciardullo}, Robin and {Davies}, Roger L. and {Harris}, William E. and {Pierce}, Michael J. and {Pritchet}, Christopher J. and {Tonry}, John L. and {Welch}, Douglas L.},
  title    = {{A Critical Review of Selected Techniques for Measuring Extragalactic Distances}},
  journal  = {\pasp},
  year     = 1992,
  month    = aug,
  volume   = {104},
  pages    = {599},
  doi      = {10.1086/133035},
  adsurl   = {https://ui.adsabs.harvard.edu/abs/1992PASP..104..599J},
}

@article{Jedrzejewski1987,
  author   = {{Jedrzejewski}, Robert I.},
  title    = {{CCD surface photometry of elliptical galaxies - I. Observations, reduction and results.}},
  journal  = {\mnras},
  year     = 1987,
  month    = jun,
  volume   = {226},
  pages    = {747-768},
  doi      = {10.1093/mnras/226.4.747},
  adsurl   = {https://ui.adsabs.harvard.edu/abs/1987MNRAS.226..747J},
}

@article{Jiang2025,
  author        = {{Jiang}, Fangzhou and {Liang}, Jinning and {Jin}, Bingcheng and {Gao}, Zeyu and {Wang}, Weichen and {Cantalupo}, Sebastiano and {Shen}, Xuejian and {Ho}, Luis C. and {Peng}, Yingjie and {Wang}, Jing},
  title         = {{Formation and Environmental Context of Giant Bulgeless Disk Galaxies in the Early Universe: Insights from Cosmological Simulations}},
  journal       = {arXiv e-prints},
  year          = 2025,
  month         = apr,
  eid           = {arXiv:2504.01070},
  doi           = {10.48550/arXiv.2504.01070},
  archiveprefix = {arXiv},
  eprint        = {2504.01070},
  primaryclass  = {astro-ph.GA},
  adsurl        = {https://ui.adsabs.harvard.edu/abs/2025arXiv250401070J},
}

@article{Julian1966,
  author  = {{Julian}, William H. and {Toomre}, Alar},
  title   = {{Non-Axisymmetric Responses of Differentially Rotating Disks of Stars}},
  journal = {\apj},
  year    = 1966,
  month   = dec,
  volume  = {146},
  pages   = {810},
  doi     = {10.1086/148957},
  adsurl  = {https://ui.adsabs.harvard.edu/abs/1966ApJ...146..810J},
}

@article{Kartaltepe2023,
  author        = {{Kartaltepe}, Jeyhan S. and {Rose}, Caitlin and {Vanderhoof}, Brittany N. and {McGrath}, Elizabeth J. and {Costantin}, Luca and {Cox}, Isabella G. and {Yung}, L.~Y. Aaron and {Kocevski}, Dale D. and {Wuyts}, Stijn and {Ferguson}, Henry C. and {Bagley}, Micaela B. and {Finkelstein}, Steven L. and {Amor{\'\i}n}, Ricardo O. and {Andrews}, Brett H. and {Arrabal Haro}, Pablo and {Backhaus}, Bren E. and {Behroozi}, Peter and {Bisigello}, Laura and {Calabr{\`o}}, Antonello and {Casey}, Caitlin M. and {Coogan}, Rosemary T. and {Cooper}, M.~C. and {Croton}, Darren and {de la Vega}, Alexander and {Dickinson}, Mark and {Fontana}, Adriano and {Franco}, Maximilien and {Grazian}, Andrea and {Grogin}, Norman A. and {Hathi}, Nimish P. and {Holwerda}, Benne W. and {Huertas-Company}, Marc and {Iyer}, Kartheik G. and {Jogee}, Shardha and {Jung}, Intae and {Kewley}, Lisa J. and {Kirkpatrick}, Allison and {Koekemoer}, Anton M. and {Liu}, James and {Lotz}, Jennifer M. and {Lucas}, Ray A. and {Newman}, Jeffrey A. and {Pacifici}, Camilla and {Pandya}, Viraj and {Papovich}, Casey and {Pentericci}, Laura and {P{\'e}rez-Gonz{\'a}lez}, Pablo G. and {Petersen}, Jayse and {Pirzkal}, Nor and {Rafelski}, Marc and {Ravindranath}, Swara and {Simons}, Raymond C. and {Snyder}, Gregory F. and {Somerville}, Rachel S. and {Stanway}, Elizabeth R. and {Straughn}, Amber N. and {Tacchella}, Sandro and {Trump}, Jonathan R. and {Vega-Ferrero}, Jes{\'u}s and {Wilkins}, Stephen M. and {Yang}, Guang and {Zavala}, Jorge A.},
  title         = {{CEERS Key Paper. III. The Diversity of Galaxy Structure and Morphology at z = 3-9 with JWST}},
  journal       = {\apjl},
  year          = 2023,
  month         = mar,
  volume        = {946},
  number        = {1},
  eid           = {L15},
  pages         = {L15},
  doi           = {10.3847/2041-8213/acad01},
  archiveprefix = {arXiv},
  eprint        = {2210.14713},
  primaryclass  = {astro-ph.GA},
  adsurl        = {https://ui.adsabs.harvard.edu/abs/2023ApJ...946L..15K},
}

@article{Keres2005,
  author        = {{Kere{\v{s}}}, Du{\v{s}}an and {Katz}, Neal and {Weinberg}, David H. and {Dav{\'e}}, Romeel},
  title         = {{How do galaxies get their gas?}},
  journal       = {\mnras},
  year          = 2005,
  month         = oct,
  volume        = {363},
  number        = {1},
  pages         = {2-28},
  doi           = {10.1111/j.1365-2966.2005.09451.x},
  archiveprefix = {arXiv},
  eprint        = {astro-ph/0407095},
  primaryclass  = {astro-ph},
  adsurl        = {https://ui.adsabs.harvard.edu/abs/2005MNRAS.363....2K},
}

@article{Kewley2013_bpt,
  author        = {{Kewley}, Lisa J. and {Maier}, Christian and {Yabe}, Kiyoto and {Ohta}, Kouji and {Akiyama}, Masayuki and {Dopita}, Michael A. and {Yuan}, Tiantian},
  title         = {{The Cosmic BPT Diagram: Confronting Theory with Observations}},
  journal       = {\apjl},
  year          = 2013,
  month         = sep,
  volume        = {774},
  number        = {1},
  eid           = {L10},
  pages         = {L10},
  doi           = {10.1088/2041-8205/774/1/L10},
  archiveprefix = {arXiv},
  eprint        = {1307.0514},
  primaryclass  = {astro-ph.CO},
  adsurl        = {https://ui.adsabs.harvard.edu/abs/2013ApJ...774L..10K},
}

@article{Kewley2013_bpt_theory,
  author        = {{Kewley}, Lisa J. and {Dopita}, Michael A. and {Leitherer}, Claus and {Dav{\'e}}, Romeel and {Yuan}, Tiantian and {Allen}, Mark and {Groves}, Brent and {Sutherland}, Ralph},
  title         = {{Theoretical Evolution of Optical Strong Lines across Cosmic Time}},
  journal       = {\apj},
  year          = 2013,
  month         = sep,
  volume        = {774},
  number        = {2},
  eid           = {100},
  pages         = {100},
  doi           = {10.1088/0004-637X/774/2/100},
  archiveprefix = {arXiv},
  eprint        = {1307.0508},
  primaryclass  = {astro-ph.CO},
  adsurl        = {https://ui.adsabs.harvard.edu/abs/2013ApJ...774..100K},
}

@article{Kretschmer2020,
  author        = {{Kretschmer}, Michael and {Agertz}, Oscar and {Teyssier}, Romain},
  title         = {{Rapid filamentary accretion as the origin of extended thin discs}},
  journal       = {\mnras},
  year          = 2020,
  month         = oct,
  volume        = {497},
  number        = {4},
  pages         = {4346-4356},
  doi           = {10.1093/mnras/staa2243},
  archiveprefix = {arXiv},
  eprint        = {2003.03368},
  primaryclass  = {astro-ph.GA},
  adsurl        = {https://ui.adsabs.harvard.edu/abs/2020MNRAS.497.4346K},
}

@article{Kretschmer2022,
  author        = {{Kretschmer}, Michael and {Dekel}, Avishai and {Teyssier}, Romain},
  title         = {{On the origin of surprisingly cold gas discs in galaxies at high redshift}},
  journal       = {\mnras},
  year          = 2022,
  month         = mar,
  volume        = {510},
  number        = {3},
  pages         = {3266-3275},
  doi           = {10.1093/mnras/stab3648},
  archiveprefix = {arXiv},
  eprint        = {2103.06882},
  primaryclass  = {astro-ph.GA},
  adsurl        = {https://ui.adsabs.harvard.edu/abs/2022MNRAS.510.3266K},
}

@article{Kroupa2001,
  author        = {{Kroupa}, Pavel},
  title         = {{On the variation of the initial mass function}},
  journal       = {\mnras},
  year          = 2001,
  month         = apr,
  volume        = {322},
  number        = {2},
  pages         = {231-246},
  doi           = {10.1046/j.1365-8711.2001.04022.x},
  archiveprefix = {arXiv},
  eprint        = {astro-ph/0009005},
  primaryclass  = {astro-ph},
  adsurl        = {https://ui.adsabs.harvard.edu/abs/2001MNRAS.322..231K},
}

@article{Kuhn2024,
  author        = {{Kuhn}, Vicki and {Guo}, Yicheng and {Martin}, Alec and {Bayless}, Julianna and {Gates}, Ellie and {Puleo}, AJ},
  title         = {{JWST Reveals a Surprisingly High Fraction of Galaxies Being Spiral-like at 0.5 {\ensuremath{\leq}} z {\ensuremath{\leq}} 4}},
  journal       = {\apjl},
  year          = 2024,
  month         = jun,
  volume        = {968},
  number        = {2},
  eid           = {L15},
  pages         = {L15},
  doi           = {10.3847/2041-8213/ad43eb},
  archiveprefix = {arXiv},
  eprint        = {2312.12389},
  primaryclass  = {astro-ph.GA},
  adsurl        = {https://ui.adsabs.harvard.edu/abs/2024ApJ...968L..15K},
}

@article{Law2012_spiral,
  author        = {{Law}, David R. and {Shapley}, Alice E. and {Steidel}, Charles C. and {Reddy}, Naveen A. and {Christensen}, Charlotte R. and {Erb}, Dawn K.},
  title         = {{High velocity dispersion in a rare grand-design spiral galaxy at redshift z = 2.18}},
  journal       = {\nat},
  year          = 2012,
  month         = jul,
  volume        = {487},
  number        = {7407},
  pages         = {338-340},
  doi           = {10.1038/nature11256},
  archiveprefix = {arXiv},
  eprint        = {1207.4196},
  primaryclass  = {astro-ph.CO},
  adsurl        = {https://ui.adsabs.harvard.edu/abs/2012Natur.487..338L},
}

@article{LeConte2026,
  author        = {{Le Conte}, Zoe A. and {Gadotti}, Dimitri A. and {Ferreira}, Leonardo and {Conselice}, Christopher J. and {de S{\'a}-Freitas}, Camila and {Kim}, Taehyun and {Neumann}, Justus and {Fragkoudi}, Francesca and {Athanassoula}, E. and {Adams}, Nathan J.},
  title         = {{The evolution of the bar fraction and bar lengths in the last 12 billion years}},
  journal       = {\mnras},
  year          = 2026,
  month         = jan,
  volume        = {545},
  number        = {1},
  eid           = {staf2010},
  pages         = {staf2010},
  doi           = {10.1093/mnras/staf2010},
  archiveprefix = {arXiv},
  eprint        = {2510.07407},
  primaryclass  = {astro-ph.GA},
  adsurl        = {https://ui.adsabs.harvard.edu/abs/2026MNRAS.545f2010L},
}

@article{Lee2024,
  author        = {{Lee}, Minju M. and {Steidel}, Charles C. and {Brammer}, Gabriel and {F{\"o}rster-Schreiber}, Natascha and {Renzini}, Alvio and {Liu}, Daizhong and {Herrera-Camus}, Rodrigo and {Naab}, Thorsten and {Price}, Sedona H. and {{\"U}bler}, Hannah and {Arriagada-Neira}, Sebasti{\'a}n and {Magdis}, Georgios},
  title         = {{High dust content of a quiescent galaxy at z   2 revealed by deep ALMA observation}},
  journal       = {\mnras},
  year          = 2024,
  month         = feb,
  volume        = {527},
  number        = {4},
  pages         = {9529-9547},
  doi           = {10.1093/mnras/stad3718},
  archiveprefix = {arXiv},
  eprint        = {2311.00023},
  primaryclass  = {astro-ph.GA},
  adsurl        = {https://ui.adsabs.harvard.edu/abs/2024MNRAS.527.9529L},
}

@article{Lilly1995_intro,
  author        = {{Lilly}, S.~J. and {Le Fevre}, O. and {Crampton}, David and {Hammer}, F. and {Tresse}, L.},
  title         = {{The Canada-France Redshift Survey. I. Introduction to the Survey, Photometric Catalogs, and Surface Brightness Selection Effects}},
  journal       = {\apj},
  year          = 1995,
  month         = dec,
  volume        = {455},
  pages         = {50},
  doi           = {10.1086/176555},
  archiveprefix = {arXiv},
  eprint        = {astro-ph/9507010},
  primaryclass  = {astro-ph},
  adsurl        = {https://ui.adsabs.harvard.edu/abs/1995ApJ...455...50L},
}

@article{Lilly1995_lum_func,
  author        = {{Lilly}, S.~J. and {Tresse}, L. and {Hammer}, F. and {Crampton}, David and {Le Fevre}, O.},
  title         = {{The Canada-France Redshift Survey. VI. Evolution of the Galaxy Luminosity Function to Z approximately 1}},
  journal       = {\apj},
  year          = 1995,
  month         = dec,
  volume        = {455},
  pages         = {108},
  doi           = {10.1086/176560},
  archiveprefix = {arXiv},
  eprint        = {astro-ph/9507079},
  primaryclass  = {astro-ph},
  adsurl        = {https://ui.adsabs.harvard.edu/abs/1995ApJ...455..108L},
}

@article{Liou2026,
  author        = {{Liou}, Tiffany and {Xu}, Xinfeng and {Strom}, Allison L. and {Korhonen Cuestas}, Nathalie A. and {Faucher-Gigu{\`e}re}, Claude-Andr{\'e} and {Miller}, Tim B. and {Rudie}, Gwen and {Trainor}, Ryan F. and {Reddy}, Naveen A. and {Steidel}, Charles C. and {Chen}, Yuguang},
  title         = {{Scaling Relations of Galactic Outflows Across Cosmic Time: New Insights from Cosmic Noon}},
  journal       = {arXiv e-prints},
  year          = 2026,
  month         = aug,
  eid           = {arXiv:2608.10306},
  pages         = {arXiv:2608.10306},
  doi           = {10.48550/arXiv.2608.10306},
  archiveprefix = {arXiv},
  eprint        = {2608.10306},
  primaryclass  = {astro-ph.GA},
  adsurl        = {https://ui.adsabs.harvard.edu/abs/2026arXiv260810306L},
}

@article{Llerena2023,
  author        = {{Llerena}, M. and {Amor{\'\i}n}, R. and {Pentericci}, L. and {Calabr{\`o}}, A. and {Shapley}, A.~E. and {Boutsia}, K. and {P{\'e}rez-Montero}, E. and {V{\'\i}lchez}, J.~M. and {Nakajima}, K.},
  title         = {{Ionized gas kinematics and chemical abundances of low-mass star-forming galaxies at z {\ensuremath{\sim}} 3}},
  journal       = {\aap},
  year          = 2023,
  month         = aug,
  volume        = {676},
  eid           = {A53},
  pages         = {A53},
  doi           = {10.1051/0004-6361/202346232},
  archiveprefix = {arXiv},
  eprint        = {2303.01536},
  primaryclass  = {astro-ph.GA},
  adsurl        = {https://ui.adsabs.harvard.edu/abs/2023A&A...676A..53L},
}

@article{Ludwig2012,
  author        = {{Ludwig}, Randi R. and {Greene}, Jenny E. and {Barth}, Aaron J. and {Ho}, Luis C.},
  title         = {{Physical Properties of the Narrow-line Region of Low-mass Active Galaxies}},
  journal       = {\apj},
  year          = 2012,
  month         = sep,
  volume        = {756},
  number        = {1},
  eid           = {51},
  pages         = {51},
  doi           = {10.1088/0004-637X/756/1/51},
  archiveprefix = {arXiv},
  eprint        = {1208.1303},
  primaryclass  = {astro-ph.CO},
  adsurl        = {https://ui.adsabs.harvard.edu/abs/2012ApJ...756...51L},
}

@article{Luridiana15_pyneb_new,
  author        = {{Luridiana}, V. and {Morisset}, C. and {Shaw}, R.~A.},
  title         = {{PyNeb: a new tool for analyzing emission lines. I. Code description and validation of results}},
  journal       = {\aap},
  year          = 2015,
  month         = jan,
  volume        = {573},
  eid           = {A42},
  pages         = {A42},
  doi           = {10.1051/0004-6361/201323152},
  archiveprefix = {arXiv},
  eprint        = {1410.6662},
  primaryclass  = {astro-ph.IM},
  adsurl        = {https://ui.adsabs.harvard.edu/abs/2015A&A...573A..42L},
}

@article{Madau2014,
  author        = {{Madau}, Piero and {Dickinson}, Mark},
  title         = {{Cosmic Star-Formation History}},
  journal       = {\araa},
  year          = 2014,
  month         = aug,
  volume        = {52},
  pages         = {415-486},
  doi           = {10.1146/annurev-astro-081811-125615},
  archiveprefix = {arXiv},
  eprint        = {1403.0007},
  primaryclass  = {astro-ph.CO},
  adsurl        = {https://ui.adsabs.harvard.edu/abs/2014ARA&A..52..415M},
}

@article{Maiolino2024,
  author        = {{Maiolino}, Roberto and {Scholtz}, Jan and {Curtis-Lake}, Emma and {Carniani}, Stefano and {Baker}, William and {de Graaff}, Anna and {Tacchella}, Sandro and {{\"U}bler}, Hannah and {D'Eugenio}, Francesco and {Witstok}, Joris and {Curti}, Mirko and {Arribas}, Santiago and {Bunker}, Andrew J. and {Charlot}, St{\'e}phane and {Chevallard}, Jacopo and {Eisenstein}, Daniel J. and {Egami}, Eiichi and {Ji}, Zhiyuan and {Jones}, Gareth C. and {Lyu}, Jianwei and {Rawle}, Tim and {Robertson}, Brant and {Rujopakarn}, Wiphu and {Perna}, Michele and {Sun}, Fengwu and {Venturi}, Giacomo and {Williams}, Christina C. and {Willott}, Chris},
  title         = {{JADES: The diverse population of infant black holes at 4 < z < 11: Merging, tiny, poor, but mighty}},
  journal       = {\aap},
  year          = 2024,
  month         = nov,
  volume        = {691},
  eid           = {A145},
  pages         = {A145},
  doi           = {10.1051/0004-6361/202347640},
  archiveprefix = {arXiv},
  eprint        = {2308.01230},
  primaryclass  = {astro-ph.GA},
  adsurl        = {https://ui.adsabs.harvard.edu/abs/2024A&A...691A.145M},
}

@article{matplotlib,
  author    = {Hunter, J. D.},
  title     = {Matplotlib: A 2D graphics environment},
  journal   = {Computing in Science \& Engineering},
  volume    = {9},
  number    = {3},
  pages     = {90--95},
  publisher = {IEEE COMPUTER SOC},
  doi       = {10.1109/MCSE.2007.55},
  year      = 2007,
}

@article{Matthee2018,
  author        = {{Matthee}, Jorryt and {Sobral}, David and {Gronke}, Max and {Paulino-Afonso}, Ana and {Stefanon}, Mauro and {R{\"o}ttgering}, Huub},
  title         = {{Confirmation of double peaked Ly{\ensuremath{\alpha}} emission at z = 6.593. Witnessing a galaxy directly contributing to the reionisation of the Universe}},
  journal       = {\aap},
  year          = 2018,
  month         = nov,
  volume        = {619},
  eid           = {A136},
  pages         = {A136},
  doi           = {10.1051/0004-6361/201833528},
  archiveprefix = {arXiv},
  eprint        = {1805.11621},
  primaryclass  = {astro-ph.GA},
  adsurl        = {https://ui.adsabs.harvard.edu/abs/2018A&A...619A.136M},
}

@book{MBW_textbook,
  author  = {{Mo}, Houjun and {van den Bosch}, Frank C. and {White}, Simon},
  title   = {{Galaxy Formation and Evolution}},
  year    = 2010,
  doi     = {10.1017/CBO9780511807244},
  adsurl  = {https://ui.adsabs.harvard.edu/abs/2010gfe..book.....M},
}

@inproceedings{McLean2012,
  author    = {{McLean}, Ian S. and {Steidel}, Charles C. and {Epps}, Harland W. and {Konidaris}, Nicholas and {Matthews}, Keith Y. and {Adkins}, Sean and {Aliado}, Theodore and {Brims}, George and {Canfield}, John M. and {Cromer}, John L. and {Fucik}, Jason and {Kulas}, Kristin and {Mace}, Greg and {Magnone}, Ken and {Rodriguez}, Hector and {Rudie}, Gwen and {Trainor}, Ryan and {Wang}, Eric and {Weber}, Bob and {Weiss}, Jason},
  title     = {{MOSFIRE, the multi-object spectrometer for infra-red exploration at the Keck Observatory}},
  booktitle = {Ground-based and Airborne Instrumentation for Astronomy IV},
  year      = 2012,
  editor    = {{McLean}, Ian S. and {Ramsay}, Suzanne K. and {Takami}, Hideki},
  series    = {Society of Photo-Optical Instrumentation Engineers (SPIE) Conference Series},
  volume    = {8446},
  month     = sep,
  eid       = {84460J},
  pages     = {84460J},
  doi       = {10.1117/12.924794},
  adsurl    = {https://ui.adsabs.harvard.edu/abs/2012SPIE.8446E..0JM},
}

@article{Menendez-Delmestre2007,
  author        = {{Men{\'e}ndez-Delmestre}, Kar{\'\i}n and {Sheth}, Kartik and {Schinnerer}, Eva and {Jarrett}, Thomas H. and {Scoville}, Nick Z.},
  title         = {{A Near-Infrared Study of 2MASS Bars in Local Galaxies: An Anchor for High-Redshift Studies}},
  journal       = {\apj},
  year          = 2007,
  month         = mar,
  volume        = {657},
  number        = {2},
  pages         = {790-804},
  doi           = {10.1086/511025},
  archiveprefix = {arXiv},
  eprint        = {astro-ph/0611540},
  primaryclass  = {astro-ph},
  adsurl        = {https://ui.adsabs.harvard.edu/abs/2007ApJ...657..790M},
}

@article{Merloni2010,
  author        = {{Merloni}, A. and {Bongiorno}, A. and {Bolzonella}, M. and {Brusa}, M. and {Civano}, F. and {Comastri}, A. and {Elvis}, M. and {Fiore}, F. and {Gilli}, R. and {Hao}, H. and {Jahnke}, K. and {Koekemoer}, A.~M. and {Lusso}, E. and {Mainieri}, V. and {Mignoli}, M. and {Miyaji}, T. and {Renzini}, A. and {Salvato}, M. and {Silverman}, J. and {Trump}, J. and {Vignali}, C. and {Zamorani}, G. and {Capak}, P. and {Lilly}, S.~J. and {Sanders}, D. and {Taniguchi}, Y. and {Bardelli}, S. and {Carollo}, C.~M. and {Caputi}, K. and {Contini}, T. and {Coppa}, G. and {Cucciati}, O. and {de la Torre}, S. and {de Ravel}, L. and {Franzetti}, P. and {Garilli}, B. and {Hasinger}, G. and {Impey}, C. and {Iovino}, A. and {Iwasawa}, K. and {Kampczyk}, P. and {Kneib}, J.-P. and {Knobel}, C. and {Kova{\v{c}}}, K. and {Lamareille}, F. and {Le Borgne}, J.-F. and {Le Brun}, V. and {Le F{\`e}vre}, O. and {Maier}, C. and {Pello}, R. and {Peng}, Y. and {Perez Montero}, E. and {Ricciardelli}, E. and {Scodeggio}, M. and {Tanaka}, M. and {Tasca}, L.~A.~M. and {Tresse}, L. and {Vergani}, D. and {Zucca}, E.},
  title         = {{On the Cosmic Evolution of the Scaling Relations Between Black Holes and Their Host Galaxies: Broad-Line Active Galactic Nuclei in the zCOSMOS Survey}},
  journal       = {\apj},
  year          = 2010,
  month         = jan,
  volume        = {708},
  number        = {1},
  pages         = {137-157},
  doi           = {10.1088/0004-637X/708/1/137},
  archiveprefix = {arXiv},
  eprint        = {0910.4970},
  primaryclass  = {astro-ph.CO},
  adsurl        = {https://ui.adsabs.harvard.edu/abs/2010ApJ...708..137M},
}

@article{Miranda2025,
  author        = {{Miranda}, Henrique and {Pappalardo}, Ciro and {Afonso}, Jos{\'e} and {Papaderos}, Polychronis and {Lobo}, Catarina and {Paulino-Afonso}, Ana and {Carvajal}, Rodrigo and {Matute}, Israel and {Lagos}, Patricio and {Barbosa}, Davi},
  title         = {{Importance of modelling the nebular continuum in galaxy spectra}},
  journal       = {\aap},
  year          = 2025,
  month         = feb,
  volume        = {694},
  eid           = {A102},
  pages         = {A102},
  doi           = {10.1051/0004-6361/202451648},
  archiveprefix = {arXiv},
  eprint        = {2412.12060},
  primaryclass  = {astro-ph.GA},
  adsurl        = {https://scixplorer.org/abs/2025A&A...694A.102M},
}

@article{Mitchell2022,
  author        = {{Mitchell}, Peter D. and {Schaye}, Joop},
  title         = {{How gas flows shape the stellar-halo mass relation in the EAGLE simulation}},
  journal       = {\mnras},
  year          = 2022,
  month         = apr,
  volume        = {511},
  number        = {2},
  pages         = {2948-2967},
  doi           = {10.1093/mnras/stab3339},
  archiveprefix = {arXiv},
  eprint        = {2103.10966},
  primaryclass  = {astro-ph.GA},
  adsurl        = {https://ui.adsabs.harvard.edu/abs/2022MNRAS.511.2948M},
}

@article{Monson2023,
  author        = {{Monson}, Erik B. and {Doore}, Keith and {Eufrasio}, Rafael T. and {Lehmer}, Bret D. and {Alexander}, David M. and {Harrison}, Chris M. and {Kubo}, Mariko and {Saez}, Cristian and {Umehata}, Hideki},
  title         = {{Revisiting the Properties of X-Ray Active Galactic Nuclei in the SSA22 Protocluster: Normal Supermassive Black Hole and Host-galaxy Growth for AGNs in a z = 3.09 Overdensity}},
  journal       = {\apj},
  year          = 2023,
  month         = jul,
  volume        = {951},
  number        = {1},
  eid           = {15},
  pages         = {15},
  doi           = {10.3847/1538-4357/acd449},
  archiveprefix = {arXiv},
  eprint        = {2305.06400},
  primaryclass  = {astro-ph.GA},
  adsurl        = {https://ui.adsabs.harvard.edu/abs/2023ApJ...951...15M},
}

@article{Murayama1998,
  author        = {{Murayama}, Takashi and {Taniguchi}, Yoshiaki},
  title         = {{Where Is the Coronal Line Region in Active Galactic Nuclei?}},
  journal       = {\apjl},
  year          = 1998,
  month         = apr,
  volume        = {497},
  number        = {1},
  pages         = {L9-L12},
  doi           = {10.1086/311264},
  archiveprefix = {arXiv},
  eprint        = {astro-ph/9802152},
  primaryclass  = {astro-ph},
  adsurl        = {https://ui.adsabs.harvard.edu/abs/1998ApJ...497L...9M},
}

@article{Nagao2001,
  author        = {{Nagao}, Tohru and {Murayama}, Takashi and {Taniguchi}, Yoshiaki},
  title         = {{Seyfert-Type Dependences of Narrow Emission-Line Ratios and Physical Properties of High-Ionization Nuclear Emission-Line Regions in Seyfert Galaxies}},
  journal       = {\pasj},
  year          = 2001,
  month         = aug,
  volume        = {53},
  number        = {4},
  pages         = {629-645},
  doi           = {10.1093/pasj/53.4.629},
  archiveprefix = {arXiv},
  eprint        = {astro-ph/0107025},
  primaryclass  = {astro-ph},
  adsurl        = {https://ui.adsabs.harvard.edu/abs/2001PASJ...53..629N},
}

@article{Nandra2005,
  author        = {{Nandra}, K. and {Laird}, E.~S. and {Steidel}, C.~C.},
  title         = {{The space density of moderate-luminosity active galaxies at z= 3}},
  journal       = {\mnras},
  year          = 2005,
  month         = jun,
  volume        = {360},
  number        = {1},
  pages         = {L39-L44},
  doi           = {10.1111/j.1745-3933.2005.00042.x},
  archiveprefix = {arXiv},
  eprint        = {astro-ph/0503490},
  primaryclass  = {astro-ph},
  adsurl        = {https://ui.adsabs.harvard.edu/abs/2005MNRAS.360L..39N},
}

@article{Navarro1997,
  author        = {{Navarro}, Julio F. and {Frenk}, Carlos S. and {White}, Simon D.~M.},
  title         = {{A Universal Density Profile from Hierarchical Clustering}},
  journal       = {\apj},
  year          = 1997,
  month         = dec,
  volume        = {490},
  number        = {2},
  pages         = {493-508},
  doi           = {10.1086/304888},
  archiveprefix = {arXiv},
  eprint        = {astro-ph/9611107},
  primaryclass  = {astro-ph},
  adsurl        = {https://ui.adsabs.harvard.edu/abs/1997ApJ...490..493N},
}

@article{Newman2014,
  author        = {{Newman}, Sarah F. and {Buschkamp}, Peter and {Genzel}, Reinhard and {F{\"o}rster Schreiber}, Natascha M. and {Kurk}, Jaron and {Sternberg}, Amiel and {Gnat}, Orly and {Rosario}, David and {Mancini}, Chiara and {Lilly}, Simon J. and {Renzini}, Alvio and {Burkert}, Andreas and {Carollo}, C. Marcella and {Cresci}, Giovanni and {Davies}, Ric and {Eisenhauer}, Frank and {Genel}, Shy and {Shapiro Griffin}, Kristen and {Hicks}, Erin K.~S. and {Lutz}, Dieter and {Naab}, Thorsten and {Peng}, Yingjie and {Tacconi}, Linda J. and {Wuyts}, Stijn and {Zamorani}, Gianni and {Vergani}, Daniela and {Weiner}, Benjamin J.},
  title         = {{Nebular Excitation in z \raisebox{-0.5ex}\textasciitilde 2 Star-forming Galaxies from the SINS and LUCI Surveys: The Influence of Shocks and Active Galactic Nuclei}},
  journal       = {\apj},
  year          = 2014,
  month         = jan,
  volume        = {781},
  number        = {1},
  eid           = {21},
  pages         = {21},
  doi           = {10.1088/0004-637X/781/1/21},
  archiveprefix = {arXiv},
  eprint        = {1306.6676},
  primaryclass  = {astro-ph.CO},
  adsurl        = {https://scixplorer.org/abs/2014ApJ...781...21N},
}

@article{numpy,
  title     = {Array programming with {NumPy}},
  author    = {Charles R. Harris and K. Jarrod Millman and St{\'{e}}fan J.
               van der Walt and Ralf Gommers and Pauli Virtanen and David
               Cournapeau and Eric Wieser and Julian Taylor and Sebastian
               Berg and Nathaniel J. Smith and Robert Kern and Matti Picus
               and Stephan Hoyer and Marten H. van Kerkwijk and Matthew
               Brett and Allan Haldane and Jaime Fern{\'{a}}ndez del
               R{\'{i}}o and Mark Wiebe and Pearu Peterson and Pierre
               G{\'{e}}rard-Marchant and Kevin Sheppard and Tyler Reddy and
               Warren Weckesser and Hameer Abbasi and Christoph Gohlke and
               Travis E. Oliphant},
  year      = {2020},
  month     = sep,
  journal   = {Nature},
  volume    = {585},
  number    = {7825},
  pages     = {357--362},
  doi       = {10.1038/s41586-020-2649-2},
  publisher = {Springer Science and Business Media {LLC}},
  url       = {https://doi.org/10.1038/s41586-020-2649-2},
}

@article{Ogle2016,
  author        = {{Ogle}, Patrick M. and {Lanz}, Lauranne and {Nader}, Cyril and {Helou}, George},
  title         = {{Superluminous Spiral Galaxies}},
  journal       = {\apj},
  year          = 2016,
  month         = feb,
  volume        = {817},
  number        = {2},
  eid           = {109},
  pages         = {109},
  doi           = {10.3847/0004-637X/817/2/109},
  archiveprefix = {arXiv},
  eprint        = {1511.00659},
  primaryclass  = {astro-ph.GA},
  adsurl        = {https://ui.adsabs.harvard.edu/abs/2016ApJ...817..109O},
}

@article{Oh2008,
  author        = {{Oh}, Sang Hoon and {Kim}, Woong-Tae and {Lee}, Hyung Mok and {Kim}, Jongsoo},
  title         = {{Physical Properties of Tidal Features in Interacting Disk Galaxies}},
  journal       = {\apj},
  year          = 2008,
  month         = aug,
  volume        = {683},
  number        = {1},
  pages         = {94-113},
  doi           = {10.1086/588184},
  archiveprefix = {arXiv},
  eprint        = {0803.1893},
  primaryclass  = {astro-ph},
  adsurl        = {https://ui.adsabs.harvard.edu/abs/2008ApJ...683...94O},
}

@book{Osterbrock2006,
  author  = {{Osterbrock}, Donald E. and {Ferland}, Gary J.},
  title   = {{Astrophysics of gaseous nebulae and active galactic nuclei}},
  year    = 2006,
  adsurl  = {https://ui.adsabs.harvard.edu/abs/2006agna.book.....O},
}

@article{Ouchi2020,
  author        = {{Ouchi}, Masami and {Ono}, Yoshiaki and {Shibuya}, Takatoshi},
  title         = {{Observations of the Lyman-{\ensuremath{\alpha}} Universe}},
  journal       = {\araa},
  year          = 2020,
  month         = aug,
  volume        = {58},
  pages         = {617-659},
  doi           = {10.1146/annurev-astro-032620-021859},
  archiveprefix = {arXiv},
  eprint        = {2012.07960},
  primaryclass  = {astro-ph.GA},
  adsurl        = {https://ui.adsabs.harvard.edu/abs/2020ARA&A..58..617O},
}

@article{Parlanti2026,
  author        = {{Parlanti}, Eleonora and {Tozzi}, Giulia and {F{\"o}rster Schreiber}, Natascha M. and {Pulsoni}, Claudia and {Scaloni}, Letizia and {Pastras}, Stavros and {Oesch}, Pascal and {Barfety}, Capucine and {Belfiore}, Francesco and {Chen}, Jianhang and {Cresci}, Giovanni and {Davies}, Ric and {Eisenhauer}, Frank and {Espejo Salcedo}, Juan M. and {Genzel}, Reinhard and {Herrera-Camus}, Rodrigo and {Jolly}, Jean-Baptiste and {Lee}, Lilian L. and {Lee}, Minju M. and {Liu}, Daizhong and {Lutz}, Dieter and {Mannucci}, Filippo and {Mazzolari}, Giovanni and {Naab}, Thorsten and {Shachar}, Amit Nestor and {Price}, Sedona H. and {Renzini}, Alvio and {Taro Shimizu}, T. and {Sternberg}, Amiel and {Scialpi}, Martina and {Sturm}, Eckhard and {Tacconi}, Linda J. and {{\"U}bler}, Hannah and {Wuyts}, Stijn},
  title         = {{Resolving stellar populations, star formation, and interstellar medium conditions with JWST in a large spiral galaxy at z ≍ 2}},
  journal       = {\aap},
  year          = 2026,
  month         = aug,
  volume        = {712},
  eid           = {A92},
  pages         = {A92},
  doi           = {10.1051/0004-6361/202557735},
  archiveprefix = {arXiv},
  eprint        = {2510.09820},
  primaryclass  = {astro-ph.GA},
  adsurl        = {https://ui.adsabs.harvard.edu/abs/2026A&A...712A..92P},
}

@article{Pasha23_pysersic_python,
  author        = {{Pasha}, Imad and {Miller}, Tim B.},
  title         = {{pysersic: A Python package for determining galaxy structural properties via Bayesian inference, accelerated with jax}},
  journal       = {The Journal of Open Source Software},
  year          = 2023,
  month         = sep,
  volume        = {8},
  number        = {89},
  eid           = {5703},
  pages         = {5703},
  doi           = {10.21105/joss.05703},
  archiveprefix = {arXiv},
  eprint        = {2306.05454},
  primaryclass  = {astro-ph.GA},
  adsurl        = {https://ui.adsabs.harvard.edu/abs/2023JOSS....8.5703P},
}

@software{photutils,
  author    = {{Bradley}, Larry and {Sip{\H{o}}cz}, Brigitta and {Robitaille}, Thomas and {Tollerud}, Erik and {Vin{\'\i}cius}, Z{\'e} and {Deil}, Christoph and {Barbary}, Kyle and {Wilson}, Tom J and {Busko}, Ivo and {Donath}, Axel and {G{\"u}nther}, Hans Moritz and {Cara}, Mihai and {Lim}, P.~L. and {Me{\ss}linger}, Sebastian and {Burnett}, Zach and {Conseil}, Simon and {Droettboom}, Michael and {Bostroem}, Azalee and {Bray}, E.~M. and {Andersen Bratholm}, Lars and {Jamieson}, William and {Ginsburg}, Adam and {Barentsen}, Geert and {Craig}, Matt and {Pascual}, Sergio and {Rathi}, Shivangee and {Perrin}, Marshall and {Morris}, Brett M.},
  title     = {{astropy/photutils: 2.2.0}},
  year      = 2025,
  month     = feb,
  eid       = {10.5281/zenodo.596036},
  doi       = {10.5281/zenodo.596036},
  version   = {2.2.0},
  publisher = {Zenodo},
  adsurl    = {https://ui.adsabs.harvard.edu/abs/2022zndo....596036B},
}

@software{Prusinski2024,
  author        = {{Prusinski}, Nikolaus Z. and {Chen}, Yuguang},
  title         = {{KCWIKit: KCWI Post-Processing and Improvements}},
  howpublished  = {Astrophysics Source Code Library, record ascl:2404.003},
  year          = 2024,
  month         = apr,
  eid           = {ascl:2404.003},
  archiveprefix = {ascl},
  eprint        = {2404.003},
  adsurl        = {https://ui.adsabs.harvard.edu/abs/2024ascl.soft04003P},
}

@article{Prusinski2025,
  author        = {{Prusinski}, Nikolaus Z. and {Steidel}, Charles C. and {Chen}, Yuguang},
  title         = {{Mapping the z {\ensuremath{\sim}} 2 Circumgalactic Medium with KBSS Galaxy Pairs<SUP></SUP>}},
  journal       = {\apj},
  year          = 2025,
  month         = nov,
  volume        = {994},
  number        = {1},
  eid           = {85},
  pages         = {85},
  doi           = {10.3847/1538-4357/ae0921},
  archiveprefix = {arXiv},
  eprint        = {2503.20037},
  primaryclass  = {astro-ph.GA},
  adsurl        = {https://ui.adsabs.harvard.edu/abs/2025ApJ...994...85P},
}

@article{Quadri2026,
  author        = {{Quadri}, G. and {Cantalupo}, S. and {Bacchini}, C. and {Pensabene}, A. and {Lupi}, A. and {Pezzulli}, G. and {Wang}, W. and {Galbiati}, M. and {Lazeyras}, T. and {Ledos}, N. and {Mao}, H. and {Travascio}, A.},
  title         = {{The galaxy-halo connection and the dynamical evolution of a giant disc in a massive node of the Cosmic Web at z\raisebox{-0.5ex}\textasciitilde3}},
  journal       = {arXiv e-prints},
  year          = 2026,
  month         = may,
  eid           = {arXiv:2605.04144},
  pages         = {arXiv:2605.04144},
  doi           = {10.48550/arXiv.2605.04144},
  archiveprefix = {arXiv},
  eprint        = {2605.04144},
  primaryclass  = {astro-ph.GA},
  adsurl        = {https://ui.adsabs.harvard.edu/abs/2026arXiv260504144Q},
}

@inproceedings{Rauscher2012,
  author    = {{Rauscher}, Bernard J. and {Arendt}, Richard G. and {Fixsen}, D.~J. and {Lander}, Matthew and {Lindler}, Don and {Loose}, Markus and {Moseley}, S.~H. and {Wilson}, Donna V. and {Xenophontos}, Christos},
  title     = {{Reducing the read noise of HAWAII-2RG detector systems with improved reference sampling and subtraction (IRS$^{2}$)}},
  booktitle = {High Energy, Optical, and Infrared Detectors for Astronomy V},
  year      = 2012,
  editor    = {{Holland}, Andrew D. and {Beletic}, James W.},
  series    = {Society of Photo-Optical Instrumentation Engineers (SPIE) Conference Series},
  volume    = {8453},
  month     = jul,
  eid       = {84531F},
  pages     = {84531F},
  doi       = {10.1117/12.926089},
  adsurl    = {https://ui.adsabs.harvard.edu/abs/2012SPIE.8453E..1FR},
}

@article{Reines2013,
  author        = {{Reines}, Amy E. and {Greene}, Jenny E. and {Geha}, Marla},
  title         = {{Dwarf Galaxies with Optical Signatures of Active Massive Black Holes}},
  journal       = {\apj},
  year          = 2013,
  month         = oct,
  volume        = {775},
  number        = {2},
  eid           = {116},
  pages         = {116},
  doi           = {10.1088/0004-637X/775/2/116},
  archiveprefix = {arXiv},
  eprint        = {1308.0328},
  primaryclass  = {astro-ph.CO},
  adsurl        = {https://ui.adsabs.harvard.edu/abs/2013ApJ...775..116R},
}

@article{Reines2015,
  author        = {{Reines}, Amy E. and {Volonteri}, Marta},
  title         = {{Relations between Central Black Hole Mass and Total Galaxy Stellar Mass in the Local Universe}},
  journal       = {\apj},
  year          = 2015,
  month         = nov,
  volume        = {813},
  number        = {2},
  eid           = {82},
  pages         = {82},
  doi           = {10.1088/0004-637X/813/2/82},
  archiveprefix = {arXiv},
  eprint        = {1508.06274},
  primaryclass  = {astro-ph.GA},
  adsurl        = {https://ui.adsabs.harvard.edu/abs/2015ApJ...813...82R},
}

@article{Rizzo2026,
  author        = {{Rizzo}, Francesca and {Mancera Pi{\~n}a}, Pavel E. and {Pezzulli}, Gabriele and {Despali}, Giulia},
  title         = {{The assembly and fate of a giant disc galaxy in a protocluster at $z = 3$}},
  journal       = {arXiv e-prints},
  year          = 2026,
  month         = apr,
  eid           = {arXiv:2604.07440},
  pages         = {arXiv:2604.07440},
  doi           = {10.48550/arXiv.2604.07440},
  archiveprefix = {arXiv},
  eprint        = {2604.07440},
  primaryclass  = {astro-ph.GA},
  adsurl        = {https://ui.adsabs.harvard.edu/abs/2026arXiv260407440R},
}

@article{Romeo2011,
  author        = {{Romeo}, Alessandro B. and {Wiegert}, Joachim},
  title         = {{The effective stability parameter for two-component galactic discs: is Q$^{-1}$ {\ensuremath{\approx}} Q$^{-1}$$_{stars}$ + Q$^{-1}$$_{gas}$?}},
  journal       = {\mnras},
  year          = 2011,
  month         = sep,
  volume        = {416},
  number        = {2},
  pages         = {1191-1196},
  doi           = {10.1111/j.1365-2966.2011.19120.x},
  archiveprefix = {arXiv},
  eprint        = {1101.4519},
  primaryclass  = {astro-ph.CO},
  adsurl        = {https://ui.adsabs.harvard.edu/abs/2011MNRAS.416.1191R},
}

@article{Rose2011,
  author        = {{Rose}, M. and {Tadhunter}, C.~N. and {Holt}, J. and {Ramos Almeida}, C. and {Littlefair}, S.~P.},
  title         = {{The forbidden high-ionization-line region of the type 2 quasar SDSS J11311.05+162739.5: a clear view of the inner face of the torus?}},
  journal       = {\mnras},
  year          = 2011,
  month         = jul,
  volume        = {414},
  number        = {4},
  pages         = {3360-3380},
  doi           = {10.1111/j.1365-2966.2011.18639.x},
  archiveprefix = {arXiv},
  eprint        = {1103.0660},
  primaryclass  = {astro-ph.CO},
  adsurl        = {https://ui.adsabs.harvard.edu/abs/2011MNRAS.414.3360R},
}

@article{Rudie2012,
  author        = {{Rudie}, Gwen C. and {Steidel}, Charles C. and {Trainor}, Ryan F. and {Rakic}, Olivera and {Bogosavljevi{\'c}}, Milan and {Pettini}, Max and {Reddy}, Naveen and {Shapley}, Alice E. and {Erb}, Dawn K. and {Law}, David R.},
  title         = {{The Gaseous Environment of High-z Galaxies: Precision Measurements of Neutral Hydrogen in the Circumgalactic Medium of z \raisebox{-0.5ex}\textasciitilde 2-3 Galaxies in the Keck Baryonic Structure Survey}},
  journal       = {\apj},
  year          = 2012,
  month         = may,
  volume        = {750},
  number        = {1},
  eid           = {67},
  pages         = {67},
  doi           = {10.1088/0004-637X/750/1/67},
  archiveprefix = {arXiv},
  eprint        = {1202.6055},
  primaryclass  = {astro-ph.CO},
  adsurl        = {https://ui.adsabs.harvard.edu/abs/2012ApJ...750...67R},
}

@article{Schlafly2011,
  author        = {{Schlafly}, Edward F. and {Finkbeiner}, Douglas P.},
  title         = {{Measuring Reddening with Sloan Digital Sky Survey Stellar Spectra and Recalibrating SFD}},
  journal       = {\apj},
  year          = 2011,
  month         = aug,
  volume        = {737},
  number        = {2},
  eid           = {103},
  pages         = {103},
  doi           = {10.1088/0004-637X/737/2/103},
  archiveprefix = {arXiv},
  eprint        = {1012.4804},
  primaryclass  = {astro-ph.GA},
  adsurl        = {https://ui.adsabs.harvard.edu/abs/2011ApJ...737..103S},
}

@article{Schmidt2021,
  author        = {{Schmidt}, Eduardo O. and {Baravalle}, Laura D. and {Rodr{\'\i}guez-Kamenetzky}, Adriana R.},
  title         = {{Spectroscopic study of the [O III]{\ensuremath{\lambda}}5007 profile in Seyfert 1 galaxies}},
  journal       = {\mnras},
  year          = 2021,
  month         = apr,
  volume        = {502},
  number        = {3},
  pages         = {3312-3328},
  doi           = {10.1093/mnras/stab167},
  archiveprefix = {arXiv},
  eprint        = {2101.07288},
  primaryclass  = {astro-ph.GA},
  adsurl        = {https://ui.adsabs.harvard.edu/abs/2021MNRAS.502.3312S},
}

@article{Scholtz2025,
  author        = {{Scholtz}, Jan and {Maiolino}, Roberto and {D'Eugenio}, Francesco and {Curtis-Lake}, Emma and {Carniani}, Stefano and {Charlot}, Stephane and {Curti}, Mirko and {Silcock}, Maddie S. and {Arribas}, Santiago and {Baker}, William and {Bhatawdekar}, Rachana and {Boyett}, Kristan and {Bunker}, Andrew J. and {Chevallard}, Jacopo and {Circosta}, Chiara and {Eisenstein}, Daniel J. and {Hainline}, Kevin and {Hausen}, Ryan and {Ji}, Xihan and {Ji}, Zhiyuan and {Johnson}, Benjamin D. and {Kumari}, Nimisha and {Looser}, Tobias J. and {Lyu}, Jianwei and {Maseda}, Michael V. and {Parlanti}, Eleonora and {Perna}, Michele and {Rieke}, Marcia and {Robertson}, Brant and {Del Pino}, Bruno Rodr{\'\i}guez and {Sun}, Fengwu and {Tacchella}, Sandro and {{\"U}bler}, Hannah and {Venturi}, Giacomo and {Williams}, Christina C. and {Willmer}, Christopher N.~A. and {Willott}, Chris and {Witstok}, Joris},
  title         = {{JADES: A large population of obscured, narrow-line active galactic nuclei at high redshift}},
  journal       = {\aap},
  year          = 2025,
  month         = may,
  volume        = {697},
  eid           = {A175},
  pages         = {A175},
  doi           = {10.1051/0004-6361/202348804},
  archiveprefix = {arXiv},
  eprint        = {2311.18731},
  primaryclass  = {astro-ph.GA},
  adsurl        = {https://ui.adsabs.harvard.edu/abs/2025A&A...697A.175S},
}

@article{Shariat2026,
  author        = {{Shariat}, Cheyanne},
  title         = {{OverCite: Add Citations in LaTeX without Leaving the Editor}},
  journal       = {Research Notes of the American Astronomical Society},
  year          = 2026,
  month         = apr,
  volume        = {10},
  number        = {4},
  eid           = {86},
  pages         = {86},
  doi           = {10.3847/2515-5172/ae5dbc},
  archiveprefix = {arXiv},
  eprint        = {2604.15366},
  primaryclass  = {cs.DL},
  adsurl        = {https://ui.adsabs.harvard.edu/abs/2026RNAAS..10...86S},
}

@article{Shen2016,
  author        = {{Shen}, Yue},
  title         = {{Rest-frame Optical Properties of Luminous 1.5 < Z < 3.5 Quasars: The H{\ensuremath{\beta}}-[O III] Region}},
  journal       = {\apj},
  year          = 2016,
  month         = jan,
  volume        = {817},
  number        = {1},
  eid           = {55},
  pages         = {55},
  doi           = {10.3847/0004-637X/817/1/55},
  archiveprefix = {arXiv},
  eprint        = {1512.00005},
  primaryclass  = {astro-ph.GA},
  adsurl        = {https://ui.adsabs.harvard.edu/abs/2016ApJ...817...55S},
}

@article{Steidel16_reconciling_stellar,
  author        = {{Steidel}, Charles C. and {Strom}, Allison L. and {Pettini}, Max and {Rudie}, Gwen C. and {Reddy}, Naveen A. and {Trainor}, Ryan F.},
  title         = {{Reconciling the Stellar and Nebular Spectra of High-Redshift Galaxies}},
  journal       = {\apj},
  year          = 2016,
  month         = aug,
  volume        = {826},
  number        = {2},
  eid           = {159},
  pages         = {159},
  doi           = {10.3847/0004-637X/826/2/159},
  archiveprefix = {arXiv},
  eprint        = {1605.07186},
  primaryclass  = {astro-ph.GA},
  adsurl        = {https://ui.adsabs.harvard.edu/abs/2016ApJ...826..159S},
}

@article{Steidel1998,
  author        = {{Steidel}, Charles C. and {Adelberger}, Kurt L. and {Dickinson}, Mark and {Giavalisco}, Mauro and {Pettini}, Max and {Kellogg}, Melinda},
  title         = {{A Large Structure of Galaxies at Redshift Z approximately 3 and Its Cosmological Implications}},
  journal       = {\apj},
  year          = 1998,
  month         = jan,
  volume        = {492},
  number        = {2},
  pages         = {428-438},
  doi           = {10.1086/305073},
  archiveprefix = {arXiv},
  eprint        = {astro-ph/9708125},
  primaryclass  = {astro-ph},
  adsurl        = {https://ui.adsabs.harvard.edu/abs/1998ApJ...492..428S},
}

@article{Steidel2003,
  author        = {{Steidel}, Charles C. and {Adelberger}, Kurt L. and {Shapley}, Alice E. and {Pettini}, Max and {Dickinson}, Mark and {Giavalisco}, Mauro},
  title         = {{Lyman Break Galaxies at Redshift z \raisebox{-0.5ex}\textasciitilde 3: Survey Description and Full Data Set}},
  journal       = {\apj},
  year          = 2003,
  month         = aug,
  volume        = {592},
  number        = {2},
  pages         = {728-754},
  doi           = {10.1086/375772},
  archiveprefix = {arXiv},
  eprint        = {astro-ph/0305378},
  primaryclass  = {astro-ph},
  adsurl        = {https://ui.adsabs.harvard.edu/abs/2003ApJ...592..728S},
}

@article{Steidel2004,
  author        = {{Steidel}, Charles C. and {Shapley}, Alice E. and {Pettini}, Max and {Adelberger}, Kurt L. and {Erb}, Dawn K. and {Reddy}, Naveen A. and {Hunt}, Matthew P.},
  title         = {{A Survey of Star-forming Galaxies in the 1.4<\raisebox{-0.5ex}\textasciitildeZ<\raisebox{-0.5ex}\textasciitilde 2.5 Redshift Desert: Overview}},
  journal       = {\apj},
  year          = 2004,
  month         = apr,
  volume        = {604},
  number        = {2},
  pages         = {534-550},
  doi           = {10.1086/381960},
  archiveprefix = {arXiv},
  eprint        = {astro-ph/0401439},
  primaryclass  = {astro-ph},
  adsurl        = {https://ui.adsabs.harvard.edu/abs/2004ApJ...604..534S},
}

@article{Steidel2005,
  author        = {{Steidel}, Charles C. and {Adelberger}, Kurt L. and {Shapley}, Alice E. and {Erb}, Dawn K. and {Reddy}, Naveen A. and {Pettini}, Max},
  title         = {{Spectroscopic Identification of a Protocluster at z=2.300: Environmental Dependence of Galaxy Properties at High Redshift}},
  journal       = {\apj},
  year          = 2005,
  month         = jun,
  volume        = {626},
  number        = {1},
  pages         = {44-50},
  doi           = {10.1086/429989},
  archiveprefix = {arXiv},
  eprint        = {astro-ph/0502432},
  primaryclass  = {astro-ph},
  adsurl        = {https://ui.adsabs.harvard.edu/abs/2005ApJ...626...44S},
}

@article{Steidel2011,
  author        = {{Steidel}, Charles C. and {Bogosavljevi{\'c}}, Milan and {Shapley}, Alice E. and {Kollmeier}, Juna A. and {Reddy}, Naveen A. and {Erb}, Dawn K. and {Pettini}, Max},
  title         = {{Diffuse Ly{\ensuremath{\alpha}} Emitting Halos: A Generic Property of High-redshift Star-forming Galaxies}},
  journal       = {\apj},
  year          = 2011,
  month         = aug,
  volume        = {736},
  number        = {2},
  eid           = {160},
  pages         = {160},
  doi           = {10.1088/0004-637X/736/2/160},
  archiveprefix = {arXiv},
  eprint        = {1101.2204},
  primaryclass  = {astro-ph.CO},
  adsurl        = {https://ui.adsabs.harvard.edu/abs/2011ApJ...736..160S},
}

@article{Steidel2018,
  author        = {{Steidel}, Charles C. and {Bogosavljevi{\'c}}, Milan and {Shapley}, Alice E. and {Reddy}, Naveen A. and {Rudie}, Gwen C. and {Pettini}, Max and {Trainor}, Ryan F. and {Strom}, Allison L.},
  title         = {{The Keck Lyman Continuum Spectroscopic Survey (KLCS): The Emergent Ionizing Spectrum of Galaxies at z {\ensuremath{\sim}} 3}},
  journal       = {\apj},
  year          = 2018,
  month         = dec,
  volume        = {869},
  number        = {2},
  eid           = {123},
  pages         = {123},
  doi           = {10.3847/1538-4357/aaed28},
  archiveprefix = {arXiv},
  eprint        = {1805.06071},
  primaryclass  = {astro-ph.GA},
  adsurl        = {https://ui.adsabs.harvard.edu/abs/2018ApJ...869..123S},
}

@article{Stetson87_daophot_computer,
  author   = {{Stetson}, Peter B.},
  title    = {{DAOPHOT: A Computer Program for Crowded-Field Stellar Photometry}},
  journal  = {\pasp},
  year     = 1987,
  month    = mar,
  volume   = {99},
  pages    = {191},
  doi      = {10.1086/131977},
  adsurl   = {https://ui.adsabs.harvard.edu/abs/1987PASP...99..191S},
}

@article{Strom2017_KBSS,
  author        = {{Strom}, Allison L. and {Steidel}, Charles C. and {Rudie}, Gwen C. and {Trainor}, Ryan F. and {Pettini}, Max and {Reddy}, Naveen A.},
  title         = {{Nebular Emission Line Ratios in z ≃ 2-3 Star-forming Galaxies with KBSS-MOSFIRE: Exploring the Impact of Ionization, Excitation, and Nitrogen-to-Oxygen Ratio}},
  journal       = {\apj},
  year          = 2017,
  month         = feb,
  volume        = {836},
  number        = {2},
  eid           = {164},
  pages         = {164},
  doi           = {10.3847/1538-4357/836/2/164},
  archiveprefix = {arXiv},
  eprint        = {1608.02587},
  primaryclass  = {astro-ph.GA},
  adsurl        = {https://ui.adsabs.harvard.edu/abs/2017ApJ...836..164S},
}

@article{Tacchella2015,
  author        = {{Tacchella}, S. and {Carollo}, C.~M. and {Renzini}, A. and {F{\"o}rster Schreiber}, N.~M. and {Lang}, P. and {Wuyts}, S. and {Cresci}, G. and {Dekel}, A. and {Genzel}, R. and {Lilly}, S.~J. and {Mancini}, C. and {Newman}, S. and {Onodera}, M. and {Shapley}, A. and {Tacconi}, L. and {Woo}, J. and {Zamorani}, G.},
  title         = {{Evidence for mature bulges and an inside-out quenching phase 3 billion years after the Big Bang}},
  journal       = {Science},
  year          = 2015,
  month         = apr,
  volume        = {348},
  number        = {6232},
  pages         = {314-317},
  doi           = {10.1126/science.1261094},
  archiveprefix = {arXiv},
  eprint        = {1504.04021},
  primaryclass  = {astro-ph.GA},
  adsurl        = {https://ui.adsabs.harvard.edu/abs/2015Sci...348..314T},
}

@article{Tacchella2016_density,
  author        = {{Tacchella}, Sandro and {Dekel}, Avishai and {Carollo}, C. Marcella and {Ceverino}, Daniel and {DeGraf}, Colin and {Lapiner}, Sharon and {Mandelker}, Nir and {Primack}, Joel R.},
  title         = {{Evolution of density profiles in high-z galaxies: compaction and quenching inside-out}},
  journal       = {\mnras},
  year          = 2016,
  month         = may,
  volume        = {458},
  number        = {1},
  pages         = {242-263},
  doi           = {10.1093/mnras/stw303},
  archiveprefix = {arXiv},
  eprint        = {1509.00017},
  primaryclass  = {astro-ph.GA},
  adsurl        = {https://ui.adsabs.harvard.edu/abs/2016MNRAS.458..242T},
}

@article{Tang2025,
  author        = {{Tang}, Mengtao and {Stark}, Daniel P. and {Plat}, Ad{\`e}le and {Feltre}, Anna and {Katz}, Harley and {Senchyna}, Peter and {Mason}, Charlotte A. and {Whitler}, Lily and {Chen}, Zuyi and {Topping}, Michael W.},
  title         = {{JWST/NIRSpec Observations of High-ionization Emission Lines in Galaxies at High Redshift}},
  journal       = {\apj},
  year          = 2025,
  month         = oct,
  volume        = {991},
  number        = {2},
  eid           = {217},
  pages         = {217},
  doi           = {10.3847/1538-4357/adfd57},
  archiveprefix = {arXiv},
  eprint        = {2505.06359},
  primaryclass  = {astro-ph.GA},
  adsurl        = {https://ui.adsabs.harvard.edu/abs/2025ApJ...991..217T},
}

@article{Trainor2015,
  author        = {{Trainor}, Ryan F. and {Steidel}, Charles C. and {Strom}, Allison L. and {Rudie}, Gwen C.},
  title         = {{The Spectroscopic Properties of Ly{\ensuremath{\alpha}}-Emitters at z {\ensuremath{\sim}}2.7: Escaping Gas and Photons from Faint Galaxies}},
  journal       = {\apj},
  year          = 2015,
  month         = aug,
  volume        = {809},
  number        = {1},
  eid           = {89},
  pages         = {89},
  doi           = {10.1088/0004-637X/809/1/89},
  archiveprefix = {arXiv},
  eprint        = {1506.08205},
  primaryclass  = {astro-ph.GA},
  adsurl        = {https://ui.adsabs.harvard.edu/abs/2015ApJ...809...89T},
}

@article{Trainor2026,
  author        = {{Trainor}, Ryan F. and {Lamb}, Noah R. and {Steidel}, Charles C. and {Chen}, Yuguang and {Erb}, Dawn K. and {Trenholm}, Elizabeth and {McClain}, Rebecca L. and {Kovach}, Io},
  title         = {{The Ly{\ensuremath{\alpha}} Halos of Galaxies at z ≍ 2─3 in the Keck Baryonic Structure Survey}},
  journal       = {\apj},
  year          = 2026,
  month         = jul,
  volume        = {1006},
  number        = {1},
  eid           = {36},
  pages         = {36},
  doi           = {10.3847/1538-4357/ae75e0},
  archiveprefix = {arXiv},
  eprint        = {2505.15881},
  primaryclass  = {astro-ph.GA},
  adsurl        = {https://ui.adsabs.harvard.edu/abs/2026ApJ..1006...36T},
}

@article{Ubler2023,
  author        = {{{\"U}bler}, Hannah and {Maiolino}, Roberto and {Curtis-Lake}, Emma and {P{\'e}rez-Gonz{\'a}lez}, Pablo G. and {Curti}, Mirko and {Perna}, Michele and {Arribas}, Santiago and {Charlot}, St{\'e}phane and {Marshall}, Madeline A. and {D'Eugenio}, Francesco and {Scholtz}, Jan and {Bunker}, Andrew and {Carniani}, Stefano and {Ferruit}, Pierre and {Jakobsen}, Peter and {Rix}, Hans-Walter and {Rodr{\'\i}guez Del Pino}, Bruno and {Willott}, Chris J. and {Boeker}, Torsten and {Cresci}, Giovanni and {Jones}, Gareth C. and {Kumari}, Nimisha and {Rawle}, Tim},
  title         = {{GA-NIFS: A massive black hole in a low-metallicity AGN at z {\ensuremath{\sim}} 5.55 revealed by JWST/NIRSpec IFS}},
  journal       = {\aap},
  year          = 2023,
  month         = sep,
  volume        = {677},
  eid           = {A145},
  pages         = {A145},
  doi           = {10.1051/0004-6361/202346137},
  archiveprefix = {arXiv},
  eprint        = {2302.06647},
  primaryclass  = {astro-ph.GA},
  adsurl        = {https://ui.adsabs.harvard.edu/abs/2023A&A...677A.145U},
}

@article{Umehata2025,
  author        = {{Umehata}, Hideki and {Steidel}, Charles C. and {Smail}, Ian and {Swinbank}, Mark and {Monson}, Erik B. and {Rosario}, David and {Lehmer}, Bret D. and {Nakanishi}, Kouichiro and {Kubo}, Mariko and {Iono}, Daisuke and {Alexander}, David M. and {Kohno}, Kotaro and {Tamura}, Yoichi and {Ivison}, Rob J. and {Saito}, Toshiki and {Mitsuhashi}, Ikki and {Huang}, Shuo and {Matsuda}, Yuichi},
  title         = {{ADF22-WEB: A giant barred spiral starburst galaxy in the z = 3.1 SSA22 protocluster core}},
  journal       = {\pasj},
  year          = 2025,
  month         = apr,
  volume        = {77},
  number        = {2},
  pages         = {432-445},
  doi           = {10.1093/pasj/psaf010},
  archiveprefix = {arXiv},
  eprint        = {2410.22155},
  primaryclass  = {astro-ph.GA},
  adsurl        = {https://ui.adsabs.harvard.edu/abs/2025PASJ...77..432U},
}

@article{Umehata2026a,
  author        = {{Umehata}, Hideki and {Kubo}, Mariko and {Smail}, Ian and {Lehmer}, Bret D. and {Monson}, Erik B. and {Nakanishi}, Kouichiro and {Matsuda}, Yuichi},
  title         = {{ADF22-WEB: ALMA and JWST (Sub)kiloparsec-scale Views of Dusty Star-forming Galaxies in a z ≍ 3 Protocluster}},
  journal       = {\apj},
  year          = 2026,
  month         = jan,
  volume        = {997},
  number        = {1},
  eid           = {79},
  pages         = {79},
  doi           = {10.3847/1538-4357/ae1a84},
  archiveprefix = {arXiv},
  eprint        = {2502.01868},
  primaryclass  = {astro-ph.GA},
  adsurl        = {https://ui.adsabs.harvard.edu/abs/2026ApJ...997...79U},
}

@article{Umehata2026b,
  author  = {{Umehata}, Hideki and {Smail}, Ian and {Steidel}, Charles C. and {Lehmer}, Bret D. and {Nakanishi}, Kouichiro and {Hatsukade}, Bunyo and {Kubo}, Mariko and {Okauchi}, Norika and {Tamura}, Yoichi and {Hagimoto}, Masato},
  title   = {{ADF22-WEB: Massive galaxy formation shaped by cosmic web filaments in the z = 3.1 proto-cluster core}},
  journal = {\pasj},
  year    = 2026,
  month   = sep,
  doi     = {10.1093/pasj/psag120},
  adsurl  = {https://ui.adsabs.harvard.edu/abs/2026PASJ..tmp..209U},
}

@article{vanderWel2014,
  author        = {{van der Wel}, A. and {Franx}, M. and {van Dokkum}, P.~G. and {Skelton}, R.~E. and {Momcheva}, I.~G. and {Whitaker}, K.~E. and {Brammer}, G.~B. and {Bell}, E.~F. and {Rix}, H.-W. and {Wuyts}, S. and {Ferguson}, H.~C. and {Holden}, B.~P. and {Barro}, G. and {Koekemoer}, A.~M. and {Chang}, Yu-Yen and {McGrath}, E.~J. and {H{\"a}ussler}, B. and {Dekel}, A. and {Behroozi}, P. and {Fumagalli}, M. and {Leja}, J. and {Lundgren}, B.~F. and {Maseda}, M.~V. and {Nelson}, E.~J. and {Wake}, D.~A. and {Patel}, S.~G. and {Labb{\'e}}, I. and {Faber}, S.~M. and {Grogin}, N.~A. and {Kocevski}, D.~D.},
  title         = {{3D-HST+CANDELS: The Evolution of the Galaxy Size-Mass Distribution since z = 3}},
  journal       = {\apj},
  year          = 2014,
  month         = jun,
  volume        = {788},
  number        = {1},
  eid           = {28},
  pages         = {28},
  doi           = {10.1088/0004-637X/788/1/28},
  archiveprefix = {arXiv},
  eprint        = {1404.2844},
  primaryclass  = {astro-ph.GA},
  adsurl        = {https://ui.adsabs.harvard.edu/abs/2014ApJ...788...28V},
}

@article{Wang1994,
  author   = {{Wang}, Boqi and {Silk}, Joseph},
  title    = {{Gravitational Instability and Disk Star Formation}},
  journal  = {\apj},
  year     = 1994,
  month    = jun,
  volume   = {427},
  pages    = {759},
  doi      = {10.1086/174182},
  adsurl   = {https://ui.adsabs.harvard.edu/abs/1994ApJ...427..759W},
}

@article{Wang2025,
  author        = {{Wang}, Weichen and {Cantalupo}, Sebastiano and {Pensabene}, Antonio and {Galbiati}, Marta and {Travascio}, Andrea and {Steidel}, Charles C. and {Maseda}, Michael V. and {Pezzulli}, Gabriele and {de Beer}, Stephanie and {Fossati}, Matteo and {Fumagalli}, Michele and {Gallego}, Sofia G. and {Lazeyras}, Titouan and {Mackenzie}, Ruari and {Matthee}, Jorryt and {Nanayakkara}, Themiya and {Quadri}, Giada},
  title         = {{A giant disk galaxy two billion years after the Big Bang}},
  journal       = {Nature Astronomy},
  year          = 2025,
  month         = may,
  volume        = {9},
  pages         = {710-719},
  doi           = {10.1038/s41550-025-02500-2},
  archiveprefix = {arXiv},
  eprint        = {2409.17956},
  primaryclass  = {astro-ph.GA},
  adsurl        = {https://ui.adsabs.harvard.edu/abs/2025NatAs...9..710W},
}

@article{Wang2026,
  author        = {{Wang}, Xiaohan and {Sun}, Fengwu and {Asada}, Yoshihisa and {Wu}, Yunjing and {Lin}, Xiaojing and {Mao}, Shude and {Cai}, Sijia and {Cai}, Zheng and {Chen}, Chian-Chou and {Chen}, Wenlei and {Cheng}, Cheng and {Conselice}, Christopher J. and {Dessauges-Zavadsky}, Miroslava and {Espada}, Daneil and {Frye}, Brenda L. and {Jolly}, Jean-Baptiste and {Koekemoer}, Anton M. and {Kohno}, Kotaro and {Li}, Mingyu and {Martis}, Nicholas and {Umehata}, Hideki and {Wang}, Weichen and {Windhorst}, Rogier A. and {Zitrin}, Adi},
  title         = {{A massive barred spiral galaxy at z = 5.102 discovered by JWST}},
  journal       = {arXiv e-prints},
  year          = 2026,
  month         = jun,
  eid           = {arXiv:2606.25022},
  pages         = {arXiv:2606.25022},
  doi           = {10.48550/arXiv.2606.25022},
  archiveprefix = {arXiv},
  eprint        = {2606.25022},
  primaryclass  = {astro-ph.GA},
  adsurl        = {https://ui.adsabs.harvard.edu/abs/2026arXiv260625022W},
}

@article{Ward2024,
  author        = {{Ward}, Ethan and {de la Vega}, Alexander and {Mobasher}, Bahram and {McGrath}, Elizabeth J. and {Iyer}, Kartheik G. and {Calabr{\`o}}, Antonello and {Costantin}, Luca and {Dickinson}, Mark and {Holwerda}, Benne W. and {Huertas-Company}, Marc and {Hirschmann}, Michaela and {Lucas}, Ray A. and {Pandya}, Viraj and {Wilkins}, Stephen M. and {Yung}, L.~Y. Aaron and {Arrabal Haro}, Pablo and {Bagley}, Micaela B. and {Finkelstein}, Steven L. and {Kartaltepe}, Jeyhan S. and {Koekemoer}, Anton M. and {Papovich}, Casey and {Pirzkal}, Nor},
  title         = {{Evolution of the Size─Mass Relation of Star-forming Galaxies Since z = 5.5 Revealed by CEERS}},
  journal       = {\apj},
  year          = 2024,
  month         = feb,
  volume        = {962},
  number        = {2},
  eid           = {176},
  pages         = {176},
  doi           = {10.3847/1538-4357/ad20ed},
  archiveprefix = {arXiv},
  eprint        = {2311.02162},
  primaryclass  = {astro-ph.GA},
  adsurl        = {https://ui.adsabs.harvard.edu/abs/2024ApJ...962..176W},
}

@article{Westfall19_data_analysis,
  author        = {{Westfall}, Kyle B. and {Cappellari}, Michele and {Bershady}, Matthew A. and {Bundy}, Kevin and {Belfiore}, Francesco and {Ji}, Xihan and {Law}, David R. and {Schaefer}, Adam and {Shetty}, Shravan and {Tremonti}, Christy A. and {Yan}, Renbin and {Andrews}, Brett H. and {Brownstein}, Joel R. and {Cherinka}, Brian and {Coccato}, Lodovico and {Drory}, Niv and {Maraston}, Claudia and {Parikh}, Taniya and {S{\'a}nchez-Gallego}, Jos{\'e} R. and {Thomas}, Daniel and {Weijmans}, Anne-Marie and {Barrera-Ballesteros}, Jorge and {Du}, Cheng and {Goddard}, Daniel and {Li}, Niu and {Masters}, Karen and {Ibarra Medel}, H{\'e}ctor Javier and {S{\'a}nchez}, Sebasti{\'a}n F. and {Yang}, Meng and {Zheng}, Zheng and {Zhou}, Shuang},
  title         = {{The Data Analysis Pipeline for the SDSS-IV MaNGA IFU Galaxy Survey: Overview}},
  journal       = {\aj},
  year          = 2019,
  month         = dec,
  volume        = {158},
  number        = {6},
  eid           = {231},
  pages         = {231},
  doi           = {10.3847/1538-3881/ab44a2},
  archiveprefix = {arXiv},
  eprint        = {1901.00856},
  primaryclass  = {astro-ph.GA},
  adsurl        = {https://ui.adsabs.harvard.edu/abs/2019AJ....158..231W},
}

@article{Wisnioski2015,
  author        = {{Wisnioski}, E. and {F{\"o}rster Schreiber}, N.~M. and {Wuyts}, S. and {Wuyts}, E. and {Bandara}, K. and {Wilman}, D. and {Genzel}, R. and {Bender}, R. and {Davies}, R. and {Fossati}, M. and {Lang}, P. and {Mendel}, J.~T. and {Beifiori}, A. and {Brammer}, G. and {Chan}, J. and {Fabricius}, M. and {Fudamoto}, Y. and {Kulkarni}, S. and {Kurk}, J. and {Lutz}, D. and {Nelson}, E.~J. and {Momcheva}, I. and {Rosario}, D. and {Saglia}, R. and {Seitz}, S. and {Tacconi}, L.~J. and {van Dokkum}, P.~G.},
  title         = {{The KMOS$^{3D}$ Survey: Design, First Results, and the Evolution of Galaxy Kinematics from 0.7 <= z <= 2.7}},
  journal       = {\apj},
  year          = 2015,
  month         = feb,
  volume        = {799},
  number        = {2},
  eid           = {209},
  pages         = {209},
  doi           = {10.1088/0004-637X/799/2/209},
  archiveprefix = {arXiv},
  eprint        = {1409.6791},
  primaryclass  = {astro-ph.GA},
  adsurl        = {https://ui.adsabs.harvard.edu/abs/2015ApJ...799..209W},
}

@article{Wisnioski2019,
  author        = {{Wisnioski}, E. and {F{\"o}rster Schreiber}, N.~M. and {Fossati}, M. and {Mendel}, J.~T. and {Wilman}, D. and {Genzel}, R. and {Bender}, R. and {Wuyts}, S. and {Davies}, R.~L. and {{\"U}bler}, H. and {Bandara}, K. and {Beifiori}, A. and {Belli}, S. and {Brammer}, G. and {Chan}, J. and {Davies}, R.~I. and {Fabricius}, M. and {Galametz}, A. and {Lang}, P. and {Lutz}, D. and {Nelson}, E.~J. and {Momcheva}, I. and {Price}, S. and {Rosario}, D. and {Saglia}, R. and {Seitz}, S. and {Shimizu}, T. and {Tacconi}, L.~J. and {Tadaki}, K. and {van Dokkum}, P.~G. and {Wuyts}, E.},
  title         = {{The KMOS$^{3D}$ Survey: Data Release and Final Survey Paper}},
  journal       = {\apj},
  year          = 2019,
  month         = dec,
  volume        = {886},
  number        = {2},
  eid           = {124},
  pages         = {124},
  doi           = {10.3847/1538-4357/ab4db8},
  archiveprefix = {arXiv},
  eprint        = {1909.11096},
  primaryclass  = {astro-ph.GA},
  adsurl        = {https://ui.adsabs.harvard.edu/abs/2019ApJ...886..124W},
}

@article{Wisotzki2016,
  author        = {{Wisotzki}, L. and {Bacon}, R. and {Blaizot}, J. and {Brinchmann}, J. and {Herenz}, E.~C. and {Schaye}, J. and {Bouch{\'e}}, N. and {Cantalupo}, S. and {Contini}, T. and {Carollo}, C.~M. and {Caruana}, J. and {Courbot}, J.-B. and {Emsellem}, E. and {Kamann}, S. and {Kerutt}, J. and {Leclercq}, F. and {Lilly}, S.~J. and {Patr{\'\i}cio}, V. and {Sandin}, C. and {Steinmetz}, M. and {Straka}, L.~A. and {Urrutia}, T. and {Verhamme}, A. and {Weilbacher}, P.~M. and {Wendt}, M.},
  title         = {{Extended Lyman {\ensuremath{\alpha}} haloes around individual high-redshift galaxies revealed by MUSE}},
  journal       = {\aap},
  year          = 2016,
  month         = mar,
  volume        = {587},
  eid           = {A98},
  pages         = {A98},
  doi           = {10.1051/0004-6361/201527384},
  archiveprefix = {arXiv},
  eprint        = {1509.05143},
  primaryclass  = {astro-ph.GA},
  adsurl        = {https://ui.adsabs.harvard.edu/abs/2016A&A...587A..98W},
}

@article{Wu2023,
  author        = {{Wu}, Yunjing and {Cai}, Zheng and {Sun}, Fengwu and {Bian}, Fuyan and {Lin}, Xiaojing and {Li}, Zihao and {Li}, Mingyu and {Bauer}, Franz E. and {Egami}, Eiichi and {Fan}, Xiaohui and {Gonz{\'a}lez-L{\'o}pez}, Jorge and {Li}, Jianan and {Wang}, Feige and {Yang}, Jinyi and {Zhang}, Shiwu and {Zou}, Siwei},
  title         = {{The Identification of a Dusty Multiarm Spiral Galaxy at z = 3.06 with JWST and ALMA}},
  journal       = {\apjl},
  year          = 2023,
  month         = jan,
  volume        = {942},
  number        = {1},
  eid           = {L1},
  pages         = {L1},
  doi           = {10.3847/2041-8213/aca652},
  archiveprefix = {arXiv},
  eprint        = {2208.08473},
  primaryclass  = {astro-ph.GA},
  adsurl        = {https://ui.adsabs.harvard.edu/abs/2023ApJ...942L...1W},
}

@article{Wuyts2016,
  author        = {{Wuyts}, Stijn and {F{\"o}rster Schreiber}, Natascha M. and {Wisnioski}, Emily and {Genzel}, Reinhard and {Burkert}, Andreas and {Bandara}, Kaushala and {Beifiori}, Alessandra and {Belli}, Sirio and {Bender}, Ralf and {Brammer}, Gabriel B. and {Chan}, Jeffrey and {Davies}, Ric and {Fossati}, Matteo and {Galametz}, Audrey and {Kulkarni}, Sandesh K. and {Lang}, Philipp and {Lutz}, Dieter and {Mendel}, J. Trevor and {Momcheva}, Ivelina G. and {Naab}, Thorsten and {Nelson}, Erica J. and {Saglia}, Roberto P. and {Seitz}, Stella and {Tacconi}, Linda J. and {Tadaki}, Ken-ichi and {{\"U}bler}, Hannah and {van Dokkum}, Pieter G. and {Wilman}, David J. and {Wuyts}, Eva},
  title         = {{KMOS3D: Dynamical Constraints on the Mass Budget in Early Star-forming Disks}},
  journal       = {\apj},
  year          = 2016,
  month         = nov,
  volume        = {831},
  number        = {2},
  eid           = {149},
  pages         = {149},
  doi           = {10.3847/0004-637X/831/2/149},
  archiveprefix = {arXiv},
  eprint        = {1603.03432},
  primaryclass  = {astro-ph.GA},
  adsurl        = {https://ui.adsabs.harvard.edu/abs/2016ApJ...831..149W},
}

@article{Y_Cheng2026,
  author   = {{Cheng}, Yingjie and {Giavalisco}, Mauro and {Ivanov}, Daniel and {Costantin}, Luca and {D'Onghia}, Elena and {Guo}, Yuchen and {Jogee}, Shardha and {Weaver}, John R. and {Whitaker}, Katherine E.},
  title    = {{Discovery of a Barred-spiral Galaxy at z$_{spec}$ = 3.16. II. The Star Formation History}},
  journal  = {\apj},
  year     = 2026,
  month    = jun,
  volume   = {1004},
  number   = {2},
  eid      = {248},
  pages    = {248},
  doi      = {10.3847/1538-4357/ae75fe},
  adsurl   = {https://ui.adsabs.harvard.edu/abs/2026ApJ..1004..248C},
}

@article{Zhang2023,
  author        = {{Zhang}, Yechi and {Ouchi}, Masami and {Gebhardt}, Karl and {Liu}, Chenxu and {Harikane}, Yuichi and {Cooper}, Erin Mentuch and {Davis}, Dustin and {Farrow}, Daniel J. and {Gawiser}, Eric and {Hill}, Gary J. and {Kollatschny}, Wolfram and {Ono}, Yoshiaki and {Schneider}, Donald P. and {Finkelstein}, Steven L. and {Gronwall}, Caryl and {Jogee}, Shardha and {Krumpe}, Mirko},
  title         = {{The Stellar Mass-Black Hole Mass Relation at z 2 down to \{\{M \}\}\_\{\textbackslashmathrm\{BH\}\}{\ensuremath{\sim}} \{10\}(7\} \{M) \_\{☉ \} Determined by HETDEX}},
  journal       = {\apj},
  year          = 2023,
  month         = may,
  volume        = {948},
  number        = {2},
  eid           = {103},
  pages         = {103},
  doi           = {10.3847/1538-4357/acc2c2},
  archiveprefix = {arXiv},
  eprint        = {2303.02929},
  primaryclass  = {astro-ph.GA},
  adsurl        = {https://ui.adsabs.harvard.edu/abs/2023ApJ...948..103Z},
}

@article{Zucchi2026,
  author        = {{Zucchi}, Greta and {Ji}, Xihan and {Madau}, Piero and {Maiolino}, Roberto and {Juod{\v{z}}balis}, Ignas and {D'Eugenio}, Francesco and {Geris}, Sophia and {Isobe}, Yuki},
  title         = {{Black holes in the shadows: The missing high-ionization lines in the earliest JWST active galactic nuclei}},
  journal       = {\aap},
  year          = 2026,
  month         = feb,
  volume        = {707},
  eid           = {A52},
  pages         = {A52},
  doi           = {10.1051/0004-6361/202557687},
  archiveprefix = {arXiv},
  eprint        = {2510.10772},
  primaryclass  = {astro-ph.GA},
  adsurl        = {https://ui.adsabs.harvard.edu/abs/2026A&A...707A..52Z},
}
\bibliographystyle{aasjournalv7}

\appendix

\section{Fits for Density and Temperature Line Ratios}\label{appdx:ne_Te_fits}

\begin{figure*}[p]
  \centering

  \hfill
  \includegraphics[width=0.8\columnwidth]{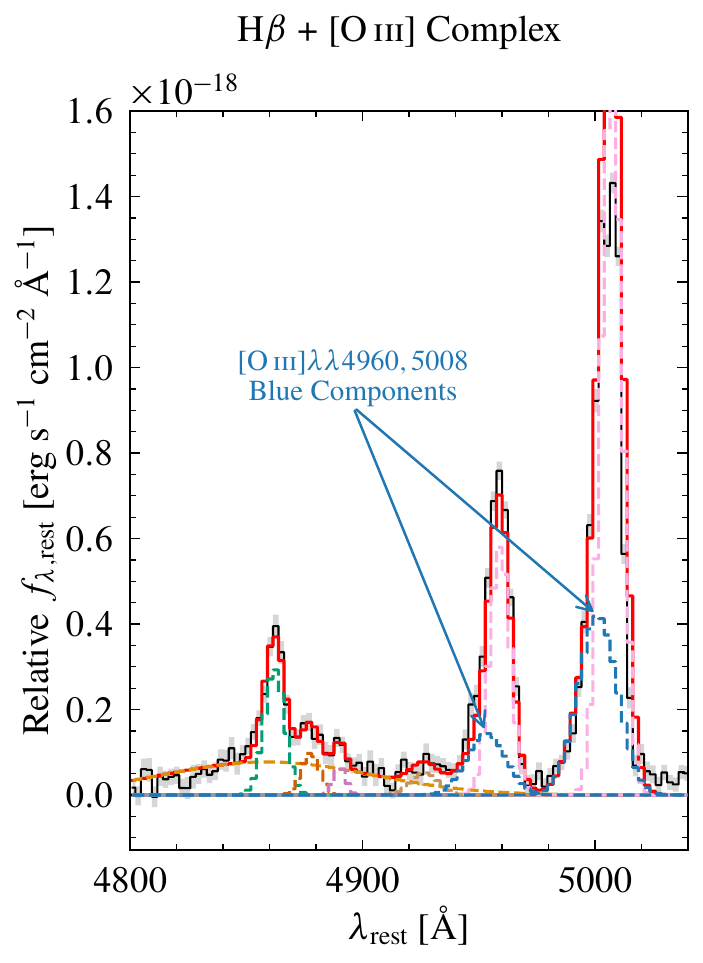}
  \hfill
  \includegraphics[width=0.8\columnwidth]{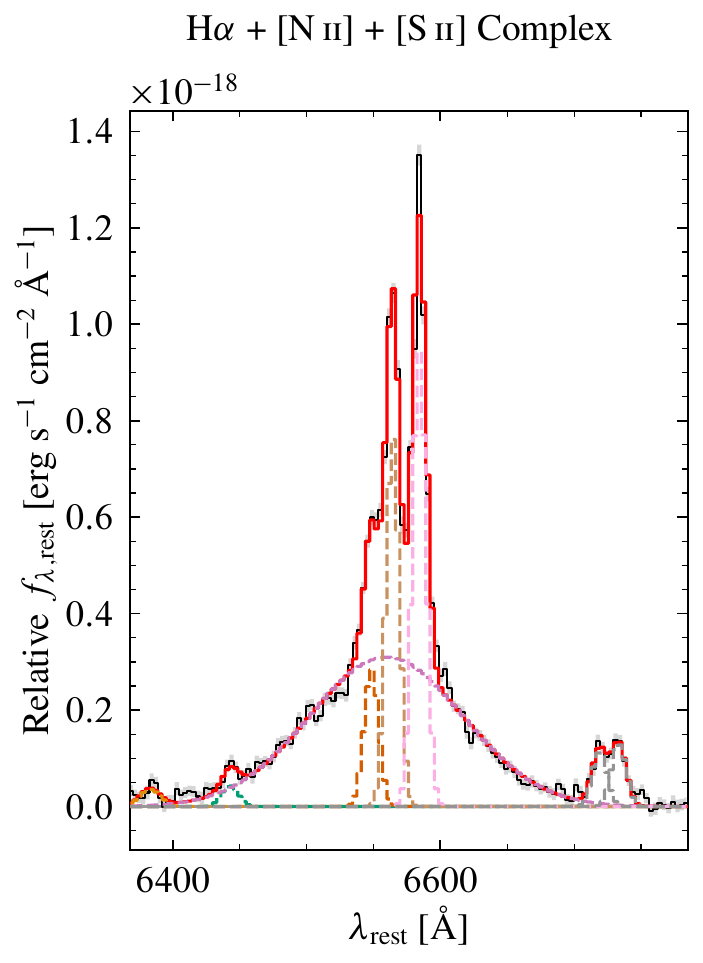}
  \hspace*{\fill}

  \caption{Multi-component fits to the continuum-subtracted emission lines used to derive
  our \Te and \ne estimates. Lines shown in the same colour have their kinematics tied.
  For doublets whose ratios are set by atomic physics (e.g.,
  $\Oiii\lambda\lambda4960,5008\AA$ and $\Nii\lambda\lambda6550,6585\AA$), the
  corresponding line ratios are fixed accordingly. The broad \Ha and \Hb components use
  the kinematics obtained from the global fit (Table \ref{tab:nebular_kinematics}).}
  \label{fig:Te_ne_fits}
\end{figure*}

As described in Section \ref{sec:neb_props}, we performed targeted emission line fits over
sub-regions of the \textit{JWST}/NIRSpec spectrum to obtain precise line ratios for
density and temperature diagnostics of CC50's nuclear region. In these fits, the centroid
velocities and linewidths of the broad \Ha and \Hb components were fixed to the values
derived from the global fit (Table \ref{tab:nebular_kinematics}). The resulting fits to
the multi-component \Oiii + \Hb and \Sii + \Ha + \Nii line complexes are shown in Figure
\ref{fig:Te_ne_fits}. All emission lines included in the fits have previously been
identified in the \Hii region or AGN literature. Note that we exclude the blueshifted
\Oiii component when determining \Te because it is not detected in $\lambda4364\AA$; this
ensures that the $\Oiii\lambda4364\AA/(\lambda\lambda4960,5008\AA)$ ratio compares the
same physical component in all three lines.

\newpage

\section{\texorpdfstring{\Lya}{Lyα} Fitting}\label{appdx:lya_fitting}

\begin{figure*}[p]
  \centering

  \includegraphics[width=0.495\textwidth]{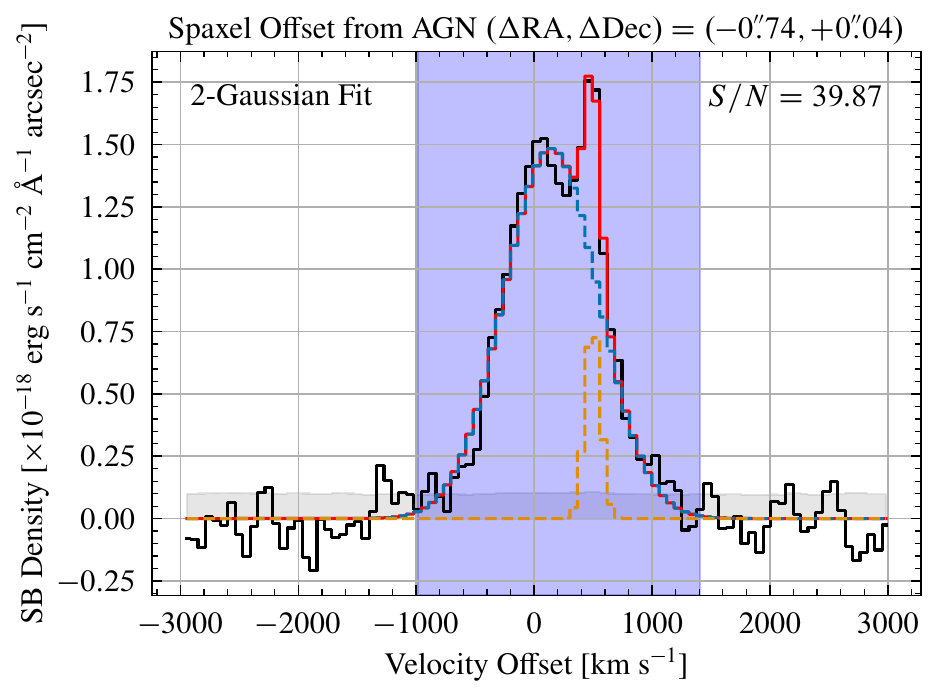}
  \hfill
  \includegraphics[width=0.495\textwidth]{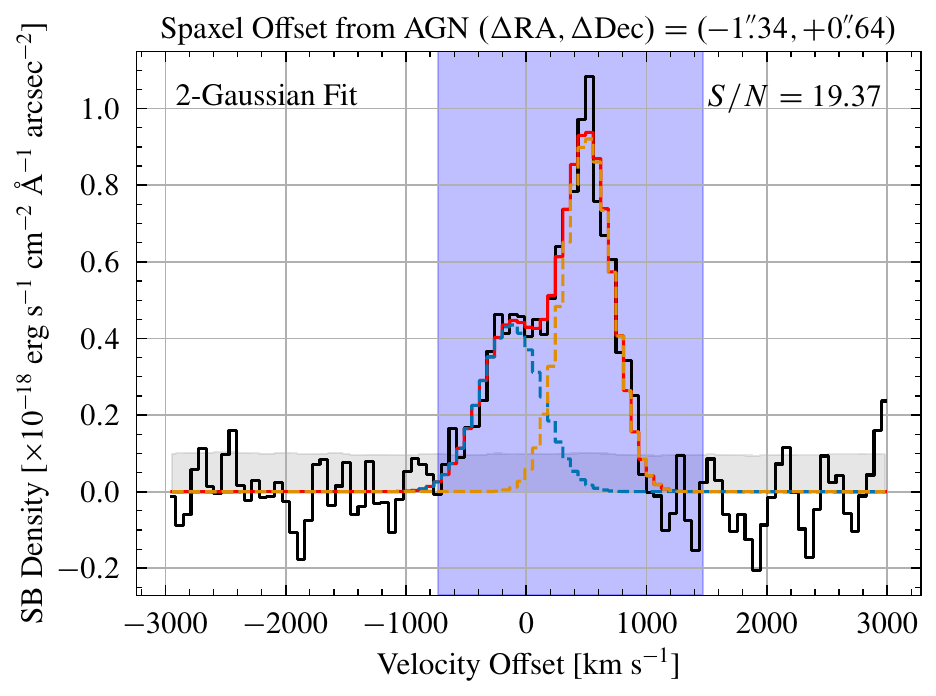}
  \includegraphics[width=0.495\textwidth]{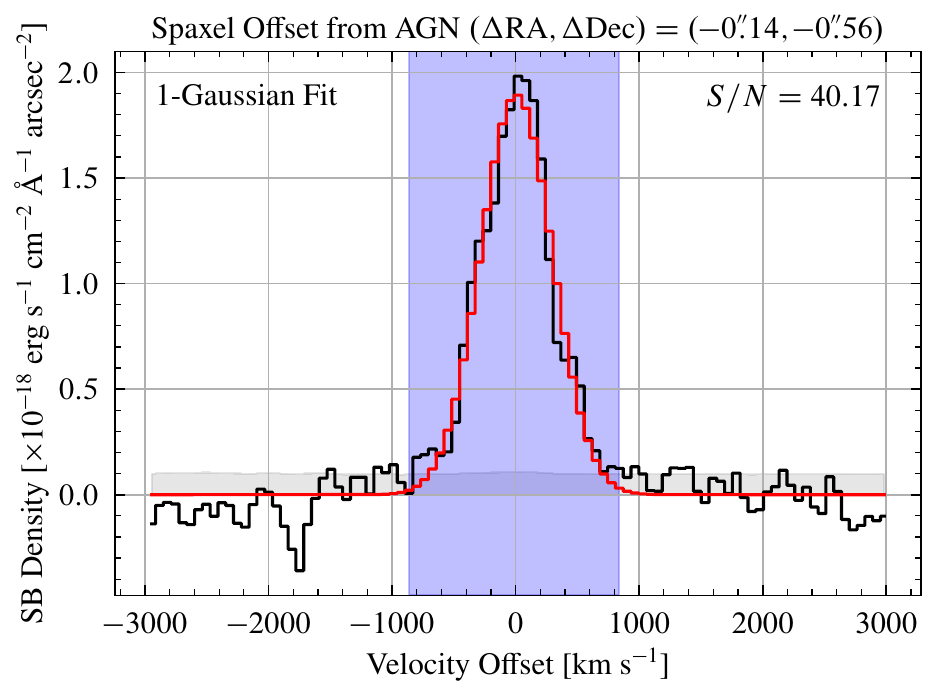}
  \hfill
  \includegraphics[width=0.495\textwidth]{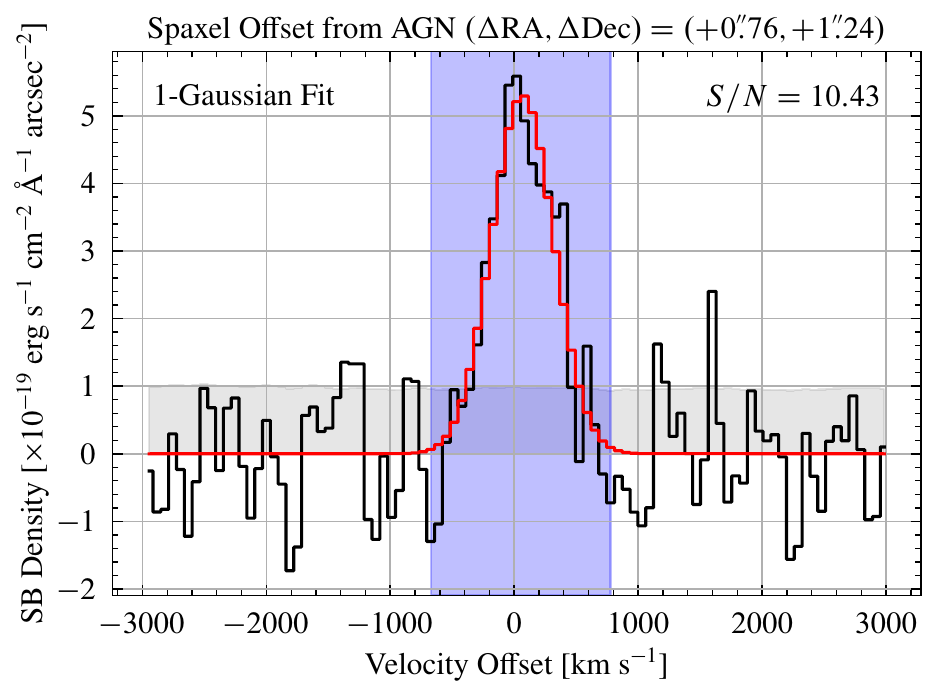}
  \includegraphics[width=0.495\textwidth]{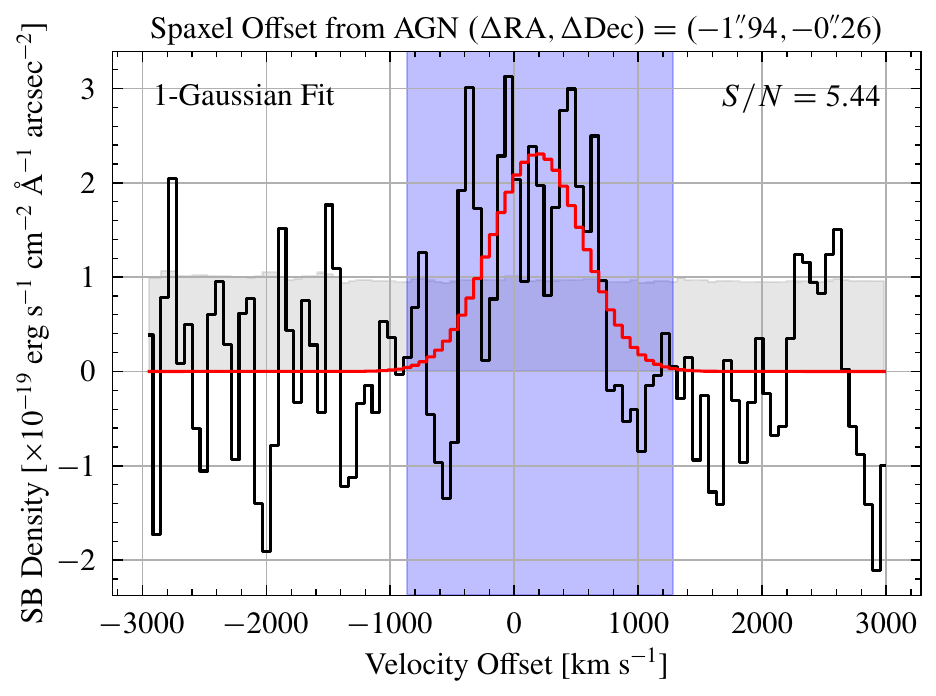}
  \hfill
  \includegraphics[width=0.495\textwidth]{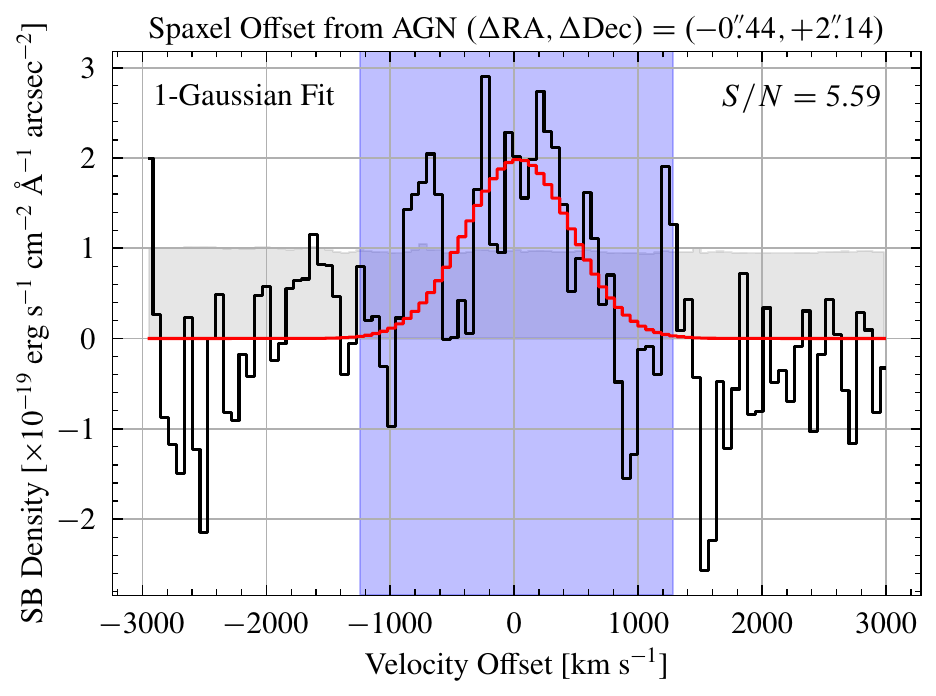}

  \caption{A representative selection of the emission line fits to the \Lya spectrum in
  each spaxel. \emph{(Top)} Fits where two Gaussian components are preferred.
  \emph{(Middle)} Fits where one Gaussian component is preferred. \emph{(Bottom)} Fits
  where \Lya is detected ($\sn \geq 3$) but the kinematics are uncertain ($\sn < 6$). The
  procedure to decide between a one- or two-component Gaussian fit is described in Section
  \ref{sec:kcwi_lya}. The uncertainties (grey) are plotted relative to zero on the
  ordinate axis. The blue region gives the wavelength range over which the \sn of the data
  are computed. Note that component 2 in the upper-leftmost spaxel has a best-fitting
  linewidth that is comparable to the instrumental resolution.}
  \label{fig:lya_fits}
\end{figure*}

Figure \ref{fig:lya_fits} shows a representative sample of Gaussian fits to the \Lya
emission in each spaxel, as described in Section \ref{sec:kcwi_lya}.

\end{document}